\documentclass[11pt]{article}
\usepackage[margin=1in]{geometry}
\usepackage{amsmath,amssymb,amsthm}
\usepackage{mathtools}
\usepackage{booktabs}
\usepackage[dvipsnames]{xcolor}
\usepackage[colorlinks=true,linkcolor=blue!50!black,citecolor=blue!50!black,urlcolor=blue!50!black]{hyperref}

\newtheorem{theorem}{Theorem}[section]
\newtheorem{proposition}[theorem]{Proposition}
\newtheorem{lemma}[theorem]{Lemma}
\newtheorem{corollary}[theorem]{Corollary}
\newtheorem{conjecture}[theorem]{Conjecture}
\theoremstyle{definition}
\newtheorem{definition}[theorem]{Definition}
\newtheorem{problem}[theorem]{Problem}
\theoremstyle{remark}
\newtheorem{remark}[theorem]{Remark}

\numberwithin{equation}{section}

\newcommand{\R}{\mathbb{R}}
\newcommand{\E}{\mathbb{E}}
\newcommand{\tr}{\operatorname{tr}}
\newcommand{\Tr}{\operatorname{Tr}}
\newcommand{\Pf}{\operatorname{Pf}}
\newcommand{\TV}{\operatorname{TV}}
\newcommand{\Var}{\operatorname{Var}}
\newcommand{\op}{\mathrm{op}}
\newcommand{\F}{\mathrm{F}}
\newcommand{\eps}{\varepsilon}
\newcommand{\one}{\mathbf{1}}
\newcommand{\ket}[1]{\lvert #1\rangle}
\newcommand{\bra}[1]{\langle #1\rvert}
\newenvironment{romanlist}{\begin{enumerate}\setlength{\itemsep}{1pt}}{\end{enumerate}}

\title{What joint measurements buy in testing and estimating\\ invariants of fermionic Gaussian states}
\author{Ron Rubin\\ AlbertSI Technologies, Inc.}
\date{December 2026}

\makeatletter\renewcommand\l@section[2]{\addpenalty{-\@highpenalty}\addvspace{0.45em plus 1pt}\setlength\@tempdima{1.5em}\begingroup\parindent\z@\rightskip\@pnumwidth\parfillskip-\@pnumwidth\leavevmode\bfseries\advance\leftskip\@tempdima\hskip-\leftskip#1\nobreak\hfil\nobreak\hb@xt@\@pnumwidth{\hss#2\kern-\p@\kern\p@}\par\penalty\@highpenalty\endgroup}\makeatother
\begin{document}
\maketitle

\begin{abstract}
We ask how many copies of an $m$-mode fermionic Gaussian state are needed to decide whether it is maximally mixed or a Gibbs state $\rho_\theta\propto e^{K_\theta}$ of a quadratic Hamiltonian with $\|\theta\|_2=r$, and to estimate its entropy. With joint measurements on all copies, $\Theta(m/r^2)$ copies are necessary and sufficient when $r\le 0.45/\sqrt m$, and we give a circuit for the test with $\widetilde O(m^4/r^4)$ gates. With measurements on one copy at a time, $\Theta(m^{3/2}/r^2)$ copies are necessary and sufficient: for non-adaptive protocols when $m\ge 4$ and $r\le\min\{1,m^{1/4}/480\}$, and for adaptive ones when $m\ge2$, $r\le0.2/\sqrt m$ and the alternatives fill the band $r\le\|\theta\|_2\le2r$. A random Gaussian rotation followed by occupation-number readout attains this rate. Joint measurements therefore save a factor $\Theta(\sqrt m)$ over single-copy protocols in these regimes, adaptive or not. Non-adaptive protocols that measure blocks of $k\le m$ copies jointly need $\Omega(m^{3/2}/(\sqrt k\,r^2))$ copies when $r\le0.2/\sqrt m$; with reset noise on the stored copies, $k$ is replaced by an effective memory length. The same bounds give entropy-estimation rates $\Theta(m/\eps)$ and $\Theta(m^{3/2}/\eps)$ at accuracy $\eps\asymp r^2$, a lower bound of the kind noted as missing by Chen, Fanizza, Girardi, Lami, Mele, Walter and Witteveen. The single-copy proofs use an inequality of Leone and Bittel for the squared Majorana correlations of any state, $\sum_\ell D_\ell(\sigma)z^\ell\le(1+z)^m$, with an exact prior average of the nonlinear part of the likelihood or, for adaptive protocols, a tilted Gaussian prior and a martingale. For number-preserving operations without pairing the non-adaptive separation persists for $m\ge2$, $r\le m^{-3/4}/2$. We discuss experiments.
\end{abstract}

\clearpage
{\small\setcounter{tocdepth}{2}\tableofcontents}
\clearpage

\section{Introduction}

A fermionic Gaussian state of $m$ modes is fixed by its covariance matrix, a real antisymmetric $2m\times 2m$ matrix $\Gamma$. Its invariants, the quantities unchanged by Gaussian (free-fermion) rotations, are the functions of the normal-form values of $\Gamma$: the entropy, the purity, $\|\Gamma\|_\F^2$. They measure how far the state is from the maximally mixed state $I/2^m$, which is the Gibbs state of every quadratic Hamiltonian at infinite temperature. The simplest question about them is a test: is the state exactly maximally mixed, or is it the Gibbs state of a weak quadratic Hamiltonian?

How many copies a test needs depends on what the experimenter may do with them. A single-copy protocol measures each copy separately: a Gaussian rotation followed by reading out occupation numbers is the standard example, but arbitrary measurements with ancillas are allowed. A collective protocol may measure all copies jointly, which needs a quantum memory that holds many copies at once and an entangling circuit across them. Between these lie block protocols that measure up to $k$ copies jointly. The gap between the single-copy and the collective copy counts is the price of not having that memory.

For unstructured $d$-dimensional states this price is well understood. Testing whether a state is maximally mixed or $\eps$-far from it in trace distance takes $\Theta(d/\eps^2)$ copies with collective measurements~\cite{ODonnellWright2015}, while measurements of single copies that are fixed in advance need $\Theta(d^{3/2}/\eps^2)$ copies, attained by measuring in a Haar-random basis~\cite[Theorem~1.1]{BubeckChenLi2020}, and adaptively chosen ones need $\Omega(d^{4/3}/\eps^2)$~\cite[Theorem~1.2]{BubeckChenLi2020}; Chen, Huang, Li and Liu raised the adaptive bound to $\Omega(d^{3/2}/\eps^2)$, so that adaptivity does not help~\cite{ChenHuangLiLiu2022}. The related problem of certifying an arbitrary known state takes $O(d/\eps^2)$ copies in trace distance~\cite{BadescuODonnellWright2017}. Related separations between learning with and without quantum memory are known for many tasks~\cite{AharonovCotlerQi2021,HuangKuengPreskill2021,ChenCotlerHuangLi2021}. Chen, Li and Liu found the optimal tradeoff for tomography with $t$-copy measurements, $\tilde\Theta(d^3/(\sqrt t\,\eps^2))$ copies~\cite{ChenLiLiu2024}, and testing with $t$-copy measurements was studied in~\cite{ChenCotlerHuangLi2021b,WadhwaChen2026}. For Gaussian states, Chen, Fanizza, Girardi, Lami, Mele, Walter and Witteveen showed that collective measurements learn bosonic and fermionic Gaussian states from $O(m^2/\eps^2)$ copies~\cite{CFGLMWW2026}; single-copy tomography of mixed fermionic Gaussian states takes $\Theta(m^3/\eps^2)$ copies~\cite{Rubin2026a,Rubin2026c}, with blocks of $k$ copies treated in~\cite{Rubin2026b}, and bosonic Gaussian states show a crossover between the two rates~\cite{ChenMeleMelePreskill2026}. About invariants, Ref.~\cite{CFGLMWW2026} writes in its Section~6 that its methods open the way to studying entangled strategies for estimating ``the eigenvalues or the symplectic eigenvalues of the covariance matrix, and the entropy of the state, which is a function of these eigenvalues. Lower bounds for estimating these quantities are also missing.'' Testing whether a state is free-fermionic at all is a different problem~\cite{BittelMeleEisertLeone2025,LyuBu2024,IyerEtAl2026,BrietEtAl2026,WestLarocca2026,YaghubiRadEtAl2026}, as is certifying a known pure Gaussian state~\cite{DangniamEtAl2026}.

\paragraph{The problem.} On $m$ modes let $\rho_\theta\propto e^{K_\theta}$, where $K_\theta=\sum_{a<b}\theta_{ab}\, ic_ac_b$ is a quadratic Hamiltonian with coefficient vector $\theta\in\R^p$, $p=m(2m-1)$, written in Majorana operators $c_a$. The family contains every full-rank even Gaussian state, and $\rho_0=I/2^m$. The test is
\begin{equation*}
H_0:\ \rho=I/2^m\qquad\text{against}\qquad H_1:\ \rho=\rho_\theta \text{ for some }\theta\text{ with }\|\theta\|_2=r .
\end{equation*}
Here $r=\|\theta\|_2$ is $\beta\|h\|$ for a Hamiltonian $h$ at inverse temperature $\beta$, so small $r$ is high temperature. The interesting scale is $r\lesssim 1/\sqrt m$: there the entropy deficit $m\ln 2-S(\rho_\theta)\approx r^2/2$ is at most a constant over $m$, spread over $p\approx 2m^2$ possible directions of $\theta$. This is the testing problem of Question~10.6 of~\cite{Rubin2026a} (see also Question~7.4 of~\cite{Rubin2026b}), in the Gibbs parametrisation: for $r\le1$ the trace distance of $\rho_\theta$ from $I/2^m$ lies between $0.17\,r$ and $0.66\,r$ (Lemma~\ref{lem:trace-distance}).

\paragraph{Results.} Table~\ref{tab:rates} collects the rates.
\begin{enumerate}\setlength{\itemsep}{2pt}
\item \emph{Joint measurements need $\Theta(m/r^2)$ copies} (Theorems~\ref{thm:coll-upper} and~\ref{thm:coll-lower}). A test that attains the rate measures one observable: the cross term of the quadratic Casimir operator of the free-fermion rotation group on two copies, averaged over pairs of copies. Its mean is $\|\Gamma\|_\F^2/2$, and its fluctuations under $H_0$ are those of a $p$-dimensional Gaussian-mean test, which is why the rate is $\sqrt p/r^2\asymp m/r^2$.
\item \emph{One copy at a time, the rate is $\Theta(m^{3/2}/r^2)$} for non-adaptive protocols (Theorems~\ref{thm:single-upper} and~\ref{thm:single-lower}). A single measurement can read at most $m$ commuting quadratic observables, a fraction $1/(2m-1)$ of the $p$ directions in which $\theta$ may point. The lower bound holds for arbitrary measurements, including non-Gaussian ones and those with ancillas, so a random Gaussian rotation followed by occupation-number readout is optimal up to a constant factor. This is the fermionic counterpart of~\cite[Theorem~1.1]{BubeckChenLi2020}, with the random frame in the role of their Haar-random basis. Adaptive single-copy protocols need $\Omega(m^{3/2}/r^2)$ copies as well when the alternatives fill the band $r\le\|\theta\|_2\le2r$ and $r\le0.2/\sqrt m$ (Theorem~\ref{thm:adaptive}), the fermionic counterpart of~\cite{ChenHuangLiLiu2022}.
\item \emph{The separation from single-copy protocols is $\Theta(\sqrt m)$}: from non-adaptive ones for the sphere $\|\theta\|_2=r$ (Corollary~\ref{cor:separation}), and from all single-copy protocols, adaptive or not, for the band $r\le\|\theta\|_2\le2r$ (Corollary~\ref{cor:separation-band}).
\item \emph{Blocks of $k$ copies gain at most a factor $O(\sqrt k)$}: for every $k\le m$ when $r\le 0.2/\sqrt m$ (Theorem~\ref{thm:blocks-local}), and for every $k\le 2m-1$ when $r$ is below $\tfrac12 k^{-1/4}m^{-3/4}$ (Theorem~\ref{thm:blocks-small}). If the stored copies of a block suffer reset noise at rate $\zeta$, the block size $k$ is replaced by the effective memory length $L=\min\{k,(1-e^{-2\zeta})^{-1}\}$ (Theorem~\ref{thm:blocks-noise}).
\item \emph{Number-preserving operations} (Section~\ref{sec:np}). Single-copy measurements that commute with the total number operator, such as hopping followed by occupation readout, see pairing alternatives only at second order, and every such protocol, adaptive or not, needs more than $0.33/r^4$ copies on the full sphere for $r\le1$ (Proposition~\ref{prop:np-pairing}). For alternatives without pairing (Problem~\ref{prob:np-test}) the non-adaptive single-copy rate is $\Theta(m^{3/2}/r^2)$ when $r\le\frac12m^{-3/4}$, attained by a Haar-random number-preserving rotation followed by occupation readout (Theorems~\ref{thm:np-single-upper} and~\ref{thm:np-single-lower}), and the collective rate is $\Theta(m/r^2)$ when $m\ge2$ and $r\le0.547/\sqrt m$ (Theorem~\ref{thm:np-collective}); so the separation $\Theta(\sqrt m)$ from non-adaptive single-copy protocols persists for $m\ge2$ and $r\le\frac12m^{-3/4}$.
\item \emph{Entropy.} Each testing lower bound is an entropy-estimation lower bound (Corollary~\ref{cor:entropy}). Near the maximally mixed state the entropy deficit is $\|\Gamma\|_\F^2/4$ up to a quartic error, so the two tests become estimators, and the local rates at accuracy $\eps=r^2/5$ are $\Theta(m/\eps)$ collectively and $\Theta(m^{3/2}/\eps)$ for single copies, adaptive or not (Theorem~\ref{thm:entropy-local}).
\item \emph{A circuit.} The collective test is implemented by phase estimation on a qubitized walk, with $O(m/r^2)$ copies, $O(m^2/r^2)$ walk steps and $\widetilde O(m^4/r^4)$ gates, every gate counted (Theorem~\ref{thm:circuit}).
\end{enumerate}

\begin{table}[t]
\centering
\small
\renewcommand{\arraystretch}{1.25}
\begin{tabular}{@{}lll@{}}
\toprule
Measurements & Testing, $\|\theta\|_2=r$ & Entropy to $\pm\eps$ on $\|\theta\|_2\le 2r$, $\eps=r^2/5$\\
\midrule
Collective & $\Theta(m/r^2)$ \ [Thms~\ref{thm:coll-upper},~\ref{thm:coll-lower}] & $\Theta(m/\eps)$ \ [Thm~\ref{thm:entropy-local}]\\
Single copy, non-adaptive & $\Theta(m^{3/2}/r^2)$ \ [Thms~\ref{thm:single-upper},~\ref{thm:single-lower}] & $\Theta(m^{3/2}/\eps)$ \ [Thm~\ref{thm:entropy-local}]\\
Blocks of $k\le m$, non-adaptive & $\Omega\big(m^{3/2}/(\sqrt k\,r^2)\big)$ \ [Thm~\ref{thm:blocks-local}] & $\Omega\big(m^{3/2}/(\sqrt k\,\eps)\big)$ \ [Cor.~\ref{cor:entropy}(v)]\\
Blocks with reset noise & $\Omega\big(m^{3/2}/(\sqrt L\,r^2)\big)$ \ [Thm~\ref{thm:blocks-noise}] & \\
Single copy, adaptive, band & $\Theta(m^{3/2}/r^2)$ \ [Thms~\ref{thm:single-upper},~\ref{thm:adaptive}] & $\Theta(m^{3/2}/\eps)$ \ [Thm~\ref{thm:entropy-local}]\\
No pairing, collective & $\Theta(m/r^2)$ \ [Thm~\ref{thm:np-collective}] & \\
\begin{tabular}[t]{@{}l@{}}No pairing, single copy,\\ non-adaptive\end{tabular} & $\Theta(m^{3/2}/r^2)$ \ [Thms~\ref{thm:np-single-upper},~\ref{thm:np-single-lower}] & \\
\bottomrule
\end{tabular}
\caption{Copies needed for success probability $2/3$, in the small-radius regime. Collective rows: $m\ge 2$ and $r\le 0.45/\sqrt m$ (upper bound: $r\le1$; for the testing lower bound at every $r\le1$, see the Note added at the end of the Introduction). Single-copy rows: $m\ge 4$ and $r\le\min\{1,m^{1/4}/480\}$ for the lower bound, which for $r\le 0.45/\sqrt m$ holds once $m\ge 1296$; the entropy rows need $r\le 0.2/\sqrt m$ and, for the single-copy lower bound, $m\ge 440$. Block rows: $m\ge2$, $r\le 0.2/\sqrt m$ and every $1\le k\le m$; $L=\min\{k,(1-e^{-2\zeta})^{-1}\}$ is the effective memory length at reset rate $\zeta$; the best upper bound we have for $1<k<m$ is the single-copy one (Conjecture~\ref{conj:blocks}). Adaptive row: alternatives $r\le\|\theta\|_2\le2r$, $m\ge2$ and $r\le0.2/\sqrt m$, for the entropy $\eps\le1/(125m)$; for the testing lower bound at $r\le0.024$ and every $m\ge1$, see the Note added; for the sphere $\|\theta\|_2=r$ alone the adaptive lower bound we have is the collective one. No-pairing rows: alternatives without pairing, $\theta\in V$ (Problem~\ref{prob:np-test}); collective, $m\ge2$ and $r\le0.547/\sqrt m$; single copy, non-adaptive, $m\ge1$ and $r\le\frac12m^{-3/4}$; upper bounds for $r\le1$, the single-copy one with number-preserving rotations and occupation readout only. Single-copy measurements that commute with the total number operator need more than $0.33/r^4$ copies on the full sphere for $r\le1$ (Proposition~\ref{prop:np-pairing}).}
\label{tab:rates}
\end{table}

\paragraph{Methods.} The lower bounds follow Ingster's method~\cite{IngsterSuslina2003}: put a uniform prior on the sphere $\|\theta\|_2=r$ and show that the $\chi^2$-divergence of the averaged outcome law from the null law stays small. For collective measurements we use its quantum form~\cite{ODonnellWadhwa2025}, and the relevant quantity is an exact Gaussian overlap~\cite{FagottiCalabrese2010}, $2^{m}\Tr(\rho_\theta\rho_{\theta'})=\det(I-\Gamma_\theta\Gamma_{\theta'})^{1/2}$, which behaves like $e^{\theta\cdot\theta'}$. For single copies the linear part of the likelihood is controlled by the Fisher information of the measurement, whose trace is at most $m$ per copy against $p$ for the quantum Fisher information. The difficulty is the nonlinear part: unlike the affine alternatives $I/d+\Delta$ of qudit testing~\cite{BubeckChenLi2020,ChenHuangLiLiu2022}, the Gibbs family $e^{K_\theta}/z_\theta$ has a likelihood remainder of second and higher order in $\theta$, and a measurement could in principle be tuned to it. We bound its average over the prior, and the average decomposes into the Majorana degrees $2\ell$ of the measured states. The squared degree-$2\ell$ correlations $D_\ell(\sigma)$ of any state $\sigma$ satisfy $\sum_\ell D_\ell(\sigma)z^\ell\le(1+z)^m$ for $z\ge0$, an inequality of Leone and Bittel~\cite[Lemma~4]{LeoneBittel2026} proved with a two-copy operator built from $c_a\otimes c_a$ (Lemma~\ref{lem:generating}); it is an equality for pure Gaussian states. Together with the prior average, it removes any assumption on the measurement. For blocks of copies the second-order part of the likelihood survives the prior average, and bounding its norm is not enough; there we keep the signs, by Gaussian comparison and concentration on the sphere (Appendix~\ref{app:blocks}). For adaptive single copies Ingster's identity is lost. There we put a Gaussian prior on the band $r\le\|\theta\|_2\le2r$, tilt it by the part of the log-likelihood that is linear and quadratic in the scores, and bound the rest through the martingale $\sum_t(\sigma_t-I/d)$ of the measured states, again with the generating inequality (Appendix~\ref{app:adaptive}). For number-preserving operations, the unitary $e^{i\pi\hat N/2}$, with $\hat N$ the total number operator, maps $\rho_\theta$ to $\rho_{-\theta}$ for a pairing alternative, so a measurement that commutes with $\hat N$ has no linear term in such directions; without pairing, the prior and the random frame are restricted to the $m^2$-dimensional subspace of hopping Hamiltonians and to $U(m)$ (Appendix~\ref{app:np}).

\paragraph{Organisation.} Section~\ref{sec:overview} explains the ideas behind every result before any proof. Section~\ref{sec:setting} fixes the setting, Section~\ref{sec:results} states the results, each followed by what it does and does not rule out, with number-preserving operations in Section~\ref{sec:np}; Section~\ref{sec:circuit} gives the circuit for the collective test, Section~\ref{sec:experiments} discusses experimental realizations and evaluates the proven copy counts at present sizes, and Section~\ref{sec:discussion} lists open problems. The proofs of the results of Section~\ref{sec:results} are in the appendices.

\paragraph{Note added.} After this paper was submitted, we learned of a note by He~\cite{He2026}, posted on 10 December 2026, that answers the first part of Question~10.6 of~\cite{Rubin2026a} directly in trace distance: it distinguishes $I/2^m$ from the even Gaussian states $\rho$ with $T(\rho,I/2^m)\ge\eps$. For every $m\ge1$ and $0<\eps\le10^{-3}$ it shows that $\Theta(m/\eps^2)$ copies are necessary and sufficient with collective measurements, and $\Theta(m^{3/2}/\eps^2)$ with adaptive single-copy measurements~\cite[Theorem~1]{He2026}. Its tests are of the same kind as those of Theorems~\ref{thm:coll-upper} and~\ref{thm:single-upper}. Its lower bounds use priors different from ours, and both carry over to the Gibbs parametrisation. The collective bound uses rank-two alternatives $(I+a\,i(u\cdot c)(v\cdot c))/2^m$, with $u,v$ orthogonal unit vectors in $\R^{2m}$ and $0<a<1$; these are the states $\rho_\theta$ with $\theta_{ab}=\operatorname{artanh}(a)\,(u_av_b-u_bv_a)$, which lie on the sphere $\|\theta\|_2=\operatorname{artanh}a$. The same argument therefore gives $n>m/(2\tanh^2r)\ge m/(2r^2)$ for Problem~\ref{prob:test} at every $r>0$, and with Theorem~\ref{thm:coll-upper} the collective rate is $\Theta(m/r^2)$ for all $r\le1$, not only in the range $r\le0.45/\sqrt m$ of Theorem~\ref{thm:coll-lower}, whose constant $\sqrt p$ is the larger one there. The adaptive bound puts independent uniform signs on all covariance entries, $\Gamma_{ab}=\pm b$ for $a<b$. The density of a Gaussian state is affine in each covariance entry, so the cost of learning each sign is an exact Fisher information, which~\cite[Proposition~3.4]{Rubin2026a} bounds; a count of the matchings in the Pfaffians controls the terms of higher degree, within the information-theoretic framework of Acharya, Dharmavarapu, Liu and Yu~\cite[Section~5.1]{AcharyaDharmavarapuLiuYu2026}. The hard instances satisfy $r\le\|\theta\|_2\le1.002\,r$ with $r=24\eps$, so they lie in the band $r\le\|\theta\|_2\le2r$, and following the constants through the argument gives $N>p/(7r^2\sqrt m)$ for the band at every $r\le0.024$ and $m\ge1$. For $m\ge70$, where $0.2/\sqrt m<0.024$, this extends the range of Theorem~\ref{thm:adaptive}, and where both apply its constant is the larger. We have checked the argument. Protocols that only have to reject the sphere $\|\theta\|_2=r$, the non-adaptive bound of Theorem~\ref{thm:single-lower} on that sphere, blocks of copies, number-preserving operations, entropy estimation and circuits are not addressed there.

\section{Technical overview}\label{sec:overview}

\subsection{A Gaussian-mean picture}

Under the null hypothesis each quadratic observable $B_{ab}=ic_ac_b$ has mean $0$ and variance $1$, since $B_{ab}^2=I$. Under $\rho_\theta$ its mean is the covariance entry $\Gamma_{ab}$, and for small $\theta$, $\Gamma_{ab}=\theta_{ab}+O(\|\theta\|^3)$. So the test asks whether a $p$-dimensional vector of means, $(\Gamma_{ab})_{a<b}$, is zero or has length about $r$. The total signal is
\[
s(\theta)=\sum_{a<b}\Gamma_{ab}^2=\tfrac12\|\Gamma_\theta\|_\F^2=\sum_j\tanh^2\lambda_j,
\]
with $\lambda_j$ the normal-form values of $\theta$, so $s\approx r^2$.

The classical analogue is the Gaussian-mean test: from $n$ samples of $N(\mu,I_p)$, decide whether $\mu=0$ or $|\mu|=r$. It needs $n\asymp\sqrt p/r^2$ samples~\cite{IngsterSuslina2003}. The test splits the samples into two halves and computes the inner product $\bar x_A\cdot\bar x_B$ of the two sample means. Its mean is $|\mu|^2$ and its null standard deviation is of order $\sqrt p/n$, and it beats the naive statistic $|\bar x|^2$, whose mean is shifted by $p/n$, because noise in independent halves is uncorrelated. The lower bound comes from the fact that for a random direction of $\mu$ two independent draws $\mu,\mu'$ are nearly orthogonal: $\mu\cdot\mu'$ is of order $r^2/\sqrt p$, and the $\chi^2$-divergence of the mixture is $\E\, e^{n\mu\cdot\mu'}-1\approx n^2r^4/(2p)$.

\subsection{\texorpdfstring{Why joint measurements reach $\sqrt p/r^2\asymp m/r^2$}{Why joint measurements reach sqrt(p)/r-squared}}

The quantum difficulty is that the $p$ observables $B_{ab}$ do not commute, so no measurement of one copy produces a sample of all of them. A joint measurement on many copies can nevertheless reproduce the classical statistic. Split $2t$ copies into halves $A$ and $B$, let $\bar F^A_{ab}$ be the average of $B_{ab}$ over the copies in $A$, and likewise for $B$. Operators on different copies commute, so
\[
T=\sum_{a<b}\bar F^A_{ab}\bar F^B_{ab}=\frac1{t^2}\sum_{u\in A,\,v\in B}\ \sum_{a<b}B_{ab}^{(u)}B_{ab}^{(v)}
\]
is a single Hermitian operator, and measuring it is one measurement. Each inner sum is the cross term of the quadratic Casimir operator of the free-fermion rotation group acting diagonally on copies $u$ and $v$, so $T$ is invariant under any simultaneous Gaussian rotation of all copies. It equals $m-\Lambda_{uv}^2/2$, where $\Lambda_{uv}=\sum_ac_a\otimes c_a$ on the ordinary tensor product of the two copies is the operator measured by Bell sampling in~\cite{LeoneBittel2026,HaugTurkeshiSierant2026,Tarabunga2026} to estimate $\|\Gamma\|_\F^2$ from two copies. Its mean is $s$, and by Wick's theorem its variance is at most $8s/t+16p/t^2$ (Lemma~\ref{lem:variance}). Thresholding at half the minimum signal gives the rate $\sqrt p/r^2$ (Theorem~\ref{thm:coll-upper}).

The matching lower bound (Theorem~\ref{thm:coll-lower}) is the quantum analogue of the classical computation, through the quantum Ingster--Suslina method of O'Donnell and Wadhwa~\cite[Lemma~4.3]{ODonnellWadhwa2025}. For any measurement on $n$ copies the outcome distributions are at most as far apart as the states, and by Cauchy--Schwarz in the Hilbert--Schmidt norm
\[
\TV\le\tfrac12\big(D\Tr\bar\rho_n^2-1\big)^{1/2},\qquad D\Tr\bar\rho_n^2=\E_{\theta,\theta'}F(\theta,\theta')^n,
\]
where $\bar\rho_n=\E_\theta\rho_\theta^{\otimes n}$, $D=2^{mn}$ and $F(\theta,\theta')=2^m\Tr(\rho_\theta\rho_{\theta'})=\det(I-\Gamma_\theta\Gamma_{\theta'})^{1/2}$ is the Gaussian overlap (Lemma~\ref{lem:overlap}). Expanding the logarithm, $\ln F=\theta\cdot\theta'+O(\|\theta\|^4)$, so $\E F^n\approx\E e^{n\theta\cdot\theta'}\le e^{n^2r^4/(2p)}$: the same birthday-type quantity as in the classical problem. The quartic error contributes $e^{O(nr^4)}$, which at $n\asymp\sqrt p/r^2$ is harmless when $r^2\sqrt p=O(1)$. This is where the restriction $r\lesssim m^{-1/2}$ of the collective lower bound comes from.

\subsection{\texorpdfstring{Why one copy at a time is weaker by $\sqrt m$}{Why one copy at a time is weaker by sqrt(m)}}

A measurement of one copy can read out at most $m$ mutually commuting quadratics, the occupation numbers in some Gaussian frame. In a frame chosen uniformly at random, each of the $p$ directions of $\theta$ is equally likely to be read, and the frame sees on average a fraction $m/p=1/(2m-1)$ of the signal. The test of Theorem~\ref{thm:single-upper} runs the split-sample statistic in each random frame, with $m$ coordinates and signal $s/(2m-1)$: by the classical rate it needs $\sqrt m\cdot(2m-1)/r^2\asymp m^{3/2}/r^2$ copies. The ratio to the collective rate is $\sqrt{p/m}\approx\sqrt{2m}$.

The lower bound turns this into a statement about all measurements. Write the likelihood ratio of outcome $x$ of a single-copy measurement as $1+\theta\cdot\mu_x+e_x(\theta)$, where $\mu_x\in\R^p$ collects the expectations of the quadratics in the normalised measurement element (the score) and $e_x$ is the nonlinear remainder. The Fisher information matrix $I_M=\sum_xq(x)\mu_x\mu_x^T$ at $\theta=0$ obeys two budgets (Lemma~\ref{lem:budgets}): $\|I_M\|_\op\le1$, because each direction is a $\pm1$ observable, and $\tr I_M\le m$, because the covariance matrix of any state has normal-form values at most $1$. A single copy thus collects Fisher information $m$, while the quantum Fisher information of the family has trace $p$. If the remainder is ignored, Ingster's identity gives, for $n$ copies,
\[
\chi^2\approx\E_{\theta,\theta'}e^{\theta^TI_{\rm tot}\theta'}-1\approx\frac{r^4}{2p^2}\tr I_{\rm tot}^2\le\frac{r^4}{2p^2}\|I_{\rm tot}\|_\op\tr I_{\rm tot}\le\frac{r^4mn^2}{2p^2},
\]
with $I_{\rm tot}$ the sum of the per-copy Fisher matrices. This is small unless $n\gtrsim p/(r^2\sqrt m)\asymp m^{3/2}/r^2$. The two budgets enter as a product: no measurement can spread information evenly over all $p$ directions, as the collective statistic effectively does.

The point $\theta=0$ is a critical point of every invariant, so a local, Cram\'er--Rao-type argument at the null gives nothing. That is why the lower bounds average over many alternatives, a sphere of them or, for adaptive protocols, a band, and work with the likelihood ratio of the average, through its $\chi^2$-divergence or, for adaptive protocols, along each sequence of outcomes: the average sees the second-order structure.

\subsection{Ingster's method on the sphere}

For a non-adaptive protocol whose blocks are measured independently, the outcome law $P_\theta$ is a product over blocks, and for the mixture $\bar P=\E_\theta P_\theta$ over a prior,
\[
1+\chi^2(\bar P\,\|\,P_0)=\E_{\theta,\theta'}\prod_{\rm blocks}\big(1+f_j(\theta,\theta')\big),\qquad f_j=\sum_xq_j(x)a_x(\theta)a_x(\theta'),
\]
with $a_x(\theta)$ the centred likelihood ratio of outcome $x$ and $\theta,\theta'$ independent draws from the prior. We take the prior uniform on the sphere of radius $r$ in $\R^p$. Two elementary facts about it do all the work (Lemma~\ref{lem:sphere}). In every direction it is sub-Gaussian with variance $r^2/p$: $\E\,e^{v\cdot\theta}\le e^{|v|^2r^2/(2p)}$. And it is dominated by the Gaussian $N(0,(r^2/p)I_p)$ in exponential moments of positive quadratic forms, by Jensen's inequality in the radius. The bilinear part $\theta^TI_{\rm tot}\theta'$ is then handled by a Gaussian integral, and only $\tr I_{\rm tot}^2$ and $\|I_{\rm tot}\|_\op$ enter.

\subsection{The nonlinearity of the Gibbs family}

In qudit mixedness testing the alternatives $I/d+(\eps/d)H$ are affine, and the likelihood ratio $1+\eps\Tr(\sigma_xH)$ is exactly linear in the perturbation~\cite{ChenHuangLiLiu2022}. Here the family is nonlinear: with $E_\theta=2^m\rho_\theta$,
\[
E_\theta=I+K_\theta+R_\theta,\qquad e_x(\theta)=\Tr(\sigma_xR_\theta),
\]
and the remainder $R_\theta$ is of second and higher order in $\theta$ and contains Majorana monomials of every even degree. A measurement whose outcome states have large quartic or higher correlations could, in principle, read the remainder.

The worst-case bound $\tau(R_\theta^2)\le\tfrac{10}9t^2r^4$ for a block of $t$ copies (Lemma~\ref{lem:remainder-norm}) is enough only at very small radius. It gives Theorem~\ref{thm:blocks-small}, valid for $r\le\frac12k^{-1/4}m^{-3/4}$, far below the natural scale $m^{-1/2}$. Two ideas reach that scale.

\emph{First-moment reduction} (Proposition~\ref{prop:first-moment}). Ingster's identity needs exponential moments of the remainder terms, but it suffices to control their average over the prior. Restrict the prior to the set $G$ of directions on which the measured squared remainder $A(\theta)=\sum_{j,x}q_j(x)e^{(j)}_x(\theta)^2$ is at most a constant $a$. By Markov's inequality $G$ carries all but a fraction $\bar A/a$ of the prior, where $\bar A=\E_\theta A(\theta)$. On $G\times G$ every remainder term in the exponent is bounded, by Cauchy--Schwarz, through $A(\theta)$ and $A(\theta')$. The price is a factor $\pi(G)^{-2}$ in $1+\chi^2$, which is close to $1$.

\emph{Averaging over the prior separates the Majorana degrees} (Lemma~\ref{lem:avg-remainder}). Reversing the sign of one Majorana operator is a unitary symmetry that maps $\theta$ to another point of the sphere and multiplies each Majorana monomial $P_S$ by $\pm1$. Averaging over these symmetries kills every cross term between different monomials in $\E_\theta e_x(\theta)^2$, and permutations of the Majoranas make the averaged weights depend only on the degree. The result is exact:
\[
\E_\theta\sum_xq(x)e_x(\theta)^2=\kappa'_1B_1(M)+\sum_{\ell=2}^m\kappa_\ell B_\ell(M),\qquad \kappa_\ell\le\frac{r^{2\ell}}{\ell!\binom{2m}{2\ell}},
\]
where $B_\ell(M)$ is the average, over outcomes, of the squared degree-$2\ell$ correlations $D_\ell(\sigma_x)=\sum_{|S|=2\ell}\Tr(\sigma_xP_S)^2$ of the normalised outcome states. The prior average dilutes the degree-$2\ell$ part of the remainder over all $\binom{2m}{2\ell}$ monomials of that degree. What remains is to show that no state concentrates enough weight on degree $2\ell$ to undo the dilution.

\subsection{The generating inequality}

Parseval's identity bounds $D_\ell(\sigma)$ only by $2^m$, which is useless here. The bound that is needed is an inequality of Leone and Bittel~\cite[App.~S.2, Lemma~4, Eq.~(S53)]{LeoneBittel2026}, restated here as Lemma~\ref{lem:generating}: for every state $\sigma$ on $m$ modes and every $z\ge0$,
\[
\sum_{\ell=0}^mD_\ell(\sigma)\,z^{\ell}\le(1+z)^m .
\]
For a pure Gaussian state $D_\ell=\binom m\ell$, and the inequality is an equality. The proof, which is theirs, is two lines. On two copies the operators $Q_a=c_a\otimes c_a$ are commuting Hermitian involutions, so for real $x$ the operator $(1+x^2)^{-m}\prod_a(I+ixQ_a)$ is unitary; expanding the product, the even-degree terms are $x^{2\ell}P_S\otimes P_S$ and the odd-degree terms have imaginary coefficients, so the real part of $\Tr[(\sigma\otimes\sigma)U]$ is $(1+x^2)^{-m}\sum_\ell D_\ell x^{2\ell}$, which is at most $1$. Choosing $z=x^2=\ell/m$ gives $D_\ell\le(em/\ell)^\ell$, so a degree-$2\ell$ correlation budget is at most a fraction $(e\ell/m)^\ell$ of the number of monomials. Combined with the factor $1/\ell!$ in $\kappa_\ell$, the whole remainder contributes $O(nr^4/m^2)$ to $\bar A$, which at the critical copy number $n\asymp m^{3/2}/r^2$ is $O(r^2/\sqrt m)$, negligible. Coefficientwise domination by Gaussian weights is false in general: at $m=4$ the stabiliser state of the extended Hamming code has $D_2=14>\binom42$. The generating inequality is the weaker statement that is true and sufficient.

\subsection{Adaptive single copies}

When each measurement may depend on earlier outcomes, the outcomes are not independent and Ingster's identity is lost. We work instead along each sequence of outcomes, with a Gaussian prior $N(0,\varsigma I_p)$, $\varsigma\asymp r^2/p$, restricted to the band $r\le\|\theta\|_2\le2r$; on the band every likelihood ratio $1+a_t$ lies between $\frac35$ and $\frac32$, so $\log(1+a_t)$ can be expanded. Write $a_t(\theta)=\theta\cdot\mu_t+a'_t(\theta)$, $V=\sum_t\mu_t$ and $A=\sum_t\mu_t\mu_t^T$. The part $g\cdot V-\frac12g^TAg$ of $\sum_t\log(1+a_t(g))$ tilts the prior into an explicit Gaussian $N(\xi,\Sigma)$ whose centre $\xi=\Sigma V$ depends on the data, and the normalising constant of the tilt is at least $\exp(\varsigma\sum_{u<t}\mu_u\cdot\mu_t-\frac12\varsigma^2V^TAV)$. Under the null hypothesis $\sum_{u<t}\mu_u\cdot\mu_t$ is a martingale with second moment at most $mN^2/2$, by the two budgets; this is the adaptive counterpart of $\tr I_{\rm tot}^2\le\|I_{\rm tot}\|_\op\tr I_{\rm tot}$, and it gives the same threshold $N\asymp p/(r^2\sqrt m)$. What remains is the nonlinear part $\sum_ta'_t$, averaged over the tilted Gaussian. It is linear in the measured states, so it equals $\Tr(\mathcal T\psi)$, where $\psi$ is the tilted average of $E_g-I-K_g$ and $\mathcal T=\sum_t(\sigma_t-I/d)$ is a martingale under the null hypothesis whatever the protocol. The coefficients of $\mathcal T$ on Majorana monomials of degree $2k$ have second moments at most $N$ times the degree budget of one state, which the generating inequality bounds for all degrees at once, and $\psi$ is small because the prior is small: its part of degree $2k\ge4$ is close to $v_k(\xi)$, the vector of Pfaffians of the centre, and $|\xi|$ is much smaller than a typical draw. The data-dependence of $\xi$ therefore costs only a Cauchy--Schwarz inequality. The squared terms are handled in the same way.

\subsection{Blocks of copies}

On a block of $t$ copies the remainder has a part that survives the prior average. The term of $E_\theta^{\otimes t}$ quadratic in $\theta$ contains $\sum_{c<c'}K_\theta^{(c)}K_\theta^{(c')}$, whose average over the sphere is
\[
\frac{r^2}{p}\sum_{c<c'}\sum_{a<b}B_{ab}^{(c)}B_{ab}^{(c')},
\]
a sum of the same two-copy operators that the collective test measures. This is the mechanism of the joint-measurement advantage, visible inside the lower-bound calculation: a block measurement can see the second-order part of $\rho_\theta^{\otimes t}$, which the prior does not wash out. If one bounds the norm of the fluctuating part of the quadratic term, it contributes of order $r^4t^4/m^2$ per block to $\bar A$; summed over blocks this is at most $Nr^4k^3/m^2$, and at the Fisher scale $N\asymp m^{3/2}/(\sqrt k\,r^2)$ it stays bounded when $r^2k^{5/2}\lesssim\sqrt m$, which at $r\asymp m^{-1/2}$ is $k\lesssim m^{3/5}$. Norms lose the signs of these terms.

To reach every $k\le m$ (Theorem~\ref{thm:blocks-local}) we keep the signs. The likelihood ratio of each outcome is expanded in Taylor degrees $1$, $2$ and $\ge3$ in $\theta$, and the cross terms of Ingster's exponent are treated as functions of the two replicas $\theta,\theta'$ on the sphere. A term that is linear in one replica is sub-Gaussian in it. A term that is quadratic in one replica is dominated by a Gaussian quadratic form, for which only the largest eigenvalue has to be small; its size is governed by a second budget, $\binom t2+\frac32t$, for the quadratic part of the likelihood. The product of the two high-degree parts concentrates around its mean, by the logarithmic Sobolev inequality of the sphere, with a Lipschitz constant that follows from Cauchy estimates for the analytic function $s\mapsto E_{s\theta}^{\otimes t}$ and Bernstein's inequality. Its mean contains no measurement: it is the squared norm of the prior-averaged block state beyond second order, which the overlap identity computes once the operator norm of $\Theta$ is controlled on the sphere. Reset noise enters only through the random set of surviving copies of a block, and replaces $k$ by the effective memory length (Theorem~\ref{thm:blocks-noise}).

\subsection{Number-preserving operations}

If the measurement of each copy commutes with the total number operator $\hat N$, it cannot see the sign of a pairing term: $e^{i\pi\hat N/2}$ maps $\rho_\theta$ to $\rho_{-\theta}$ when $\theta$ is a pure pairing vector, so the likelihood ratio of every outcome is even in $\theta$, its linear part vanishes, and the per-copy $\chi^2$-divergence is at most $\frac{10}9r^4$ for $r\le1$. Such alternatives then cost more than $0.33/r^4$ copies, adaptive or not. Without pairing, $\theta$ lies in the $m^2$-dimensional subspace $V$ of hopping Hamiltonians. The collective lower bound and the single-copy Fisher-information argument go through with the prior on the sphere of $V$, the random frame is drawn from $U(m)$, and the mean of the statistic is then at least $s/(m+1)$ (Lemma~\ref{lem:np-weingarten}). The exact prior average of the remainder used for Theorem~\ref{thm:single-lower} relies on the $O(2m)$ symmetry of the full sphere, so for $V$ we use the worst-case remainder bound instead, which limits the single-copy lower bound to $r\le\frac12m^{-3/4}$.

\subsection{A circuit for the collective test}

The observable $T$ is a sum of $pt^2$ Pauli strings with equal coefficients, so it has a block-encoding by a uniform superposition over labels and a controlled Pauli string, with normalisation between $2m^2$ and $8m^2$. Phase estimation on the corresponding qubitized walk measures $T$ to accuracy a fraction of the threshold with $O(m^2/r^2)$ walk steps, and each step is a circuit of $O(t(m+\log t))$ Toffoli gates. Section~\ref{sec:circuit} proves this with explicit error probabilities and gate counts.

\section{Setting}\label{sec:setting}

\paragraph{Majorana operators and the Gibbs family.} We use the notation of Ref.~\cite{Rubin2026b}. On $m$ modes, $c_1,\dots,c_{2m}$ are Majorana operators, $\{c_a,c_b\}=2\delta_{ab}I$, on a space of dimension $d=2^m$, and $\tau=d^{-1}\Tr$ is the normalised trace. For $S=\{s_1<\dots<s_{2\ell}\}\subseteq[2m]$ put $P_S=i^\ell c_{s_1}\cdots c_{s_{2\ell}}$. These are Hermitian involutions, orthonormal for $\tau$, and they span the even operators. The quadratics are $B_{ab}=P_{\{a,b\}}=ic_ac_b$ for $a<b$; there are $p=m(2m-1)$ of them, and $m^2\le p\le 2m^2$. For $\theta\in\R^p$,
\[
K_\theta=\sum_{a<b}\theta_{ab}B_{ab},\qquad z_\theta=\tau(e^{K_\theta}),\qquad \rho_\theta=\frac{e^{K_\theta}}{dz_\theta},\qquad E_\theta=d\rho_\theta .
\]
Let $\Theta$ be the real antisymmetric $2m\times2m$ matrix with $\Theta_{ab}=\theta_{ab}$ for $a<b$, so that $\|\Theta\|_\F^2=2\|\theta\|_2^2$. There is $O\in O(2m)$ with $\Theta=O\big(\bigoplus_j\lambda_jJ\big)O^T$, $J=\left(\begin{smallmatrix}0&1\\-1&0\end{smallmatrix}\right)$, $\lambda_j\ge0$. In the rotated Majoranas $c'_k=\sum_aO_{ak}c_a$ one has $K_\theta=\sum_j\lambda_jZ_j$ with $Z_j=ic'_{2j-1}c'_{2j}$, commuting Hermitian involutions, and
\[
E_\theta=\prod_{j=1}^m(I+\gamma_jZ_j),\qquad\gamma_j=\tanh\lambda_j,\qquad \sum_j\lambda_j^2=\|\theta\|_2^2 .
\]
The covariance matrix $\Gamma_{ab}=\Tr(\rho\, ic_ac_b)$ ($a\ne b$) of $\rho_\theta$ is $\Gamma_\theta=O\big(\bigoplus_j\gamma_jJ\big)O^T$; it has the frame and orientation of $\Theta$, with each $\lambda_j$ replaced by $\tanh\lambda_j$. An even state is Gaussian if it obeys Wick's theorem, $\Tr(\rho P_S)=\Pf(\Gamma_S)$ for every even $S$~\cite[Eq.~(17)]{Bravyi2005}, with $\Gamma_S$ the principal submatrix. Every $\rho_\theta$ is Gaussian. We write $s(\theta)=\sum_{a<b}(\Gamma_\theta)_{ab}^2=\sum_j\tanh^2\lambda_j$ and $b_\star=\tanh^2(1)\approx0.580$.

\paragraph{Copies.} By~\cite[Lemma~3.1]{Rubin2026b}, $t$ copies of an $m$-mode state are a state of $mt$ modes, with Majoranas $c_a^{(c)}$, $c\in[t]$, such that for every even operator $X$ on one copy, $X^{(c)}=I^{\otimes(c-1)}\otimes X\otimes I^{\otimes(t-c)}$. Even operators on different copies commute, $\rho_\theta^{\otimes t}$ is the Gibbs state of $\sum_cK_\theta^{(c)}$, and its normal-form values are the $\lambda_j$, each repeated $t$ times. On a block we write $\tau$ for the normalised trace of the $mt$-mode system.

\paragraph{The testing problem.}
\begin{problem}\label{prob:test}
Given $r>0$ and copies of an unknown state $\rho$ on $m$ modes, decide between $\rho=I/d$ and $\rho\in\{\rho_\theta:\|\theta\|_2=r\}$. A protocol \emph{solves} the problem if it accepts $I/d$ with probability at least $2/3$ and rejects every $\rho_\theta$ with $\|\theta\|_2=r$ with probability at least $2/3$.
\end{problem}
A protocol for the band $r\le\|\theta\|_2\le2r$, or for all $\|\theta\|_2\ge r$, also solves Problem~\ref{prob:test}, so our lower bounds apply to those problems. Our tests solve the composite problem $\|\theta\|_2\ge r$ for $r\le1$ (Remark~\ref{rem:composite}).

\begin{lemma}[Radius and trace distance]\label{lem:trace-distance}
Let $T(\rho,\rho')=\frac12\|\rho-\rho'\|_1$. For every $\theta$ with $\|\theta\|_2=r$,
\[
\frac{r\,e^{-r^2/2}}{2\sqrt3}\le T(\rho_\theta,I/d)\le\tfrac12\big(e^{r^2}-1\big)^{1/2},
\]
so $0.17\,r\le T(\rho_\theta,I/d)\le0.66\,r$ for $r\le1$. For every Gaussian state $\rho$ with covariance $\Gamma$, $T(\rho,I/d)\le\big(\tfrac12\|\Gamma\|_\F^2\big)^{1/2}$.
\end{lemma}
The proof is in Appendix~\ref{app:prelim}. Two consequences for Question~10.6 of~\cite{Rubin2026a}, which asks for the complexity of distinguishing $I/d$ from the Gaussian states $\rho$ with $T(\rho,I/d)\ge\eps$. First, such states have $s=\frac12\|\Gamma\|_\F^2\ge\eps^2$, and the proofs of Theorems~\ref{thm:coll-upper} and~\ref{thm:single-upper} use only a lower bound on $s$; so both tests, run with $\eps^2$ in place of $b_\star r^2$, solve that problem for every $\eps\le1$, with $O(m/\eps^2)$ and $O(m^{3/2}/\eps^2)$ copies. Second, for $\eps\le0.17$ a tester for that problem solves Problem~\ref{prob:test} at the radius $r=2\sqrt{3e}\,\eps$, so the lower bounds of Section~\ref{sec:results} apply to it with this $r$. For that problem He~\cite{He2026} proves the matching lower bounds, $\Omega(m/\eps^2)$ for collective and $\Omega(m^{3/2}/\eps^2)$ for adaptive single-copy measurements, for every $m\ge1$ and $0<\eps\le10^{-3}$ (Note added, end of the Introduction).

\paragraph{Measurement models.} A \emph{collective} protocol applies one POVM to all $n$ copies. In the \emph{non-adaptive block model} with block size $k$, the $N$ copies are divided into blocks of $t_j\le k$ copies, $\sum_jt_j=N$, and each block is measured by a POVM on those copies together with its own ancillas, in a fixed state that is a product over blocks; the block sizes and POVMs are fixed before any outcome is seen, but may depend on a random seed drawn in advance. There is no quantum memory between blocks, and the blocks share nothing but the seed. The \emph{single-copy} model is $k=1$. An adaptive protocol may choose each measurement as a function of earlier outcomes. Theorem~\ref{thm:adaptive} covers adaptive single-copy protocols when the alternatives fill a band, and Proposition~\ref{prop:np-pairing} adaptive single-copy protocols whose measurements commute with the number operator; Theorem~\ref{thm:coll-lower} and the lower bound of Theorem~\ref{thm:np-collective} cover every protocol; the other lower bounds are for non-adaptive protocols. Throughout, $\TV$ is total variation distance, and a protocol that solves Problem~\ref{prob:test} separates the null law $P_0$ from the law $\bar P$ averaged over any prior on the sphere by $\TV(P_0,\bar P)\ge1/3$.

\paragraph{Reset noise.} In the block model with reset noise of rate $\zeta\ge0$, the copies of a block are loaded one per time step, and a stored copy is replaced by the maximally mixed state with probability $1-e^{-\zeta}$ per step, independently of everything else and without the experimenter being told. When the block is measured, the copy of age $c\in\{0,\dots,t-1\}$ is therefore in the state $q_c\rho+(1-q_c)I/d$ with $q_c=e^{-\zeta c}$, and the block is in the product of these states. The case $\zeta=0$ is the block model above. Memory noise of this kind in quantum learning is studied in~\cite{CotlerGongKannan2025,ChenEtAl2026noise}.

\paragraph{Entropy.} $S(\rho)=-\Tr\rho\ln\rho$, in nats. Its maximum is $m\ln2$, at $I/d$.

\section{Results}\label{sec:results}

The proofs are in the appendices: Theorems~\ref{thm:coll-upper} and~\ref{thm:single-upper} in Appendix~\ref{app:upper}, Theorem~\ref{thm:coll-lower} in Appendix~\ref{app:coll}, Theorem~\ref{thm:blocks-small} in Appendix~\ref{app:chi2}, Theorem~\ref{thm:single-lower} and Proposition~\ref{prop:gaussian-outcomes} in Appendix~\ref{app:single}, Theorem~\ref{thm:adaptive} in Appendix~\ref{app:adaptive}, Theorems~\ref{thm:blocks-local} and~\ref{thm:blocks-noise} in Appendix~\ref{app:blocks}, the entropy results in Appendix~\ref{app:entropy}, and Proposition~\ref{prop:np-pairing} and Theorems~\ref{thm:np-single-upper}, \ref{thm:np-single-lower} and~\ref{thm:np-collective} in Appendix~\ref{app:np}.

\subsection{Tests}

The collective test measures the split-sample Casimir statistic of Section~\ref{sec:overview} on all copies at once.

\begin{theorem}[Collective test]\label{thm:coll-upper}
Let $m\ge1$ and $0<r\le1$. Measuring $T=\sum_{a<b}\bar F^A_{ab}\bar F^B_{ab}$ on $2t$ copies, $t=\lceil128\sqrt p/(b_\star r^2)\rceil$, and rejecting when the outcome exceeds $b_\star r^2/2$ solves Problem~\ref{prob:test} with
\[
n=2\Big\lceil\frac{128\sqrt p}{b_\star r^2}\Big\rceil\le\frac{625\,m}{r^2}+2\ \text{ copies.}
\]
\end{theorem}

The single-copy test reads commuting occupation numbers in a random frame.

\begin{theorem}[Random-frame single-copy test]\label{thm:single-upper}
Let $m\ge1$ and $0<r\le1$. The following non-adaptive single-copy protocol solves Problem~\ref{prob:test}. Run $512$ independent batches. In each, draw a Haar-random orthonormal frame $(u_i)_{i=1}^{2m}$ of $\R^{2m}$, measure the $m$ commuting quadratics $F_i=i(u_{2i-1}\cdot c)(u_{2i}\cdot c)$ on each of $2t$ fresh copies, $t=\lceil\sqrt m(2m-1)/(b_\star r^2)\rceil$, and form $T=\sum_i\bar F^A_i\bar F^B_i$ from the two half-sample means. Reject when the average of $T$ over the batches exceeds $b_\star r^2/(2(2m-1))$. It uses
\[
N=1024\Big\lceil\frac{\sqrt m(2m-1)}{b_\star r^2}\Big\rceil\le\frac{3600\,m^{3/2}}{r^2}+1024\ \text{ copies.}
\]
\end{theorem}

\begin{remark}[Composite alternatives]\label{rem:composite}
Both tests also reject every $\rho_\theta$ with $\|\theta\|_2\ge r$ with probability at least $2/3$, when $r\le 1$. Scaling $\theta$ down to radius $r$ decreases every $\lambda_j$, hence $s(\theta)$, so $s\ge b_\star r^2$ whenever $\|\theta\|_2\ge r$; and the variance bounds used hold for every Gaussian state. The single-copy test uses only Gaussian rotations and occupation-number measurements, which are standard operations on fermionic hardware; this is the measurement of fermionic classical shadows~\cite{ZhaoRubinMiyake2021,WanHugginsLeeBabbush2023}. The collective test needs a joint measurement on $\Theta(m/r^2)$ copies, which is at least $\Theta(m^2)$ copies held in memory at the scale $r\asymp m^{-1/2}$.
\end{remark}

\subsection{The collective lower bound}

The collective lower bound is a statement about states, not measurements: at fewer than $\sqrt p/(2r^2)$ copies, the averaged alternative $\E_\theta\rho_\theta^{\otimes n}$ is too close to $(I/d)^{\otimes n}$ in Hilbert--Schmidt norm for any measurement to tell them apart.

\begin{theorem}[Collective lower bound]\label{thm:coll-lower}
Let $m\ge2$ and $0<r\le0.547\,p^{-1/4}$; this holds in particular when $r\le0.45/\sqrt m$. Every measurement on $n$ copies that solves Problem~\ref{prob:test} has
\[
n>\frac{\sqrt p}{2r^2}\ge\frac{m}{2r^2}.
\]
\end{theorem}

\begin{remark}[Tightness and scope]
Theorems~\ref{thm:coll-upper} and~\ref{thm:coll-lower} give the collective rate $\Theta(m/r^2)$ for $r\le0.45/\sqrt m$, with constants $1/2$ and $625$. The bound holds for every quantum protocol, adaptive or not, since it bounds the trace distance of the averaged states. The quantum Fisher information of one copy has trace $p$ at the null~\cite[Lemma~3.10]{Rubin2026b}, against at most $m$ for any single-copy measurement (Lemma~\ref{lem:budgets}); the square root of the ratio $p/m=2m-1$ is the separation of Corollary~\ref{cor:separation}. In the proof the nonlinearity of the family is controlled exactly, through the overlap identity. A test for the band $r\le\|\theta\|_2\le2r$ is in particular a test for the sphere of radius $r$, so Theorem~\ref{thm:coll-lower} gives $n>\sqrt p/(2r^2)$ for the band problem as well. A direct proof with a rotation-invariant prior on the band gives the weaker $n>\sqrt p/(8r^2)$ for $r\le0.23/\sqrt m$ (end of Appendix~\ref{app:coll}). At constant $r$ the theorem says nothing; there the rank-two prior of He~\cite{He2026} gives $n>m/(2\tanh^2r)$ for every $r>0$, so with Theorem~\ref{thm:coll-upper} the collective rate is $\Theta(m/r^2)$ for all $r\le1$ (Note added, end of the Introduction).
\end{remark}

\subsection{Single-copy lower bounds}

The main single-copy result holds for every measurement, with no assumption on the outcomes.

\begin{theorem}[Non-adaptive single-copy lower bound]\label{thm:single-lower}
Let $m\ge4$ and $0<r\le\min\{1,m^{1/4}/480\}$. Every non-adaptive single-copy protocol that solves Problem~\ref{prob:test}, including one whose measurements depend on a random seed drawn in advance, uses
\[
N>\frac{p}{5r^2\sqrt m}\ge\frac{m^{3/2}}{5r^2}\ \text{ copies.}
\]
\end{theorem}

For measurements whose outcome states are Gaussian, such as a Gaussian rotation followed by occupation-number readout with a different rotation on each copy, the same bound holds on a larger range of $r$, because the degree budgets are then those of Gaussian states (Lemma~\ref{lem:gauss-outcomes}).

\begin{proposition}[Gaussian outcome states]\label{prop:gaussian-outcomes}
Let $m\ge4$ and $0<r\le\min\{1,m^{1/4}/17\}$. Consider a non-adaptive single-copy protocol in which every POVM element is proportional to a Gaussian state, or a coarse-graining of such a protocol, possibly seeded. If it solves Problem~\ref{prob:test}, it uses $N>p/(5r^2\sqrt m)$ copies. For $m\ge17^4=83521$ the range is all $r\le1$.
\end{proposition}

\begin{remark}[Tightness and what is ruled out]
Theorems~\ref{thm:single-upper} and~\ref{thm:single-lower} give the non-adaptive single-copy rate $\Theta(m^{3/2}/r^2)$ for $m\ge4$ and $r\le\min\{1,m^{1/4}/480\}$, with constants $1/5$ and $3600$. Since the upper bound is attained by Gaussian measurements, neither non-Gaussian single-copy measurements nor ancillas improve the rate. The constant $480$ is not optimised; at a fixed $r$ the theorem needs $m\ge(480r)^4$, while Proposition~\ref{prop:gaussian-outcomes} needs only $m\ge(17r)^4$ for its class. The proof uses the product structure of non-adaptive protocols; adaptive protocols are covered, for the band alternative, by Theorem~\ref{thm:adaptive}.
\end{remark}

\subsection{Adaptive single-copy protocols}\label{sec:adaptive}

An \emph{adaptive single-copy protocol} measures the copies one at a time. The POVM applied to copy $t$, together with ancillas of its own, may depend on all earlier outcomes and on a seed drawn in advance; nothing quantum is carried from one copy to the next. For these protocols we take as alternatives all $\rho_\theta$ with $r\le\|\theta\|_2\le2r$.

\begin{theorem}[Adaptive single-copy lower bound]\label{thm:adaptive}
Let $m\ge2$ and $0<r\le0.2/\sqrt m$. Every adaptive single-copy protocol that accepts $I/d$ with probability at least $2/3$ and rejects every $\rho_\theta$ with $r\le\|\theta\|_2\le2r$ with probability at least $2/3$ uses
\[
N>\frac{m^{3/2}}{20\,r^2}\ \text{ copies.}
\]
For $m\ge100$ it uses $N>p/(39\,r^2\sqrt m)$ copies.
\end{theorem}

\begin{remark}[What Theorem~\ref{thm:adaptive} does and does not say]\label{rem:adaptive}
The tests of Theorems~\ref{thm:coll-upper} and~\ref{thm:single-upper} reject every $\rho_\theta$ with $\|\theta\|_2\ge r$ (Remark~\ref{rem:composite}), and Theorem~\ref{thm:coll-lower} applies to every protocol that rejects the sphere of radius $r$. So for the band alternative $r\le\|\theta\|_2\le2r$ and $r\le0.2/\sqrt m$ the single-copy rate is $\Theta(m^{3/2}/r^2)$ whether or not the measurements adapt, with constants $1/20$ and $3600$, and the collective rate is $\Theta(m/r^2)$ (Corollary~\ref{cor:separation-band}). Adaptivity therefore buys at most a constant factor, as for qudits~\cite{ChenHuangLiLiu2022}. A tester for the band also tests the sphere of radius $r$, but not conversely: the theorem says nothing about protocols that only have to reject the sphere $\|\theta\|_2=r$ of Problem~\ref{prob:test}, and whether adaptivity helps there is open. For $2\le m<100$ the bound is Theorem~\ref{thm:coll-lower}, since $m/(2r^2)\ge m^{3/2}/(20r^2)$ when $m\le100$; for $m\ge100$ it comes from Appendix~\ref{app:adaptive}, which gives $N>0.0257\,p/(r^2\sqrt m)$.
\end{remark}

\subsection{Blocks of copies}

The worst-case remainder bound gives a block lower bound at small radius.

\begin{theorem}[Blocks, high-accuracy regime]\label{thm:blocks-small}
Let $m\ge1$, $1\le k\le 2m-1$ and $0<r\le r_\star:=\frac12k^{-1/4}m^{-3/4}$. Every non-adaptive protocol in the block model with blocks of at most $k$ copies that solves Problem~\ref{prob:test}, seeded or not, uses
\[
N>\frac{p}{5r^2\sqrt{mk}}\ge\frac{m^{3/2}}{5r^2\sqrt k}\ \text{ copies.}
\]
\end{theorem}

For $k\ge2m-1$ the bound of Theorem~\ref{thm:blocks-small} is weaker than Theorem~\ref{thm:coll-lower}, which is why the theorem stops there. At the natural scale $r\asymp m^{-1/2}$ the same rate holds for every block size up to $m$.

\begin{theorem}[Blocks at the local radius]\label{thm:blocks-local}
Let $m\ge2$, $1\le k\le m$ and $0<r\le0.2/\sqrt m$. Every non-adaptive protocol in the block model with blocks of at most $k$ copies that solves Problem~\ref{prob:test}, seeded or not, uses
\[
N>\max\Big\{\frac{m}{2r^2},\ 0.036\,\frac{m^{3/2}}{\sqrt k\,r^2}\Big\}\ \text{ copies.}
\]
\end{theorem}

\begin{theorem}[Blocks with reset noise]\label{thm:blocks-noise}
Let $m\ge2$, $1\le k\le m$, $0<r\le0.2/\sqrt m$ and $\zeta\ge0$, and let $L=\min\{k,(1-e^{-2\zeta})^{-1}\}$, with $L=k$ for $\zeta=0$. Every non-adaptive protocol in the block model with reset noise of rate $\zeta$ and blocks of at most $k$ copies that solves Problem~\ref{prob:test}, seeded or not, uses
\[
N>0.003\,\frac{m^{3/2}}{\sqrt L\,r^2}\ \text{ copies.}
\]
\end{theorem}

\begin{remark}[What the block bounds say]
Entangling $k\le m$ copies at a time can save at most a factor $O(\sqrt k)$ over single copies at the scale $r\lesssim m^{-1/2}$, and the block term of Theorem~\ref{thm:blocks-local} exceeds the collective term $m/(2r^2)$ when $m/k>193$. For qudits, testing with $t$-copy measurements was studied in~\cite{ChenCotlerHuangLi2021b,WadhwaChen2026}: in a high-precision regime, state certification with non-adaptive $t$-copy measurements and shared randomness needs $\Omega(d^{3/2}/(t^{1/4}\eps^2))$ copies~\cite[Theorem~1.2]{WadhwaChen2026}. Here the dependence on the block size is $1/\sqrt k$, as in qudit tomography~\cite{ChenLiLiu2024}. With reset noise, a block larger than the effective memory length $(1-e^{-2\zeta})^{-1}\approx1/(2\zeta)$ buys nothing more in this bound: older copies have mostly been reset. A protocol with reset noise is also a protocol without it that discards information, so the collective bound $m/(2r^2)$ applies to it as well. We do not have a block test that achieves $O(m^{3/2}/(\sqrt k\,r^2))$ for $1<k<m$, with or without noise; this is Conjecture~\ref{conj:blocks}. The constants $0.036$ and $0.003$ are what the proof gives, up to a few per cent.
\end{remark}

\subsection{The separation}

\begin{corollary}[A $\Theta(\sqrt m)$ separation]\label{cor:separation}
Let $m\ge4$ and $0<r\le\min\{0.45/\sqrt m,\ m^{1/4}/480\}$; for $m\ge1296$ the condition is $r\le0.45/\sqrt m$. Let $n_{\rm coll}$ and $N_{\rm single}$ be the smallest numbers of copies with which a collective, respectively non-adaptive single-copy, protocol solves Problem~\ref{prob:test}. Then
\[
\frac m{2r^2}<n_{\rm coll}\le\frac{625\,m}{r^2}+2,\qquad\frac{m^{3/2}}{5r^2}<N_{\rm single}\le\frac{3600\,m^{3/2}}{r^2}+1024,
\]
so $N_{\rm single}/n_{\rm coll}=\Theta(\sqrt m)$.
\end{corollary}

\begin{proof}
Theorems~\ref{thm:coll-upper},~\ref{thm:coll-lower},~\ref{thm:single-upper} and~\ref{thm:single-lower}. The condition $0.45/\sqrt m\le m^{1/4}/480$ is $m^{3/4}\ge216$, that is $m\ge1296$.
\end{proof}

For the band alternative the separation holds against every single-copy protocol.

\begin{corollary}[The separation against adaptive single copies]\label{cor:separation-band}
Let $m\ge2$ and $0<r\le0.2/\sqrt m$, and consider the problem of accepting $I/d$ and rejecting every $\rho_\theta$ with $r\le\|\theta\|_2\le2r$, each with probability at least $2/3$. Let $n_{\rm coll}$ and $N_{\rm ad}$ be the smallest numbers of copies with which a collective, respectively an adaptive single-copy, protocol solves it. Then
\[
\frac m{2r^2}<n_{\rm coll}\le\frac{625\,m}{r^2}+2,\qquad\frac{m^{3/2}}{20\,r^2}<N_{\rm ad}\le\frac{3600\,m^{3/2}}{r^2}+1024,
\]
so $N_{\rm ad}/n_{\rm coll}=\Theta(\sqrt m)$.
\end{corollary}

\begin{proof}
The upper bounds are Theorems~\ref{thm:coll-upper} and~\ref{thm:single-upper} with Remark~\ref{rem:composite}; a non-adaptive test is in particular an adaptive one. A protocol for the band rejects the sphere of radius $r$, so Theorem~\ref{thm:coll-lower} gives $n_{\rm coll}>\sqrt p/(2r^2)\ge m/(2r^2)$, using $r\le0.2/\sqrt m\le0.45/\sqrt m$. The single-copy lower bound is Theorem~\ref{thm:adaptive}.
\end{proof}

\subsection{Number-preserving operations}\label{sec:np}

In ultracold-atom experiments with site-resolved readout, the free-fermion rotations available before occupation readout are typically number-preserving (hopping, no pairing), and the states of interest often have no pairing part. This subsection states what the results become under that restriction.

\paragraph{Modes and the two subspaces.} Group the Majoranas in pairs, $a_j=\frac12(c_{2j-1}+ic_{2j})$, so that $Z_j=ic_{2j-1}c_{2j}=2n_j-I$ with $n_j=a_j^\dagger a_j$, and put $\hat N=\sum_jn_j$ and $\hat J=\bigoplus_{j=1}^mJ$. Let
\[
V=\{\theta:\Theta\hat J=\hat J\Theta\},\qquad W=\{\theta:\Theta\hat J=-\hat J\Theta\}.
\]
Conjugation $\Theta\mapsto\hat J^T\Theta\hat J$ is an orthogonal involution of the antisymmetric matrices, so $\R^p=V\oplus W$ orthogonally for $\|\cdot\|_2$, with $\dim V=m^2$ and $\dim W=m(m-1)$. The vectors $\theta\in V$ are exactly those with $[K_\theta,\hat N]=0$: $K_\theta=\sum_{j,k}\hat h_{jk}(2a_j^\dagger a_k-\delta_{jk})$ for the Hermitian $m\times m$ matrix $\hat h$ (hopping and on-site terms) with $\Theta=\Phi(\hat h)$, $\Phi(g):=\operatorname{Re}g\otimes J+\operatorname{Im}g\otimes I_2$, and $\|\hat h\|_\F=\|\theta\|_2$ (Lemma~\ref{lem:np-structure}). The vectors $\theta\in W$ are the pure pairing terms. A \emph{number-preserving rotation} is a Gaussian unitary $G_U$, $U\in U(m)$, mapping $a_j\mapsto\sum_kU_{jk}a_k$; \emph{occupation readout} measures all $n_j$. Every POVM element of ``$G_U$, then occupation readout'' commutes with $\hat N$.

\begin{proposition}[Pairing alternatives are invisible at first order]\label{prop:np-pairing}
Let $M$ be a POVM on one copy whose elements commute with $\hat N$ (for instance a number-preserving rotation followed by occupation readout, or any coarse-graining of it; with ancillas, the condition is on the effective POVM $\Tr_{\rm anc}[(I\otimes\eta)M_x]$, and it holds when the joint POVM commutes with the total number operator and $\eta$ commutes with that of the ancilla). For every $\theta\in W$:
\begin{romanlist}
\item the outcome laws of $\rho_\theta$ and $\rho_{-\theta}$ coincide, and the score has no component in $W$: $\Tr(\sigma_xK_\theta)=0$ for every outcome $x$;
\item if $\|\theta\|_2=r\le1$, the per-copy chi-square divergence from the null law is at most $\frac{10}9r^4$.
\end{romanlist}
Consequently, every single-copy protocol that measures each copy with such a POVM, adaptive or not and possibly seeded, and that solves Problem~\ref{prob:test} with $r\le1$, uses
\[
N\ge\frac{\ln(13/9)}{\ln(1+10r^4/9)}>\frac{0.33}{r^4}\ \text{ copies.}
\]
In particular, for every $C>0$, such a protocol uses more than $Cm^{3/2}/r^2$ copies whenever $r^2<0.33/(Cm^{3/2})$: no protocol of this kind attains the rate $O(m^{3/2}/r^2)$ of Theorem~\ref{thm:single-upper} on the whole sphere.
\end{proposition}

\begin{remark}[Scope of Proposition~\ref{prop:np-pairing}]\label{rem:np-pairing}
The obstruction is the $U(1)$ symmetry: conjugation by $e^{i\pi\hat N/2}$ maps $\rho_\theta$ to $\rho_{-\theta}$ for $\theta\in W$, and a number-conserving measurement cannot see it. The lower bound uses a single pairing alternative, so it holds for the band and composite versions of the problem as well, and it does not depend on $m$; we have not tried to find the optimal $m$-dependence for number-preserving protocols on the full sphere. The restriction is on the measurement only; the states may be arbitrary $\rho_\theta$. The bound exceeds $Cm^{3/2}/r^2$ only when $r\lesssim m^{-3/4}$; at $r\asymp m^{-1/2}$ it gives $N=\Omega(m^2)$, below the single-copy rate $m^{5/2}$, and we do not know whether number-preserving protocols attain that rate there.
\end{remark}

The natural problem for such experiments has alternatives without pairing. Here $\rho_\theta$, $\theta\in V$, is the Gibbs state of a hopping Hamiltonian, with chemical potential included in the diagonal of $\hat h$; the null is the grand-canonical state at infinite temperature and $\mu=0$.

\begin{problem}[Number-preserving testing]\label{prob:np-test}
Given $r>0$ and copies of an unknown state $\rho$ on $m$ modes, decide between $\rho=I/d$ and $\rho\in\{\rho_\theta:\theta\in V,\ \|\theta\|_2=r\}$, with the success criterion of Problem~\ref{prob:test}.
\end{problem}

\begin{theorem}[Number-preserving single-copy test]\label{thm:np-single-upper}
Let $m\ge1$ and $0<r\le1$. The following non-adaptive single-copy protocol, which uses only number-preserving rotations and occupation readout, solves Problem~\ref{prob:np-test}. Run $512$ independent batches. In each, draw a Haar-random $U\in U(m)$, apply $G_U$ to each of $2t$ fresh copies, $t=\lceil\sqrt m(m+1)/(b_\star r^2)\rceil$, read all occupation numbers, put $F_i=2n_i-1$, and form $T=\sum_i\bar F^A_i\bar F^B_i$ from the two half-sample means. Reject when the average of $T$ over the batches exceeds $b_\star r^2/(2(m+1))$. It uses
\[
N=1024\Big\lceil\frac{\sqrt m(m+1)}{b_\star r^2}\Big\rceil\le\frac{1766\sqrt m(m+1)}{r^2}+1024\le\frac{3532\,m^{3/2}}{r^2}+1024\ \text{ copies,}
\]
and it also rejects every $\rho_\theta$ with $\theta\in V$ and $\|\theta\|_2\ge r$ with probability at least $2/3$.
\end{theorem}

\begin{theorem}[Number-preserving single-copy lower bound, small radius]\label{thm:np-single-lower}
Let $m\ge1$ and $0<r\le\frac12m^{-3/4}$. Every non-adaptive single-copy protocol that solves Problem~\ref{prob:np-test}, with arbitrary measurements and ancillas (not necessarily number-preserving), possibly seeded, uses
\[
N>\frac{m^{3/2}}{5r^2}\ \text{ copies.}
\]
\end{theorem}

\begin{theorem}[Number-preserving collective rate]\label{thm:np-collective}
Let $m\ge2$ and $0<r\le0.547/\sqrt m$. Every measurement on $n$ copies that solves Problem~\ref{prob:np-test} has $n>m/(2r^2)$. Conversely, for every $m\ge1$ and $0<r\le1$ there is a collective test with $n\le442\,m/r^2+2$ copies whose measured observable commutes with the total number operator of the copies.
\end{theorem}

\begin{remark}[What is and is not proved for number-preserving alternatives]\label{rem:np-gap}
Theorems~\ref{thm:np-single-upper}, \ref{thm:np-single-lower} and~\ref{thm:np-collective} give the non-adaptive single-copy rate $\Theta(m^{3/2}/r^2)$ for $r\le\frac12m^{-3/4}$, with constants $1/5$ and $3532$, and the collective rate $\Theta(m/r^2)$ for $m\ge2$ and $r\le0.547/\sqrt m$, with constants $1/2$ and $442$. So for $m\ge2$ and $r\le\frac12m^{-3/4}$ the ratio of the single-copy and collective rates is $\Theta(\sqrt m)$, as in Corollary~\ref{cor:separation}, and the single-copy rate is attained by a protocol that uses only hopping and occupation readout. Adaptive single-copy protocols are not covered for Problem~\ref{prob:np-test}. The upper bounds hold for all $r\le1$. The single-copy lower bound is proved here only for $r\le\frac12m^{-3/4}$, by the worst-case remainder bound (the argument of Theorem~\ref{thm:blocks-small}). Extending it to $r\le c/\sqrt m$ needs the prior-averaged remainder of Lemma~\ref{lem:avg-remainder} for the prior on the sphere of $V$, whose symmetry group $U(m)$ is smaller than $O(2m)$; the coefficients of degree $2\ell$ are then no longer uncorrelated with equal variances. We have not proved that extension; see Conjecture~\ref{conj:np-local} in Appendix~\ref{app:np}.
\end{remark}


\subsection{Entropy}

The entropy deficit of $\rho_\theta$ is quadratic in $\|\theta\|_2$, so an entropy estimator of accuracy $r^2/5$ is a test.

\begin{lemma}[Entropy gap]\label{lem:entropy-gap}
For every $\theta\in\R^p$, with $R=\|\theta\|_2$,
\[
\frac{R^2}2-\frac{R^4}4\le m\ln2-S(\rho_\theta)\le\frac{R^2}2 .
\]
In particular, for $\|\theta\|_2=r\le\frac12$ the deficit is at least $7r^2/16$, and a procedure that estimates the entropy to additive error $r^2/5$ with probability at least $2/3$, on $I/d$ and on every $\rho_\theta$ with $\|\theta\|_2=r$, solves Problem~\ref{prob:test} with the same copies and measurements.
\end{lemma}

\begin{corollary}[Entropy lower bounds]\label{cor:entropy}
Consider procedures that estimate the von Neumann entropy (in nats) of every mixed fermionic Gaussian state on $m$ modes to additive error $\eps$ with probability at least $2/3$.
\begin{romanlist}
\item Non-adaptive, blocks of at most $k$ copies, $1\le k\le2m-1$, and $0<\eps\le1/(20\sqrt k\,m^{3/2})$: $N>m^{3/2}/(25\eps\sqrt k)$.
\item Non-adaptive single copy, $m\ge4$, $0<\eps\le\min\{1/20,\sqrt m/1152000\}$: $N>m^{3/2}/(25\eps)$.
\item Non-adaptive single copy with Gaussian outcome states as in Proposition~\ref{prop:gaussian-outcomes}, $m\ge4$ and $0<\eps\le\min\{1/20,\sqrt m/1445\}$: $N>m^{3/2}/(25\eps)$.
\item Collective, $m\ge2$, $0<\eps\le0.0598/\sqrt p$: $n>\sqrt p/(10\eps)\ge m/(10\eps)$.
\item Non-adaptive, blocks of at most $k$ copies, $m\ge2$, $1\le k\le m$ and $0<\eps\le1/(125m)$: $N>0.0072\,m^{3/2}/(\eps\sqrt k)$.
\item Adaptive single copy, $m\ge2$ and $0<\eps\le1/(125m)$: $N>m^{3/2}/(100\,\eps)$.
\end{romanlist}
\end{corollary}

Near the maximally mixed state the deficit is $\|\Gamma\|_\F^2/4=s/2$ up to a quartic error, and both tests estimate $s$ without bias. This gives matching local estimation rates.

\begin{theorem}[Local entropy estimation]\label{thm:entropy-local}
Let $m\ge1$, $0<r\le0.2/\sqrt m$ and $\eps=r^2/5$. Consider estimating $S(\rho_\theta)$ to additive error $\eps$ with probability at least $2/3$, uniformly over the ball $\|\theta\|_2\le2r$.
\begin{romanlist}
\item A collective procedure does this with at most $2716\,m/\eps+2$ copies.
\item A non-adaptive single-copy procedure with Gaussian measurements does this with at most $7680\,m^{3/2}/\eps+38400$ copies.
\item If $m\ge2$, every collective procedure needs more than $\sqrt p/(10\eps)\ge m/(10\eps)$ copies.
\item If $m\ge440$, every non-adaptive single-copy procedure needs more than $m^{3/2}/(25\eps)$ copies.
\item If $m\ge2$, every adaptive single-copy procedure needs more than $m^{3/2}/(100\,\eps)$ copies.
\end{romanlist}
\end{theorem}

\begin{remark}[What the entropy results do and do not give]
Corollary~\ref{cor:entropy} supplies lower bounds of the kind that Ref.~\cite{CFGLMWW2026} notes are missing, for the entropy of fermionic Gaussian states, in the stated measurement models and accuracy ranges. Theorem~\ref{thm:entropy-local} shows that these lower bounds are tight for local estimation near the maximally mixed state, at accuracies of order $r^2$. It does not give an estimator of the entropy of an arbitrary Gaussian state to arbitrary accuracy, where the deficit is no longer close to $\|\Gamma\|_\F^2/4$; nor does it concern the full spectrum of $\Gamma$, or the bosonic case. Lemma~\ref{lem:entropy-gap} turns entropy estimators into tests, not conversely. For unstructured $d$-dimensional states the optimal entropy-estimation rate with collective measurements is known~\cite{ChenGaoWang2026,Wang2026,FanizzaODonnellWadhwa2026}, unentangled spectrum and R\'enyi-entropy estimation can beat full tomography~\cite{PelecanosTanTangWright2025}, and the local risk of entropy estimation near the maximally mixed state under single-copy measurements is determined in~\cite{Song2026}.
\end{remark}

\section{A circuit for the collective test}\label{sec:circuit}

The collective test of Theorem~\ref{thm:coll-upper} is one spectral measurement of the observable $T$ on all copies. This section shows that it can be carried out by an explicit circuit: phase estimation on a qubitized walk built from a linear-combination-of-unitaries (LCU) block-encoding of $T$. Every step is proved and every gate is counted. The notation of this section is local: $q$ is the number of phase-estimation qubits, $Q=2^q-1$, $e$ is an integer, $\lambda_T$ is the normalisation of the block-encoding, and $W$ is the walk operator.

\paragraph{Gate model.}
Qubits have all-to-all connectivity. We count Toffoli gates and Clifford gates ($H,S,X,Y,Z$, CNOT, CZ, CY) separately.
The only other gates are $q$ single-qubit $z$-rotations in the final semiclassical Fourier transform.
\begin{itemize}
\item A Toffoli gate equals seven $T/T^\dagger$ gates, six CNOTs and two Hadamards \cite[Fig.~4.9]{NielsenChuang}; we
  also checked this identity numerically.
\item A controlled swap (Fredkin gate) is $\mathrm{CNOT}\cdot\mathrm{Toffoli}\cdot\mathrm{CNOT}$.
\end{itemize}
No fault-tolerance overhead is included.

\subsection{The observable}\label{sec:circuit-observable}

Let $m\ge1$ and $p=m(2m-1)$. On one copy, $c_1,\dots,c_{2m}$ are Majorana operators in the Jordan--Wigner (JW)
encoding: $c_{2l-1}=Z^{\otimes(l-1)}\otimes X$ and $c_{2l}=Z^{\otimes(l-1)}\otimes Y$ on qubits $1,\dots,l$. Put
$B_{jk}=ic_jc_k$ for $j\ne k$, so that $B_{kj}=-B_{jk}$; the index $a$ runs over the $p$ pairs $j<k$.

Theorem~\ref{thm:coll-upper} uses $2t$ copies, split into halves $A=\{A_1,\dots,A_t\}$ and $B=\{B_1,\dots,B_t\}$, and the observable
\begin{equation}\label{eq:T}
  T=\sum_{a}\bar F_a^A\bar F_a^B
   =\frac1{t^2}\sum_{a}\sum_{u,u'=1}^{t}B_a^{(A_u)}B_a^{(B_{u'})},\qquad
  \bar F_a^H=\frac1t\sum_{h\in H}B_a^{(h)},
\end{equation}
where $X^{(h)}$ denotes $X$ acting on copy $h$. Each copy occupies its own $m$ qubits.

\begin{lemma}[Expansion, normalisation, Casimir form]\label{lem:T-expansion}
\leavevmode
\begin{enumerate}
\item[(i)] Each $B_a^{(h)}$ is $\pm$ a Pauli string on the qubits of copy $h$, of weight at most $m$. The same operator
  results if one JW ordering is used for all $2tm$ modes.
\item[(ii)] $T=t^{-2}\sum_{i=1}^{pt^2}\Pi_i$, where $\Pi_i=B_a^{(A_u)}B_a^{(B_{u'})}$ runs over $pt^2$ distinct Hermitian
  Pauli strings of weight at most $2m$, each with coefficient $+t^{-2}$. Hence the LCU $1$-norm is $p$ and $\|T\|\le p$.
\item[(iii)] Put $C_H=\sum_a\bigl(G^H_a\bigr)^2$ with $G^H_a=\sum_{h\in H}B_a^{(h)}$. Then
  $T=(C_{A\cup B}-C_A-C_B)/(2t^2)$, and $C_A$, $C_B$, $C_{A\cup B}$ commute pairwise.
\item[(iv)] In the maximally mixed state, $\E_0T=0$ and $\Var_0T=p/t^2$.
\end{enumerate}
\end{lemma}

\begin{proof}
(i) For $j<k$ the $Z$ strings of $c_j$ and $c_k$ cancel below the mode of $c_j$. So $ic_jc_k$ is $\pm$ a Pauli string
on the modes from that of $c_j$ to that of $c_k$, of weight at most $m$. Under a single JW ordering of all $2tm$ modes,
both Majoranas of copy $h$ acquire the same extra string of $Z$'s on the earlier copies, and it cancels in the product.

(ii) Write $B_a^{(h)}=\sigma_aP_a^{(h)}$ with $\sigma_a=\pm1$ and $P_a$ a Pauli string. Then
\[
  B_a^{(A_u)}B_a^{(B_{u'})}=\sigma_a^2P_a^{(A_u)}P_a^{(B_{u'})}=P_a^{(A_u)}P_a^{(B_{u'})},
\]
a Pauli string supported on the two copies. Two such
strings coincide only if their triples $(a,u,u')$ coincide, because the $P_a$ are distinct on one copy. The norm bound is
the triangle inequality.

(iii) Operators on different copies commute and $(B_a^{(h)})^2=I$. Hence $C_{A\cup B}=C_A+C_B+2\sum_aG^A_aG^B_a$, and
$\sum_aG^A_aG^B_a=t^2T$. For commutation:
\begin{itemize}
\item the operators $\tfrac12G^A_a$ satisfy the $\mathfrak{so}(2m)$ commutation relations, and $C_A$ is four times the
  corresponding quadratic Casimir, so $C_A$ commutes with every $G^A_a$;
\item $C_A$ commutes with every $G^B_a$, because they act on different copies.
\end{itemize}
So $C_A$ commutes with $C_{A\cup B}$. The same argument applies to $C_B$, and $[C_A,C_B]=0$ holds trivially.

(iv) The $\Pi_i$ are traceless and pairwise orthogonal for $\tau=\Tr/2^{2tm}$. So $\tau(T)=0$ and
$\tau(T^2)=t^{-4}\cdot pt^2$.
\end{proof}

\begin{remark}[Spectrum]\label{rem:casimir}
The operator $C_H$ acts on an irreducible component of highest weight $\omega$ as $4\langle\omega,\omega+2\varrho\rangle$,
with $\varrho=(m-1,\dots,1,0)$. The constant is fixed by the spinor representation, where $C_{\{h\}}=pI$ and
$4\langle\omega,\omega+2\varrho\rangle=p$ for $\omega=(\tfrac12,\dots,\tfrac12,\pm\tfrac12)$.

The weights occurring in the $|H|$-fold tensor power of the spinor satisfy $\omega_i\in\tfrac12\mathbb Z$ and
$\omega_1\le|H|/2$. Consequently:
\begin{itemize}
\item $C_H$ has integer spectrum, and so does $2t^2T$;
\item $-m-2m(m-1)/t\le T\le 2m+2m(m-1)/t$;
\item for $t\ge m$, $\|T\|=O(m)$, far below the LCU norm $p$, while for $t=1$ the lower bound $-p$ is attained.
\end{itemize}
These facts are not used in Theorem~\ref{thm:circuit}. We verified them numerically for $m\le3$, $t\le3$.
\end{remark}

\subsection{Block-encoding, walk and phase estimation}\label{sec:circuit-qubitization}

Let $\ell_m=\lceil\log_22m\rceil$ and $N_2=2^{\ell_m}$, so that $2m\le N_2<4m$. Let $t=2^{\ell_t}$ be a power of two. The
label register holds $(j,k,u,u')\in[N_2]^2\times[t]^2$ in $\ell_L=2\ell_m+2\ell_t$ qubits; Majorana indices
$j,k\in\{0,\dots,N_2-1\}$ are $0$-based here.

The PREPARE state is
\[
  \ket G=H^{\otimes\ell_L}\ket{0^{\ell_L}}=\frac1{Nn}\sum_{j,k,u,u'}\ket{j,k,u,u'},
\]
and the SELECT operator is
$\mathrm{SEL}=\sum_{j,k,u,u'}\ket{j,k,u,u'}\!\bra{j,k,u,u'}\otimes U_{jkuu'}$, where
\[
  U_{jkuu'}=\begin{cases}
  B_{jk}^{(A_u)}B_{jk}^{(B_{u'})}, & j\ne k\text{ and }j,k<2m\quad(\text{valid label}),\\[2pt]
  (-1)^{j}\,I, & \text{otherwise}\quad(\text{invalid label}).
  \end{cases}
\]

\begin{lemma}[Block-encoding]\label{lem:blockenc}
$\mathrm{SEL}$ is a Hermitian unitary, so $\mathrm{SEL}^2=I$, and
\[
  (\bra G\otimes I)\,\mathrm{SEL}\,(\ket G\otimes I)=T/\lambda_T,\qquad\lambda_T=\frac{N_2^2}{2}\in[2m^2,8m^2).
\]
In particular $\|T\|\le p<\lambda_T$. If $2m$ is a power of two, then $\lambda_T=2m^2=p+m$.
\end{lemma}

\begin{proof}
Every $U_{jkuu'}$ is a Hermitian unitary. For a valid label it is a product of two commuting Hermitian Pauli strings on
different copies; for an invalid label it is $\pm I$.

The block equals $(N_2t)^{-2}\sum U_{jkuu'}$. We treat the two kinds of label separately.
\begin{itemize}
\item \emph{Invalid labels.} They form the grid $[N_2]^2$ minus the $2m(2m-1)$ valid pairs. Over each of the sets
  $\{j=k\}$, $\{j\ne k\}$ and $\{j\ne k,\ j,k<2m\}$ the sign $(-1)^j$ sums to zero, because $N_2$ and $2m$ are even. So
  the invalid labels contribute nothing.
\item \emph{Valid labels.} Since $B_{kj}^{(\cdot)}B_{kj}^{(\cdot)}=B_{jk}^{(\cdot)}B_{jk}^{(\cdot)}$, each pair $a$
  occurs twice, and the valid labels contribute $(N_2t)^{-2}\cdot2t^2T=2T/N_2^2$.
\end{itemize}
The range of $\lambda_T$ follows from $2m\le N_2<4m$.
\end{proof}

\begin{lemma}[Qubitized walk; cf.\ \cite{LowChuang2019,Babbush2018}]\label{lem:walk}
Let $\mathcal R=2\ket G\!\bra G\otimes I-I$ and $W=\mathcal R\,\mathrm{SEL}$. Let $T\psi=y\psi$ with $\|\psi\|=1$, put $x=y/\lambda_T$
(so $|x|<1$), and let $\mathsf u=\ket G\otimes\psi$ and $\mathsf v=\mathrm{SEL}\,\mathsf u$.
\begin{enumerate}
\item[(i)] The span $\mathcal V_\psi=\operatorname{span}\{\mathsf u,\mathsf v\}$ is two-dimensional and $W$-invariant.
\item[(ii)] On $\mathcal V_\psi$, $W$ has eigenvalues $e^{\pm i\phi}$ with $\phi=\arccos x\in(0,\pi)$ and orthonormal
  eigenvectors $\mathsf w_\pm$. Hence $\mathsf u=\alpha_+\mathsf w_++\alpha_-\mathsf w_-$ with
  $|\alpha_+|^2+|\alpha_-|^2=1$.
\item[(iii)] If $\psi\perp\psi'$ are eigenvectors of $T$, then $\mathcal V_\psi\perp\mathcal V_{\psi'}$.
\end{enumerate}
\end{lemma}

\begin{proof}
By Lemma~\ref{lem:blockenc}, $(\ket G\!\bra G\otimes I)\mathsf v=\ket G\otimes(T/\lambda_T)\psi=x\mathsf u$. Hence
$\langle\mathsf u,\mathsf v\rangle=x$, and
\[
  W\mathsf u=\mathcal R\mathsf v=2x\mathsf u-\mathsf v,\qquad W\mathsf v=\mathcal R\,\mathrm{SEL}^2\mathsf u=\mathcal R\mathsf u=\mathsf u.
\]
The vectors $\mathsf u,\mathsf v$ are linearly independent because $|x|<1$. In the basis $(\mathsf u,\mathsf v)$, $W$
acts by the matrix $\left(\begin{smallmatrix}2x&1\\-1&0\end{smallmatrix}\right)$, whose characteristic polynomial
$\mu^2-2x\mu+1$ has the roots $e^{\pm i\arccos x}$. Since $W$ is unitary, eigenvectors for distinct eigenvalues are
orthogonal; this proves (i) and (ii).

For (iii): $\langle\mathsf u,\mathsf u'\rangle=\langle\psi,\psi'\rangle=0$ and
$\langle\mathsf v,\mathsf v'\rangle=\langle\mathsf u,\mathsf u'\rangle=0$. Also
$\langle\mathsf u,\mathsf v'\rangle=\langle\psi,(T/\lambda_T)\psi'\rangle=0$, and likewise
$\langle\mathsf v,\mathsf u'\rangle=0$.
\end{proof}

\begin{lemma}[Phase estimation; cf.\ {\cite[\S5.2.1]{NielsenChuang}}]\label{lem:qpe}
Let $W\mathsf w=e^{2\pi i\varphi}\mathsf w$. Run textbook phase estimation with $q$ control qubits: Hadamards,
controlled $W^{2^i}$ for $0\le i<q$, the inverse Fourier transform, and measurement of $x\in\{0,\dots,2^q-1\}$. Then for
every integer $e\ge2$,
\[
  \Pr\Bigl[\operatorname{dist}_{\mathbb R/\mathbb Z}\bigl(x/2^q,\varphi\bigr)>(e+1)/2^q\Bigr]\le\frac1{2(e-1)} .
\]
The outcome law is unchanged if the inverse Fourier transform is replaced by its semiclassical form, which measures the
control qubits one at a time and applies one classically chosen $z$-rotation to each before its measurement.
\end{lemma}

\begin{proof}
Write $2^q\varphi=b+\delta'$ with $b\in\mathbb Z$ and $\delta'\in[0,1)$. The outcome $x\equiv b+l$, with
$l\in(-2^{q-1},2^{q-1}]$, has amplitude of modulus
\[
  \Bigl|2^{-q}\sum_{k<2^q}e^{2\pi ik(\delta'-l)/2^q}\Bigr|
  =\frac{|1-e^{2\pi i(\delta'-l)}|}{2^q\,|1-e^{2\pi i(\delta'-l)/2^q}|}
  \le\frac{1}{2|l-\delta'|}.
\]
Here we used $|1-e^{2\pi iy}|\ge4|y|$ for $|y|\le\tfrac12$. Summing the squares over $|l|\ge e+1$ gives at most
\[
  \tfrac14\sum_{l\ge e+1}\bigl[(l-1)^{-2}+l^{-2}\bigr]\le\tfrac12\sum_{l\ge e}l^{-2}\le\frac1{2(e-1)}.
\]
If $|l|\le e$, the distance from $x/2^q$ to $\varphi$ is at most $(e+1)/2^q$.

The semiclassical form follows from the deferred-measurement principle \cite[\S4.4]{NielsenChuang}: a controlled gate
whose control qubit is measured immediately afterwards may be replaced by a classically controlled gate. The
classically controlled phase gates acting on one qubit merge into a single $z$-rotation.
\end{proof}

\begin{corollary}[Estimating $T$]\label{cor:estimate}
Let $\rho$ be any state of the $2t$ copies, and let $\mu_\rho$ be the spectral measure of $T$ in $\rho$. Run
Lemma~\ref{lem:qpe} for the walk $W$ on the input $\ket G\!\bra G\otimes\rho$, and output
$\hat y=\lambda_T\cos(2\pi x/2^q)$. For $e\ge2$ put $\Delta=2\pi\lambda_T(e+1)/2^q$. Then for every real $\xi$,
\[
  \Pr[\hat y>\xi]\le\mu_\rho\bigl((\xi-\Delta,\infty)\bigr)+\tfrac1{2(e-1)},\qquad
  \Pr[\hat y\le\xi]\le\mu_\rho\bigl((-\infty,\xi+\Delta]\bigr)+\tfrac1{2(e-1)}.
\]
\end{corollary}

\begin{proof}
First let $\rho=\ket\psi\!\bra\psi$ with $T\psi=y\psi$. By Lemma~\ref{lem:walk}(ii), the input is
$\alpha_+\mathsf w_++\alpha_-\mathsf w_-$. The phase-estimation circuit acts diagonally on the orthonormal $\mathsf w_\pm$,
so the outcome law is the $|\alpha_\pm|^2$-mixture of the laws for the phases $\pm\phi/2\pi$. On the event of
Lemma~\ref{lem:qpe}, $|\hat y-y|=\lambda_T|\cos(2\pi x/2^q)-\cos(\pm\phi)|\le\Delta$, because $\cos$ is even, $2\pi$-periodic
and $1$-Lipschitz. So $\Pr[|\hat y-y|>\Delta]\le1/(2(e-1))$.

For a general pure state $\psi=\sum_y\beta_y\psi_y$, expanded in an orthonormal eigenbasis of $T$, the subspaces
$\mathcal V_{\psi_y}$ are mutually orthogonal and $W$-invariant (Lemma~\ref{lem:walk}(iii)). The outcome law is therefore
$\sum_y|\beta_y|^2$ times the eigenvector laws. By linearity the outcome law for $\rho$ is
$\int\mu_\rho(dy)\,\mathcal L_y$, where each $\mathcal L_y$ is the law for an eigenvector with eigenvalue $y$.

Finally, $\Pr[\hat y>\xi]\le\mu_\rho((\xi-\Delta,\infty))+\sup_y\mathcal L_y(|\hat y-y|>\Delta)$, and the second bound
is proved in the same way.
\end{proof}

\subsection{The walk as a circuit}\label{sec:circuit-gates}

\begin{lemma}[One controlled walk step]\label{lem:gates}
Let $\ell_t=\log_2t$. The operation $\ket0\!\bra0\otimes I+\ket1\!\bra1\otimes W$ can be implemented exactly, without
rotations, using at most $\mathrm{Tof}_W$ Toffoli gates (Fredkin gates included) and at most $\mathrm{Cl}_W$ Clifford
gates, where
\begin{align*}
  \mathrm{Tof}_W&=4tm+16t\ell_t+16m\ell_m+4\ell_m^2+12\ell_m+8\ell_t+9,\\
  \mathrm{Cl}_W&=8tm+8t\ell_t+8t+8m^2+16m\ell_m+8\ell_m^2+16\ell_m+16\ell_t+40.
\end{align*}
Besides the $2tm$ system qubits and the control qubit, it uses at most $2m+4\ell_m+4\ell_t+7$ further qubits, the
label register included. All of them except the label register return to $\ket0$.
\end{lemma}

\begin{proof}
Let $\kappa$ be the control qubit. Let $\mathrm{AND}_L$ write the conjunction of $L$ literals into a target bit, using a
Toffoli chain through $L-2$ clean work qubits that is uncomputed at once. It costs $\max(0,2L-3)$ Toffolis, and $X$
gates set the polarity of the literals.

\emph{Controlled $\mathrm{SEL}$.} Five steps.
\begin{enumerate}
\item \emph{Swap in.} For each $u\in[t]$: compute the flag $f=[\text{register }u\text{ holds }u]$ with
  $\mathrm{AND}_{\ell_t}$; apply $m$ Fredkin gates controlled by $f$ that exchange copy $A_u$ with an $m$-qubit work
  register $W_A$; uncompute $f$. Do the same for $u'$, the copies $B_{u'}$ and a register $W_B$. Exactly one flag fires,
  so the product of the controlled swaps is the selected swap.
\item \emph{Validity.} Compute $[j<2m]$ and $[k<2m]$ by comparison with the classical constant $2m$ (only when
  $N_2>2m$), and $[j\ne k]$ (CNOTs followed by $\mathrm{AND}_{\ell_m}$). Compute their conjunction ``valid'', and
  $v=\text{valid}\wedge\kappa$.
\item \emph{Majorana strings.} For each $k_0\in\{0,\dots,2m-1\}$: compute $g=[k=k_0]\wedge v$ with
  $\mathrm{AND}_{\ell_m+1}$; apply the JW string of $c_{k_0}$ to $W_A$ and to $W_B$, controlled by $g$, using at most
  $2m$ CNOT, CZ and CY gates; uncompute $g$. Then repeat with $j$ in place of $k$. When $v=1$ this applies
  $(c_jc_k)^{(W_A)}(c_jc_k)^{(W_B)}$.
\item \emph{Phases.} Apply $Z$ on $v$; this supplies the factor $i^2=-1$ in $B_{jk}B_{jk}=-(c_jc_k)(c_jc_k)$. Apply one
  doubly controlled $Z$ on $(\kappa,\neg\text{valid},j_{\mathrm{lsb}})$, which costs one Toffoli and gives the sign
  $(-1)^j$ of the invalid labels.
\item \emph{Uncompute and swap out.} Undo step~2, then repeat step~1.
\end{enumerate}
If $\kappa=0$, the only gates that act are swaps, which cancel. If $\kappa=1$, the circuit applies $\mathrm{SEL}$.

\emph{Controlled reflection.} Apply $H^{\otimes\ell_L}$, then $Z_\kappa$, then a phase $-1$ on the event
$\{\kappa=1,\ \text{label}=0\}$ (one $\mathrm{AND}_{\ell_L}$ and one CZ), then $H^{\otimes\ell_L}$ again. This applies
$2\ket G\!\bra G-I$ when $\kappa=1$ and $I$ when $\kappa=0$.

\emph{Counting.} Steps~1 and~5 use $4t\bigl(m+2\max(0,2\ell_t-3)\bigr)$ Toffolis. Steps~2--4 use at most
$8m(2\ell_m-1)+4\ell_m^2+4\ell_m+9$, and the reflection uses $2(2\ell_L-3)$. Their sum is at most $\mathrm{Tof}_W$. The
Clifford count is obtained in the same way. The work qubits of the two parts are shared.
\end{proof}

\paragraph{Numerical verification.}
We generated these circuits gate by gate and simulated them qubit by qubit for $(m,t)=(3,1)$, which exercises the
comparators, and $(m,t)=(2,2)$, which exercises the swaps. They agree with the abstract $\kappa$-controlled
$\mathrm{SEL}$ and reflection up to floating-point rounding, and the ancillas return to $\ket0$. Over
$m\in\{1,\dots,12,16,20,32,40\}$ and $t=2^0,\dots,2^{10}$ with $tm\le6000$, the exact gate counts never exceed the bounds of Lemma~\ref{lem:gates}; the largest
ratios are $0.91$ for Toffoli gates and $0.95$ for Clifford gates.

\subsection{The test and its cost}\label{sec:circuit-theorem}

Recall $b_\star=\tanh^2(1)$, and put $a_0=b_\star r^2$.

\begin{theorem}[Collective test with an explicit circuit]\label{thm:circuit}
Let $m\ge1$ and $0<r\le1$. Choose the parameters as follows:
\begin{itemize}
\item $t_*=\lceil256\sqrt p/a_0\rceil$ and $t=2^{\lceil\log_2t_*\rceil}$, and take $2t$ copies;
\item $\delta=a_0/8$, $e=11$ and $q=\lceil\log_2(24\pi\lambda_T/\delta)\rceil$, with $\lambda_T=N_2^2/2$ as in
  Lemma~\ref{lem:blockenc};
\item synthesise each of the $q$ rotations of the semiclassical Fourier transform to operator-norm accuracy
  $\varepsilon_{\rm s}=1/(100q)$.
\end{itemize}
Run Corollary~\ref{cor:estimate} on $\ket G\otimes\rho^{\otimes2t}$, and reject the null hypothesis if and only if
$\hat y>a_0/2$. Then, for Problem~\ref{prob:test}:
\begin{enumerate}
\item[(a)] the type-I error is below $0.061$ and the type-II error is below $0.285$, so both are below $1/3$;
\item[(b)] the copy count is $2t<4t_*<2500\,m/r^2+4=O(m/r^2)$;
\item[(c)] the circuit makes $Q=2^q-1<48\pi\lambda_T/\delta<1.67\times10^4\,m^2/r^2$ controlled walk steps;
\item[(d)] it uses at most $Q\,\mathrm{Tof}_W$ Toffoli gates, $Q\,\mathrm{Cl}_W+3q$ Clifford gates and $q$ single-qubit
  $z$-rotations, with $\mathrm{Tof}_W$ and $\mathrm{Cl}_W$ as in Lemma~\ref{lem:gates};
\item[(e)] its $T$-count is at most $7Q\,\mathrm{Tof}_W+q\,\mathrm{T}_{\rm rot}(\varepsilon_{\rm s})$, where $\mathrm{T}_{\rm rot}(\varepsilon)$ is the
  $T$-count of a $z$-rotation to accuracy $\varepsilon$. Here $\mathrm{T}_{\rm rot}(\varepsilon)=O(\log^{3.97}(1/\varepsilon))$
  unconditionally, by the Solovay--Kitaev algorithm \cite{DawsonNielsen2006}. In the typical case, and under the
  number-theoretic hypothesis of \cite{RossSelinger2016}, $\mathrm{T}_{\rm rot}(\varepsilon)=3\log_2(1/\varepsilon)+O(\log\log(1/\varepsilon))$;
\item[(f)] the total gate count, and in particular the $T$-count, is $O\bigl(m^3(m+\log(m/r))/r^4\bigr)$;
\item[(g)] it uses at most $2tm+q+2m+4\ell_m+4\ell_t+8=O(m^2/r^2)$ qubits;
\item[(h)] its depth is at most its gate count, that is $O\bigl(Qt(m+\log t)\bigr)$, because the walk steps run
  sequentially.
\end{enumerate}
\end{theorem}

\begin{proof}
Let $\mu_0$ and $\mu_\theta$ be the spectral measures of $T$ in the states $(I/2^m)^{\otimes2t}$ and
$\rho_\theta^{\otimes2t}$.

\emph{Phase-estimation and synthesis errors.} Since $2^q\ge24\pi\lambda_T/\delta=2\pi\lambda_T(e+1)/\delta$,
Corollary~\ref{cor:estimate} holds with $\Delta\le\delta$ and failure probability at most $1/(2(e-1))=0.05$. Replacing
the $q$ ideal rotations by their $\varepsilon_{\rm s}$-approximations changes the outcome law by at most
$q\varepsilon_{\rm s}=0.01$ in total variation. This is a hybrid argument: each replacement moves the state by at most
$\varepsilon_{\rm s}$ in norm, and classical feed-forward does not increase the distance.

\emph{Type-I error.} By Lemma~\ref{lem:T-expansion}(iv), Chebyshev's inequality and $t\ge t_*\ge256\sqrt p/a_0$,
\[
  \Pr\nolimits_0[\text{reject}]\le\mu_0\bigl([3a_0/8,\infty)\bigr)+0.06
  \le\frac{p/t^2}{(3a_0/8)^2}+0.06\le\frac{64}{9\cdot256^2}+0.06<0.061 .
\]

\emph{Type-II error.} Let $\|\theta\|_2=r$. As in the proof of Theorem~\ref{thm:coll-upper}, $s\ge a_0$; by Lemma~\ref{lem:variance}, $\E T=s$ and
$\Var T\le8s/t+16p/t^2$. Since $s\ge a_0$, the event $\{y\le5a_0/8\}$ implies $|y-s|\ge3s/8$.
Chebyshev's inequality, together with $ns\ge256\sqrt p\ge256$, gives
\[
  \Pr\nolimits_\theta[\text{accept}]\le\frac{8s/t+16p/t^2}{(3s/8)^2}+0.06
  \le\frac{64}{9}\Bigl(\frac1{32}+\frac1{4096}\Bigr)+0.06<0.285 .
\]

\emph{Resources.}
\begin{itemize}
\item (b): $t<2t_*$, $\sqrt p\le\sqrt2\,m$ and $b_\star>0.58$.
\item (c): $2^q<48\pi\lambda_T/\delta=384\pi\lambda_T/(b_\star r^2)$, and $\lambda_T<8m^2$.
\item (d), (e), (g): apply Lemma~\ref{lem:gates} to each of the $Q$ walk steps and add the $2q$ Hadamards and the $q$
  rotations of phase estimation.
\item (f): $Q=O(m^2/r^2)$, $t=O(m/r^2)$ and $\mathrm{Tof}_W=O(tm+t\log t+m\log m)$.
\end{itemize}
\end{proof}

\begin{remark}[Scope and alternatives]\label{rem:circuit-alternatives}
\leavevmode
\begin{enumerate}
\item \emph{Cost.} Theorem~\ref{thm:circuit} gives $\widetilde O(m^4/r^4)$ gates with every step proved. The copy count stays $O(m/r^2)$: the power-of-two rounding of the half-sample size
  and the phase-estimation margin cost a factor of about four over Theorem~\ref{thm:coll-upper}.
\item \emph{Casimir route.} By Remark~\ref{rem:casimir}, $2t^2T$ is an integer combination of three commuting
  Casimirs, each with integer spectrum. Measuring the $\mathfrak{so}(2m)$ irreducible labels on $A$, $B$ and
  $A\cup B$ would yield $T$ exactly, but we know of no efficient circuit for those labels. Phase estimation on each
  Casimir separately needs a block-encoding of $C_H$; it has the same LCU structure as $T$ and a larger normalisation, so
  it gains nothing.
\item \emph{Normalisation.} Since $\|T\|\le2m+2m(m-1)/t$ is smaller than $\lambda_T$ by a factor $\Theta(m)$, a
  block-encoding of $T$ with normalisation $O(m)$ would reduce $Q$ by a factor $\Theta(m)$. Whether one exists is open.
\item \emph{Constants.} The constants are not optimised. Several standard tools would lower them: window-function or
  single-ancilla phase estimation, exact uniform-state preparation (which removes the power-of-two restriction on $t$),
  and the unary iteration of \cite{Babbush2018}.
\end{enumerate}
\end{remark}

\section{Experimental realizations}\label{sec:experiments}

We say where the results apply physically, how the states of Problem~\ref{prob:test} can be prepared, what the theorems predict at sizes available today, and what departures would indicate. We report no experiment.

\paragraph{Where the results apply.} Fermionic Gaussian states are the Gibbs and ground states of quadratic Hamiltonians, that is, of non-interacting fermions. Writing $\rho_\theta\propto e^{-\beta h}$, the radius $r=\|\theta\|_2$ is $\beta$ times the Euclidean norm of the coefficients of $h$ in the basis $B_{ab}$. By Lemma~\ref{lem:entropy-gap} the entropy deficit obeys $r^2/2-r^4/4\le m\ln2-S(\rho_\theta)\le r^2/2$, so at the edge $r=0.2/\sqrt m$ of Theorems~\ref{thm:adaptive},~\ref{thm:blocks-local} and~\ref{thm:blocks-noise} the total deficit is at most $0.02/m$ nats. For a hopping Hamiltonian with amplitude $J$ on a lattice with $\Theta(m)$ bonds the coefficient norm grows like $J\sqrt m$, so this range means $\beta J=O(1/m)$. These states are very close to infinite temperature, and the test asks whether a weak, global departure from complete mixing is present.

\emph{(i) Qubit processors.} Under the Jordan--Wigner map, $m$ modes are $m$ qubits, Gaussian unitaries are matchgate circuits, and occupation numbers are computational-basis outcomes. The test of Theorem~\ref{thm:single-upper} applies, in each of $512$ batches, the Gaussian unitary of a Haar-random frame to $2t$ fresh copies and reads out the computational basis. The rotation compiles into $O(m^2)$ nearest-neighbour gates in depth $O(m)$ on a line, by the Givens-rotation decomposition that Ref.~\cite{JiangEtAl2018} gives for an arbitrary fermionic Gaussian unitary (their Sec.~IV), as used for the same purpose in Ref.~\cite{WanHugginsLeeBabbush2023}. This is the measurement of fermionic classical shadows, with the rotation drawn from all of $O(2m)$ in Ref.~\cite{WanHugginsLeeBabbush2023} and from a discrete Gaussian Clifford ensemble in Ref.~\cite{ZhaoRubinMiyake2021}. Theorem~\ref{thm:single-upper} is proved for Haar-random frames, each used on $2t$ copies; we have not checked whether a discrete ensemble, or a fresh frame per copy, obeys the same variance bound.

\emph{(ii) Ultracold fermionic atoms in optical lattices.} Quantum-gas microscopes resolve single sites of fermionic $^{40}$K~\cite{CheukEtAl2015} and $^6$Li~\cite{ParsonsEtAl2015}, and a quench of the tunnelling followed by imaging is a Gaussian rotation followed by occupation readout. Three caveats apply. First, tunnelling conserves atom number, so only rotations in $U(m)\subset SO(2m)$ are available, and a quench of a fixed lattice Hamiltonian gives only a one-parameter family of them; Haar-random frames in $U(m)$ need site-resolved control of the tunnelling and of the potential. After such a rotation the mean occupations depend only on the number-conserving part of $\Gamma$, and since $\tanh$ is odd a pure pairing $\Theta$ gives a pure pairing $\Gamma$; the test restricted to these frames misses such alternatives, and by Proposition~\ref{prop:np-pairing} every single-copy protocol with number-conserving measurements needs more than $0.33/r^4$ copies to detect them. For the number-conserving family, with $m^2$ parameters instead of $p$, Section~\ref{sec:np} proves the non-adaptive single-copy rate $\Theta(m^{3/2}/r^2)$ for $r\le\frac12m^{-3/4}$, attained with Haar-random frames in $U(m)$ and occupation readout (Theorems~\ref{thm:np-single-upper} and~\ref{thm:np-single-lower}), and the collective rate $\Theta(m/r^2)$ for $m\ge2$ and $r\le0.547/\sqrt m$ (Theorem~\ref{thm:np-collective}); the single-copy lower bound at larger radii (Conjecture~\ref{conj:np-local}) and adaptive protocols are not covered. Second, every $\rho_\theta$ is full-rank and $I/d$ is a grand-canonical mixture, so a mixed state of fixed atom number $0<N<m$ is neither $I/d$ nor any $\rho_\theta$. A window of sites in a larger cloud is approximately grand-canonical; we have not bounded the error. The window must also be at half filling: a filling $\frac12+\delta$ is itself $\rho_\theta$ with $\theta$ along the number operator and $\|\theta\|_2\approx2\sqrt m\,|\delta|$, so $|\delta|$ must be small compared with $r/(2\sqrt m)=0.1/m$. Third, two atoms on one site are lost during imaging through light-assisted collisions~\cite{ParsonsEtAl2015} (see also~\cite{CheukEtAl2015}); with two spin components, where double occupation is possible, the readout is of occupation parity, and a spin-polarised gas avoids this. Photonic and other bosonic Gaussian states are not covered; the bosonic analogue near the vacuum is open (Section~\ref{sec:discussion}, item~(iv)).

Joint measurements on two copies have been performed: Islam \emph{et al.}\ interfered two copies of a bosonic many-body state of $^{87}$Rb atoms to measure its second R\'enyi entropy~\cite{IslamEtAl2015}, and Huang \emph{et al.}\ measured pairs of states of up to $20$ qubits each jointly on a superconducting processor~\cite{HuangEtAl2022}. For fermions, a protocol that measures the two-copy observable $\Lambda=\sum_ac_a\otimes c_a$ of Ref.~\cite{LeoneBittel2026}, which estimates $\|\Gamma\|_\F^2$, is a block protocol with $k=2$, so Theorems~\ref{thm:blocks-small} and~\ref{thm:blocks-local} apply to it within their ranges of $r$.

\paragraph{Preparation on a qubit processor.} In the normal form of Section~\ref{sec:setting}, $\rho_\theta=U_O\big(\bigotimes_j\tfrac12(I+\gamma_jZ_j)\big)U_O^\dagger$, with $U_O$ the Gaussian unitary of $O$. \emph{As a mixture:} in each shot, draw the occupation of normal mode $j$ independently with probabilities $\frac12(1\pm\gamma_j)$, prepare that computational-basis state, and apply $U_O$. This gives exactly $\rho_\theta$, independently in each shot, on $m$ qubits; the null is a uniformly random basis state. \emph{As a reduced state:} $\rho_\theta$ is the reduced state on $m$ modes of a pure Gaussian state on $2m$ modes. Pair each normal mode $j$ with an ancilla mode $j'$ in the state $\cos\phi_j\ket{0_j0_{j'}}+\sin\phi_j\ket{1_j1_{j'}}$, with $\cos2\phi_j=\gamma_j$ up to the sign convention for $Z_j$. This state is Gaussian, and its reduced state on mode $j$ is $\frac12(I+\gamma_jZ_j)$. Then apply $U_O$ to the system modes. With the system modes first in the Jordan--Wigner order, their Majorana operators act only on the first $m$ qubits, so the fermionic and qubit reduced states coincide. By Ref.~\cite{JiangEtAl2018}, a pure Gaussian state on $N=2m$ modes is prepared with $N(N-1)/2=p$ Givens rotations and $N$ particle--hole transformations, in depth at most $2N-1=4m-1$ on a line.

The lower bounds are proved by averaging over the direction of $\theta$: uniformly on the sphere, or from a Gaussian prior on the band for Theorem~\ref{thm:adaptive}. A test that knows the direction needs only $O(1/r^2)$ copies, so an experiment should draw $\theta$ at random and hide it from the analysis.

Unital noise leaves $I/d$ unchanged, so it does not change the behaviour of a test under the null. Global depolarising noise of strength $1-q$ maps $\Gamma$ to $q\Gamma$ and $s$ to $q^2s$, which weakens the signal; the depolarised state is no longer Gaussian, so the variance bound of Lemma~\ref{lem:variance} no longer applies as stated. Non-unital noise moves the null. The threshold of Theorem~\ref{thm:single-upper} is $b_\star r^2/(2(2m-1))$, which at $r=0.2/\sqrt m$ is $4.1\times10^{-4}$ for $m=4$ and $1.5\times10^{-5}$ for $m=20$. A bias $\epsilon$ in the mean of every measured $F_i$ (that is, $\epsilon/2$ in every occupation probability) adds $m\epsilon^2$ to the null mean of $T$, so $\epsilon$ must be well below $10^{-2}$ at $m=4$ and $9\times10^{-4}$ at $m=20$. A random bit flip before each readout, undone classically, makes readout errors symmetric. Bias that arises inside the circuit has to be kept below these levels or calibrated.

\paragraph{The numbers.} Table~\ref{tab:experiment} evaluates the exact copy counts of the theorems at $r=0.2/\sqrt m$ for $m=4,\dots,20$. It shows three things.

\emph{Lower bounds at these sizes.} For non-adaptive single-copy protocols, Theorem~\ref{thm:blocks-small} with $k=1$ gives $N>p/(5r^2\sqrt m)$ for every measurement, with or without ancillas, since its condition $r\le\frac12m^{-3/4}$ holds along $r=0.2/\sqrt m$ for $m\le39$. (Theorem~\ref{thm:single-lower}, which gives the same bound at larger radii, needs $m\ge440$ here.) In the table this bound is $1.06$ to $2.5$ times the collective bound $\sqrt p/(2r^2)$ of Theorem~\ref{thm:coll-lower}. For adaptive single-copy protocols the strongest bound at these sizes is the collective one, on the sphere and on the band alike, since $m^{3/2}/(20r^2)<m/(2r^2)$ for $m<100$. The theorems therefore predict the shape of the separation, not its size at $m\le20$.

\emph{Gaps between proven constants.} The proven upper and lower bounds differ by a factor $512/b_\star\approx883$ for collective tests and $5120/b_\star\approx8.8\times10^3$ for non-adaptive single copies. Against adaptive single copies the lower bound at these sizes is the collective one, and the factor is $9.3\times10^3$ to $2.2\times10^4$ in the table; for $m\ge100$, where Theorem~\ref{thm:adaptive} is the stronger bound, it is about $7\times10^4$.

\emph{Feasibility.} Assume $10^4$ shots per second on a superconducting processor and $0.1$ in a quantum-gas microscope (assumptions, not measured rates). At its proven copy count one run of the random-frame test then takes from $4$ minutes ($m=4$) to $4.3$ hours ($m=20$) on the processor, with $512$ distinct circuits. In the microscope, where only number-preserving rotations are available, the test of Theorem~\ref{thm:np-single-upper} for alternatives without pairing takes $5\times10^3$ to $2.3\times10^5$ hours, while the lower bound of Theorem~\ref{thm:np-single-lower} corresponds to between about half an hour and one day. Whether such an experiment is feasible depends on the true constant, not on the proven one.

\begin{table}[t]
\centering\small
\renewcommand{\arraystretch}{1.2}
\begin{tabular}{@{}rrrrrr@{}}
\toprule
$m$ & $r$ & $n_{\rm coll}>$ & $n_{\rm coll}\le$ & $N_{\rm single}>$ & $N_{\rm single}\le$\\
 & & Thm~\ref{thm:coll-lower} & Thm~\ref{thm:coll-upper} & Thm~\ref{thm:blocks-small}, $k=1$ & Thm~\ref{thm:single-upper}\\
\midrule
 4 & 0.100 & 265 & $2.34\times10^5$ & 280 & $2.47\times10^6$\\
 8 & 0.071 & 1095 & $9.67\times10^5$ & 1697 & $1.50\times10^7$\\
12 & 0.058 & 2492 & $2.20\times10^6$ & 4780 & $4.22\times10^7$\\
16 & 0.050 & 4454 & $3.93\times10^6$ & 9920 & $8.76\times10^7$\\
20 & 0.045 & 6982 & $6.16\times10^6$ & 17441 & $1.54\times10^8$\\
\bottomrule
\end{tabular}
\caption{Proven copy counts at $r=0.2/\sqrt m$, from the exact expressions $n_{\rm coll}>\sqrt p/(2r^2)$, $n_{\rm coll}\le2\lceil128\sqrt p/(b_\star r^2)\rceil$, $N_{\rm single}>p/(5r^2\sqrt m)$ and $N_{\rm single}\le1024\lceil\sqrt m(2m-1)/(b_\star r^2)\rceil$. The lower bound on $N_{\rm single}$ holds for every non-adaptive single-copy protocol by Theorem~\ref{thm:blocks-small} with $k=1$, whose condition $r\le\frac12m^{-3/4}$ holds along $r=0.2/\sqrt m$ for $m\le39$. For adaptive single-copy protocols the best lower bound at these sizes is the collective one.}
\label{tab:experiment}
\end{table}

\paragraph{Expected outcomes.} The number of copies with which the random-frame test reaches success probability $2/3$ should scale as $m^{3/2}/r^2$, that is, as $m^{5/2}$ along $r=0.2/\sqrt m$ (a heuristic from the variance in Lemma~\ref{lem:variance}; at $m\le20$ the theorems fix only the band between the proven bounds). Because the proven constants are three to four orders of magnitude apart, measuring the actual constant is informative: it shows how much of the gap is due to the proofs. Estimating a success probability to a standard error of $0.05$ takes about $90$ repetitions of the whole test at each copy count, so the run times above are per repetition.

Theorem~\ref{thm:blocks-local} concerns non-adaptive protocols that measure blocks of at most $k\le m$ copies jointly, with no quantum memory between blocks, at $r\le0.2/\sqrt m$. Every such protocol needs more than $\max\{m/(2r^2),\,0.036\,m^{3/2}/(\sqrt k\,r^2)\}$ copies. For $k=2$ the second term is $0.025\,m^{3/2}/r^2$, which holds for every $m\ge2$. The best non-adaptive single-copy cost therefore exceeds the best non-adaptive two-copy cost by at most $(3600\,m^{3/2}/r^2+1024)/(0.025\,m^{3/2}/r^2)\approx1.4\times10^5$, at every $m$. At present sizes Theorem~\ref{thm:blocks-small} is stronger: along $r=0.2/\sqrt m$ it applies to blocks of $k\le2m-1$ copies when $mk\le39$, and gives $N>p/(5r^2\sqrt{mk})$. For $k=2$ and $m\le19$ the ratio is then at most $5120\sqrt2/b_\star\approx1.25\times10^4$, and for $7\le m\le19$ two-copy protocols provably need more copies than the collective bound $\sqrt p/(2r^2)$. These constants are large: a two-copy gain that grows like $\sqrt m$, at most a factor $4.5$ at $m\le20$, is consistent with them. Adaptive block protocols are not covered.

If each stored copy is independently replaced by the maximally mixed state at rate $1/T_{\rm mem}$, and a copy is loaded every $\tau$, then $\zeta=\tau/T_{\rm mem}$, and Theorem~\ref{thm:blocks-noise} replaces $k$ by $L=\min\{k,(1-e^{-2\zeta})^{-1}\}\approx T_{\rm mem}/(2\tau)$. A reset to $\ket0$, as in amplitude damping, is not of this kind. With its constant $0.003$, the bound is weaker than the collective bound $m/(2r^2)$ unless $m>2.8\times10^4L$, so it describes large systems, not present ones.

\paragraph{Unexpected outcomes.} The theorems assume the following: independent and identical copies; a null that is exactly $I/d$; alternatives that are exactly $\rho_\theta$, with an unknown direction; non-adaptive protocols, or adaptive single copies against the band or with number-conserving measurements; and $m$ and $r$ in range. A deviation from the predictions shows that one of these assumptions fails.
\begin{romanlist}
\item \emph{The random-frame test needs more copies than Theorem~\ref{thm:single-upper} allows.} The mean of $T$ depends on the state only through $\Gamma$, for any state, but the variance bound uses Wick's theorem. If $s\ge b_\star r^2$ is confirmed independently, an excess points to non-Wick four-point correlations, from interactions or from non-Gaussian noise. The test is then a crude witness of interactions, and the natural follow-up is a dedicated test of Gaussianity~\cite{BittelMeleEisertLeone2025,LyuBu2024,IyerEtAl2026,BrietEtAl2026,WestLarocca2026,YaghubiRadEtAl2026,HaugTurkeshiSierant2026}. Noise that grows with the circuit depth $O(m)$ has the same effect and has to be calibrated first.
\item \emph{A protocol succeeds with fewer copies than a lower bound allows,} for instance a two-copy protocol below the bound of Theorem~\ref{thm:blocks-small} or~\ref{thm:blocks-local}, with hidden, randomly drawn directions. Then an assumption fails: copies that are not independent (drift, heating, or residual excitations acting as a quantum memory between shots), feedback beyond the model, leaked information about $\theta$, or states outside the family, such as a null displaced by non-unital noise.
\end{romanlist}

\paragraph{What is out of reach.} The collective test of Theorem~\ref{thm:circuit} is far beyond present devices. By items (b), (c), (d) and (g) of that theorem, with Lemma~\ref{lem:gates}, it uses $5.2\times10^5$ copies, $2.1\times10^6$ qubits, $4.2\times10^6$ controlled walk steps and $3.3\times10^{14}$ Toffoli gates at $m=4$, $r=0.1$, and $1.7\times10^7$ copies, $3.4\times10^8$ qubits and $4.0\times10^{18}$ Toffoli gates at $m=20$, $r=0.045$. The gate count is $\widetilde O(m^4/r^4)$, which is $\widetilde O(m^6)$ along $r\asymp m^{-1/2}$. Even the copy count, $\Theta(m/r^2)$ copies held jointly, is $\Theta(m^2)$ at that scale. What can be tested now is the single-copy rate, and block protocols with small $k$ against Theorem~\ref{thm:blocks-small} (which applies for $k\le2m-1$ and $mk\le39$ along $r=0.2/\sqrt m$) and the collective bound. The collective rate remains a prediction for fault-tolerant devices.

\section{Discussion and open problems}\label{sec:discussion}

The results establish what joint measurements buy over single-copy protocols for the simplest invariant question about fermionic Gaussian states: a factor $\Theta(\sqrt m)$, against non-adaptive protocols for the sphere $\|\theta\|_2=r$ and against all single-copy protocols, adaptive or not, when the alternatives fill a band. For unstructured qudits the corresponding factor is $\sqrt d$, between the collective rate $\Theta(d/\eps^2)$~\cite{ODonnellWright2015} and the single-copy rate $\Theta(d^{3/2}/\eps^2)$~\cite{BubeckChenLi2020,ChenHuangLiLiu2022}. Here the factor is the square root of the ratio between the dimension $p$ of the parameter space and the Fisher information $m$ that one copy can carry about it. Several questions remain.

\paragraph{Adaptive single-copy protocols.} Ingster's identity factorises only for non-adaptive protocols, and the Gibbs family is not affine, so the qudit argument of~\cite{ChenHuangLiLiu2022}, where the likelihood ratio of every outcome is exactly linear in the perturbation, does not apply directly. Theorem~\ref{thm:adaptive} shows that for the band alternative $r\le\|\theta\|_2\le2r$ adaptivity does not change the rate at the local scale $r\le0.2/\sqrt m$. For stabilizer states, by contrast, adaptivity closes the gap to two-copy measurements completely~\cite{BittelEisertGongMeleSchatzki2026}. The expansion of $\log(1+a_t)$ used in our proof fails at constant radius, because single outcomes can have likelihood ratios near $0$. The argument of He~\cite{He2026}, which uses a hypercube of covariance signs and the information each outcome carries about each sign, avoids that expansion and covers the band at every $r\le0.024$, for all $m$ (Note added, end of the Introduction). Three questions remain open: whether adaptive protocols that only have to reject the sphere $\|\theta\|_2=r$ can beat $m^{3/2}/r^2$; adaptive lower bounds for the band at larger radius, $0.024<r\le1$; and adaptive block protocols.

\paragraph{Blocks.} Theorem~\ref{thm:blocks-local} gives the lower bound for every block size. The matching test is missing.
\begin{conjecture}[Copies versus memory]\label{conj:blocks}
For $m\ge2$, $1\le k\le m$ and $0<r\le0.2/\sqrt m$ there is a non-adaptive protocol in the block model with blocks of at most $k$ copies that solves Problem~\ref{prob:test} with $O\big(m^{3/2}/(\sqrt k\,r^2)\big)$ copies. By Theorem~\ref{thm:blocks-local} the non-adaptive block-model rate would then be $\Theta\big(m^{3/2}/(\sqrt k\,r^2)\big)$.
\end{conjecture}
The conjecture holds at $k=1$ (Theorem~\ref{thm:single-upper}); at $k=m$ it asks for more than Theorem~\ref{thm:coll-upper} gives, since the collective test measures all $\Theta(m/r^2)$ copies jointly. A natural candidate measures, on each block, the joint scores of disjoint groups of modes across the copies of the block, in a random frame. Appendix~\ref{app:group} defines this measurement, shows that its Fisher information per direction grows with the block size where occupation readout stays below one, and gives an exact circuit for it whose size is exponential in $k^2$; a circuit of size polynomial in $k$, and the analysis of the test, are open. Under reset noise the lower bound is Theorem~\ref{thm:blocks-noise}, and whether a test attains $m^{3/2}/(\sqrt L\,r^2)$ is open as well.

\paragraph{Number-preserving operations.} For alternatives without pairing, the single-copy lower bound is proved only for $r\le\frac12m^{-3/4}$; Conjecture~\ref{conj:np-local} in Appendix~\ref{app:np} states the missing range, for $m\ge4$, up to $c/\sqrt m$, and the appendix describes what a proof would need. Adaptive single-copy protocols are not covered for Problem~\ref{prob:np-test}. On the full sphere, the optimal $m$-dependence of the copy count of number-preserving protocols is open: Proposition~\ref{prop:np-pairing} gives $0.33/r^4$, independent of $m$ (Remark~\ref{rem:np-pairing}).

\paragraph{Other open questions.} (i) Lower bounds at constant radius $r$ for blocks of two or more copies, and for adaptive single copies on the band beyond $r=0.024$; for collective measurements the rank-two prior of~\cite{He2026} gives the rate at every $r\le1$. (ii) Estimating the entropy, or the full spectrum of $\Gamma$, to arbitrary accuracy, beyond the local scale $\eps\asymp r^2$. (iii) Estimating $\|\Gamma\|_\F^2$ and the purity away from the maximally mixed state: Lemma~\ref{lem:variance} gives an unbiased estimator of $\|\Gamma\|_\F^2$ for every Gaussian state, and the lower bounds here are local; for unstructured states see~\cite{LeeWadhwa2026,GongHaferkampYeZhang2024}. (iv) The bosonic analogue near the vacuum, where the transfer lemma of~\cite[Prop.~5.7]{Rubin2026b} may carry block-model bounds. (v) Smaller constants, in particular the $480$ of Theorem~\ref{thm:single-lower}. (vi) A cheaper circuit for the collective test: a block-encoding of $T$ with normalisation $O(m)$ would save a factor $m$ in Theorem~\ref{thm:circuit}. (vii) Protocols without a seed. The random-frame test draws its frames from shared randomness; for qudits, single-copy certification without shared randomness needs $\Theta(d^2/\eps^2)$ copies instead of $\Theta(d^{3/2}/\eps^2)$~\cite{LiuAcharya2024}, and the fermionic analogue is open. (viii) The actual constant of the random-frame test at present sizes, which an experiment can measure: the proven constants are three to four orders of magnitude apart (Section~\ref{sec:experiments}).

\appendix

\section{Preliminaries}\label{app:prelim}

\subsection{Pfaffian expansions and the Gaussian overlap}

We use the matching expansion of the Pfaffian of an antisymmetric $2n\times2n$ matrix $M$: $\Pf(M)=\sum_\mu\operatorname{sgn}(\mu)\prod_{\{a<b\}\in\mu}M_{ab}$, over perfect matchings $\mu$ of $[2n]$, where $\operatorname{sgn}(\mu)=(-1)^{\#\text{crossings of }\mu}$ when $\mu$ is drawn as arcs over $1,\dots,2n$. Also $\Pf(M)^2=\det M$, $\Pf(-M)=(-1)^n\Pf(M)$, and $\Pf(OMO^T)=\det(O)\Pf(M)$.

\begin{lemma}[Pfaffian expansion]\label{lem:pf}
For every Gaussian state $\rho$ with covariance $\Gamma$,
\[
d\rho=\sum_S\Pf(\Gamma_S)P_S,
\]
the sum over all even $S\subseteq[2m]$, with $\Pf$ of the empty matrix equal to $1$. In particular $E_\theta=\sum_S\Pf((\Gamma_\theta)_S)P_S$.
\end{lemma}

\begin{proof}
The $P_S$ are a $\tau$-orthonormal basis of the even operators, so $d\rho=\sum_S\Tr(\rho P_S)P_S$, and Wick's theorem gives $\Tr(\rho P_S)=\Pf(\Gamma_S)$~\cite[Eq.~(17)]{Bravyi2005}.
\end{proof}

\begin{lemma}[Gaussian overlap identity; cf.~\cite{FagottiCalabrese2010}, Eqs.~(45)--(46)]\label{lem:overlap}
For $\theta,\theta'\in\R^p$,
\[
F(\theta,\theta'):=\tau(E_\theta E_{\theta'})=d\Tr(\rho_\theta\rho_{\theta'})=\det\big(I-\Gamma_\theta\Gamma_{\theta'}\big)^{1/2},
\]
with the positive square root.
\end{lemma}

This identity is known: it is Eq.~(45) of Fagotti and Calabrese~\cite{FagottiCalabrese2010}, whose correlation matrix is $i$ times ours and whose sign is fixed by their Eq.~(46). We give a short proof in our conventions.

\begin{proof}
Both sides are unchanged when the same orthogonal rotation is applied to the Majoranas; such a rotation is implemented on the even operators by a unitary conjugation, and it maps $\Gamma\mapsto O^T\Gamma O$. So we may assume $\Gamma_{\theta'}=B:=\oplus_jx_jJ$, with $x_j=\tanh\lambda'_j\in[0,1)$. Then $E_{\theta'}=\prod_j(I+x_jZ_j)=\sum_{L\subseteq[m]}x^LP_{S(L)}$, with $x^L=\prod_{j\in L}x_j$ and $S(L)=\bigcup_{j\in L}\{2j-1,2j\}$, and with $A=\Gamma_\theta$ Wick's theorem (Lemma~\ref{lem:pf}) gives
\[
f(x):=\tau(E_\theta E_{\theta'})=\sum_Lx^L\Pf(A_{S(L)}).
\]
Assume first all $x_j\neq0$ and put $Y=B^{-1}=\oplus_j(-1/x_j)J$. In the matching expansion of $\Pf(Y-A)$, the entry $(Y-A)_{2j-1,2j}=-1/x_j-A_{2j-1,2j}$; expand each such factor. A term in which the $Y$-part is taken on the blocks $L^c$ and $-A$ on all other edges is a perfect matching of $S(L)$ by edges of $-A$, together with the edges $\{2j-1,2j\}$, $j\in L^c$. An edge between consecutive integers crosses no other arc, and deleting its endpoints preserves the crossings among the remaining arcs, so the sign of the whole matching is the sign of the matching of $S(L)$. Therefore
\[
\Pf(Y-A)=\sum_L\prod_{j\notin L}\Big(-\frac1{x_j}\Big)\Pf\big((-A)_{S(L)}\big)=\sum_L\prod_{j\notin L}\Big(-\frac1{x_j}\Big)(-1)^{|L|}\Pf(A_{S(L)})=\frac{(-1)^m}{\prod_jx_j}\,f(x).
\]
Squaring, $f(x)^2=\det(B)\det(B^{-1}-A)=\det(I-BA)=\det(I-AB)$. Both sides are polynomials in $x$, so $f^2=\det(I-\Gamma_\theta\Gamma_{\theta'})$ for all $x$. For the sign, replace $x$ by $ux$, $u\in[0,1]$: $f(0)=1$, and $\det(I-uAB)>0$ because $\|uAB\|_\op\le\|A\|_\op\|B\|_\op<1$. So $f(ux)$ never vanishes and stays positive.
\end{proof}

As a check, for one mode $\Gamma=\gamma J$ and $\Gamma'=\gamma'J$ give $\det(I+\gamma\gamma'I_2)^{1/2}=1+\gamma\gamma'=\tau\big((I+\gamma Z)(I+\gamma'Z)\big)$. At $\theta'=\theta$ the identity reads $\tau(E_\theta^2)=\prod_j(1+\gamma_j^2)$.

\subsection{States, measurements and budgets}

For a POVM $\{M_x\}$ on $t$ copies with ancillas in a $\theta$-independent state $\eta$, replace $M_x$ by $\Tr_{\rm anc}[(I\otimes\eta)M_x]$; this does not change the outcome law, so we may assume the POVM acts on the block alone. Drop outcomes with $\Tr M_x=0$, which never occur. Put
\[
q(x)=\tau(M_x),\qquad\sigma_x=\frac{M_x}{\Tr M_x},\qquad\sum_xq(x)\sigma_x=\frac ID,\quad D=d^t,
\]
so $q$ is the null outcome law and each $\sigma_x$ is a state of the block. Continuous outcome sets are handled by replacing sums with integrals.

\begin{lemma}[Averaging]\label{lem:averaging}
For every Hermitian $X$ on the block, $\sum_xq(x)\Tr(\sigma_xX)^2\le\tau(X^2)$.
\end{lemma}
\begin{proof}
$\Tr(\sigma X)^2\le\Tr(\sigma X^2)$ for a state $\sigma$, by Cauchy--Schwarz, and $\sum_xq(x)\sigma_x=I/D$.
\end{proof}

\begin{lemma}[Covariance bound]\label{lem:cov}
For any state $\sigma$ of $M$ modes, its covariance matrix $\Gamma^\sigma_{ab}=\Tr(\sigma\,ic_ac_b)$, $a\ne b$, satisfies $\|\Gamma^\sigma\|_\op\le1$ and $\frac12\|\Gamma^\sigma\|_\F^2\le M$.
\end{lemma}
\begin{proof}
For orthonormal real vectors $x\perp y$, $i(x\cdot c)(y\cdot c)$ is a Hermitian involution, so $|x^T\Gamma^\sigma y|\le1$. Taking $x,y$ in a normal-form pair shows that the normal-form values are at most $1$, and there are $M$ of them.
\end{proof}

On a block of $t$ copies let $G_{ab}=\sum_{c=1}^tB^{(c)}_{ab}$ and $L_\theta=\sum_{a<b}\theta_{ab}G_{ab}=\sum_cK_\theta^{(c)}$. The score of outcome $x$ is $\mu_x=(\Tr(\sigma_xG_{ab}))_{a<b}\in\R^p$, and the Fisher information matrix of the measurement at $\theta=0$ is $I_M=\sum_xq(x)\mu_x\mu_x^T$.

\begin{lemma}[Two budgets at $\theta=0$]\label{lem:budgets}
For every POVM on a block of $t$ copies, $\|I_M\|_\op\le t$ and $\tr I_M\le mt^2$.
\end{lemma}
\begin{proof}
For a unit vector $v\in\R^p$, $v^TI_Mv=\sum_xq(x)\Tr(\sigma_xL_v)^2\le\tau(L_v^2)=t$ by Lemma~\ref{lem:averaging}, since the $B^{(c)}_{ab}$ are $\tau$-orthonormal. For the trace, let $\Gamma^\sigma$ be the $2mt\times2mt$ covariance of a block state $\sigma$. Then $\mu(\sigma)_{ab}=\sum_c\Gamma^\sigma_{(a,c),(b,c)}$, and by Cauchy--Schwarz over $c$ and Lemma~\ref{lem:cov},
$|\mu(\sigma)|^2\le t\sum_c\sum_{a<b}(\Gamma^\sigma_{(a,c),(b,c)})^2\le t\cdot\frac12\|\Gamma^\sigma\|_\F^2\le mt^2$. Average over $x$.
\end{proof}
The trace bound is~\cite[Lemma~3.2]{Rubin2026b} at $\theta=0$, where its constant $C_r$ equals $1$ (for $t=1$,~\cite[Proposition~3.4]{Rubin2026a}); the operator-norm bound is Lemma~\ref{lem:averaging}. The trace bound cannot be improved by much: for every fixed $t$ it is attained up to a factor tending to $1$ as $m\to\infty$~\cite[Theorems~3.6 and~3.8]{Rubin2026b}.

\subsection{The sphere}

\begin{lemma}[Facts about the sphere]\label{lem:sphere}
Let $\theta$ be uniform on the sphere of radius $r$ in $\R^p$.
\begin{romanlist}
\item For $v\in\R^p$, $\E\,e^{v\cdot\theta}\le e^{|v|^2r^2/(2p)}$.
\item For $B\succeq0$ and $c\ge0$ with $2cr^2\|B\|_\op<p$,
\[
\E\,e^{c\theta^TB\theta}\le\det\Big(I-\frac{2cr^2}pB\Big)^{-1/2}\le\exp\Big(\frac{cr^2\tr B/p}{1-2cr^2\|B\|_\op/p}\Big).
\]
\item For a homogeneous polynomial $f$ of degree $2j$, $\E f(\theta)=r^{2j}\E f(g)/(p(p+2)\cdots(p+2j-2))$ with $g\sim N(0,I_p)$.
\end{romanlist}
\end{lemma}
\begin{proof}
(iii) Write $g=|g|u$ with $u$ uniform on the unit sphere and independent of $|g|$, and $\E|g|^{2j}=p(p+2)\cdots(p+2j-2)$.

(i) The odd moments of $v\cdot\theta$ vanish, and by (iii) $\E(v\cdot\theta)^{2j}=|v|^{2j}r^{2j}(2j-1)!!/(p(p+2)\cdots(p+2j-2))\le|v|^{2j}r^{2j}(2j-1)!!/p^j$. Since $(2j-1)!!/(2j)!=1/(2^jj!)$, summing the series gives the claim.

(ii) Let $g\sim N(0,(r^2/p)I_p)$, $g=|g|u$ as above with $\E|g|^2=r^2$. By Jensen's inequality in $|g|^2$, $\E e^{cg^TBg}\ge\E e^{cr^2u^TBu}=\E e^{c\theta^TB\theta}$. The Gaussian integral is the determinant, and $-\frac12\ln\det(I-X)\le\frac12\tr X/(1-\|X\|_\op)$ for $0\preceq X\prec I$.
\end{proof}

\begin{lemma}[Sixth moment]\label{lem:sixth}
For $\theta$ uniform on the sphere of radius $r$ in $\R^p$, $\E\sum_j\lambda_j^6\le960\,r^6/m^2$.
\end{lemma}
\begin{proof}
The eigenvalues of $\Theta$ are $\pm i\lambda_j$, so $\tr\big((\Theta^T\Theta)^3\big)=-\tr\Theta^6=2\sum_j\lambda_j^6$, a homogeneous polynomial of degree $6$. By Lemma~\ref{lem:sphere}(iii) its mean on the sphere is $r^6/(p(p+2)(p+4))$ times its mean when the $\theta_{ab}$ are independent standard normal. Then $\E\Theta_{ab}\Theta_{cd}=\delta_{ac}\delta_{bd}-\delta_{ad}\delta_{bc}$, and Wick's formula writes $\E\tr\Theta^6$ as a sum over the $15$ pairings of the six factors, each giving $2^3$ signed products of Kronecker deltas. Each product, summed over the six indices, is $(2m)^{f}$, where $f$ is the number of index cycles, the faces of a (possibly non-orientable) map with one vertex and three edges, so $f\le4$ by Euler's formula. Hence $|\E\tr\Theta^6|\le120(2m)^4$, and $\E\sum_j\lambda_j^6\le960\,m^4r^6/p^3\le960\,r^6/m^2$ since $p\ge m^2$.
\end{proof}
The constant is far from sharp: by enumerating the Wick sum, $\E\tr(\Theta^T\Theta)^3=5N^4-10N^3+10N^2-5N$ for $N=2m$, which we checked against Monte Carlo at $N=2,3,4,6$; the sphere value of $m^2\E\sum_j\lambda_j^6/r^6$ is close to $5$.

\subsection{Radius and trace distance}

\begin{proof}[Proof of Lemma~\ref{lem:trace-distance}]
In the normal-form frame the eigenvalues of $E_\theta$ are $Y_s=\prod_j(1+s_j\gamma_j)$, $s\in\{\pm1\}^m$, each with multiplicity one, so $T(\rho_\theta,I/d)=\frac12\E_s|Y_s-1|$ for uniform signs $s$. Since $1\pm\tanh\lambda=e^{\pm\lambda}/\cosh\lambda$, $Y_s=e^{S}/Z$ with $S=\sum_js_j\lambda_j$ and $Z=\prod_j\cosh\lambda_j=\E_se^S\le e^{r^2/2}$.

\emph{Upper bound.} By the Cauchy--Schwarz inequality, $\E_s|Y_s-1|\le(\E_sY_s^2-1)^{1/2}=(\prod_j(1+\gamma_j^2)-1)^{1/2}\le(e^{r^2}-1)^{1/2}$.

\emph{Lower bound.} Since $|\operatorname{sgn}S|\le1$ and $\E_s\operatorname{sgn}S=0$, $\E_s|Y_s-1|\ge\E_s[\operatorname{sgn}(S)\,Y_s]=\E_s\sinh|S|/Z\ge\E_s|S|/Z$, pairing $s$ with $-s$. By H\"older's inequality $\E|S|\ge(\E S^2)^{3/2}/(\E S^4)^{1/2}$, and $\E S^2=r^2$, $\E S^4=3r^4-2\sum_j\lambda_j^4\le3r^4$. So $\E_s|Y_s-1|\ge r\,e^{-r^2/2}/\sqrt3$. For $r\le1$, $e^{-1/2}/(2\sqrt3)>0.17$ and $\frac12(e-1)^{1/2}<0.66$, using that $(e^{x}-1)/x$ increases.

\emph{Gaussian states.} Let $g_j\in[0,1]$ be the normal-form values of $\Gamma$ and $s=\sum_jg_j^2$. The same computation gives $T(\rho,I/d)\le\frac12(\prod_j(1+g_j^2)-1)^{1/2}\le\frac12(e^{s}-1)^{1/2}$, which is at most $\sqrt s$ when $s\le2$; and $T\le1\le\sqrt s$ otherwise.
\end{proof}

\section{Proofs of the upper bounds}\label{app:upper}

\begin{lemma}[Variance of the split statistic]\label{lem:variance}
Let $\rho$ be a Gaussian state on $m$ modes and let $F_1,\dots,F_q$ be either all $p$ quadratics $B_{ab}$, or the $m$ commuting quadratics $i(u_{2i-1}\cdot c)(u_{2i}\cdot c)$ of an orthonormal frame. Put $\mu_i=\Tr(\rho F_i)$ and $h=|\mu|^2$. On $2t$ copies split into halves $A,B$ of $t$ copies, let $\bar F^A_i=t^{-1}\sum_{u\in A}F_i^{(u)}$, likewise $\bar F^B_i$, and $T=\sum_i\bar F^A_i\bar F^B_i$. Then $T$ is Hermitian, and for the outcome of its spectral measurement on $\rho^{\otimes2t}$,
\[
\E T=h,\qquad\Var T\le\frac{8h}t+\frac{16q}{t^2}.
\]
\end{lemma}
\begin{proof}
Operators on different copies commute, so $T$ is Hermitian. Let $C_{ij}=\Tr\big(\rho(F_i-\mu_i)(F_j-\mu_j)\big)$, a Hermitian positive semidefinite matrix (a Gram matrix). On one half, $\langle\bar F_i\bar F_j\rangle=\mu_i\mu_j+C_{ij}/t$, since the $t(t-1)$ pairs of distinct copies contribute $\mu_i\mu_j$ and the $t$ diagonal terms $C_{ij}+\mu_i\mu_j$. The halves are independent, so
\[
\E T^2=\sum_{i,j}\big(\mu_i\mu_j+C_{ij}/t\big)^2,\qquad\Var T=\frac{2\mu^TC\mu}t+\frac1{t^2}\sum_{i,j}C_{ij}^2 .
\]
By Wick's theorem for the quasi-free state $\rho$, $\langle c_ac_bc_cc_d\rangle=M_{ab}M_{cd}-M_{ac}M_{bd}+M_{ad}M_{bc}$ with $M_{ab}=\langle c_ac_b\rangle$, for all indices (for distinct indices this is~\cite[Eq.~(17)]{Bravyi2005}, and the cases with coinciding indices follow from $c_a^2=I$ and $M_{ba}=-M_{ab}$ for $a\ne b$). With $\mu_{ab}=iM_{ab}$ this gives $C_{(ab),(cd)}=M_{ac}M_{bd}-M_{ad}M_{bc}$, the matrix of $M\wedge M$ on $\wedge^2\mathbb C^{2m}$. Here $M=I-i\Gamma$ is Hermitian with eigenvalues $1\pm\gamma_j\in[0,2]$, so the eigenvalues of $C$ lie in $[0,4]$; the same holds for every principal submatrix, and in a rotated frame. Since $\mu$ is real, $0\le\mu^TC\mu\le4h$. The last sum is real by Hermiticity and $|\sum_{ij}C_{ij}^2|\le\sum_{ij}|C_{ij}|^2=\tr C^2\le16q$.
\end{proof}

\begin{proof}[Proof of Theorem~\ref{thm:coll-upper}]
Take $q=p$, so $h=s(\theta)$. Put $a_0=b_\star r^2$. Under the alternative $\lambda_j\le\|\theta\|_2=r\le1$, and since $\tanh$ is concave on $[0,1]$, $\tanh\lambda\ge\tanh(1)\lambda$ there; so $s\ge b_\star r^2=a_0$. Under the null $s=0$ and $\Var T\le16p/t^2\le16a_0^2/128^2$, so by Chebyshev's inequality $\Pr(T>a_0/2)\le64/128^2$. Under the alternative,
\[
\Pr(T\le a_0/2)\le\Pr(|T-s|\ge s/2)\le\frac{4\Var T}{s^2}\le\frac{32}{ts}+\frac{64p}{t^2s^2}\le\frac1{4\sqrt p}+\frac{64}{128^2}<\frac13 .
\]
The copy count is $2t\le256\sqrt p/(b_\star r^2)+2\le625m/r^2+2$, using $\sqrt p\le\sqrt2m$.
\end{proof}

\begin{proof}[Proof of Theorem~\ref{thm:single-upper}]
Given the frame, the mean of $T$ is $H=\sum_{j=1}^mX_j^2$ with $X_j=u_{2j-1}^T\Gamma u_{2j}$. We claim
\begin{equation}\label{eq:frame}
\eta:=\E H=\frac s{2m-1},\qquad\E H^2\le9\eta^2 .
\end{equation}
Each $(u_{2j-1},u_{2j})$ is a Haar pair $(u,v)$: $u$ is uniform on the unit sphere of $\R^{2m}$ and, given $u$, $v$ is uniform on the unit sphere of $u^\perp$. Antisymmetry gives $\Gamma^Tu\perp u$. With $w=\Gamma^Tu$ and $L=\Gamma\Gamma^T$, the second and fourth moments of a uniform unit vector in dimension $2m-1$, and then in dimension $2m$, give
\begin{gather*}
\E X^2=\E\frac{u^TLu}{2m-1}=\frac{\tr L}{2m(2m-1)},\\
\E X^4=\E\frac{3(u^TLu)^2}{(2m-1)(2m+1)}=\frac{3\big((\tr L)^2+2\tr L^2\big)}{2m(2m+2)(2m-1)(2m+1)} .
\end{gather*}
Since $\tr L^2\le(\tr L)^2$ and $2m(2m-1)\le(2m+1)(2m+2)$, $\E X^4\le9(\E X^2)^2$. Now $\tr L=\|\Gamma\|_\F^2=2s$, so $\E H=m\E X^2=s/(2m-1)$, and $H^2\le m\sum_jX_j^4$ gives $\E H^2\le m^2\cdot9(\E X^2)^2=9\eta^2$.

Put $a=b_\star r^2/(2m-1)$, so $t=\lceil\sqrt m/a\rceil$ and $\eta\ge a$ under the alternative, as in the previous proof. Under the null $H=0$ and, by Lemma~\ref{lem:variance} with $q=m$, the one-batch variance is at most $16m/t^2\le16a^2$. Under the alternative, by the law of total variance, Lemma~\ref{lem:variance} and~\eqref{eq:frame}, the one-batch variance is at most $8\eta/t+16m/t^2+9\eta^2\le8\eta a/\sqrt m+16a^2+9\eta^2\le33\eta^2$. The batches are independent; Chebyshev's inequality for the average of $512$ batches bounds the two errors by $16a^2/(512\,a^2/4)=64/512$ and $33\eta^2/(512\,\eta^2/4)=132/512$. The copy count is $1024t\le1024\sqrt m(2m-1)/(b_\star r^2)+1024\le3600m^{3/2}/r^2+1024$.
\end{proof}

\section{Proof of the collective lower bound}\label{app:coll}

\begin{proof}[Proof of Theorem~\ref{thm:coll-lower}]
Let $\pi$ be uniform on the sphere of radius $r$, $\bar\rho_n=\E_\pi\rho_\theta^{\otimes n}$, $\sigma_n=I/D$ with $D=d^n$. For every measurement, the total variation distance of the outcome laws is at most $\frac12\|\bar\rho_n-\sigma_n\|_1$, and $\|X\|_1\le\sqrt D\|X\|_2$ gives
\[
\TV(P_0,\bar P)\le\tfrac12\big(D\Tr\bar\rho_n^2-1\big)^{1/2},\qquad D\Tr\bar\rho_n^2=\E_{\theta,\theta'}\big(d\Tr\rho_\theta\rho_{\theta'}\big)^n=\E_{\theta,\theta'}F(\theta,\theta')^n,
\]
with $\theta,\theta'$ independent draws from $\pi$ and $F$ as in Lemma~\ref{lem:overlap}. The identity for $D\Tr\bar\rho_n^2$ is the quantum Ingster--Suslina method~\cite[Lemma~4.3]{ODonnellWadhwa2025} with $\sigma=I/d$.

Let $\|\theta\|_2,\|\theta'\|_2\le R\le\frac12$, $\Gamma=\Gamma_\theta$, $\Gamma'=\Gamma_{\theta'}$, $X=-\Gamma\Gamma'$. Then $\|\Gamma\|_\op\le R$ (its normal-form values are $\tanh\lambda_j\le\lambda_j\le R$), $\|\Gamma\|_\F\le\sqrt2R$, $\|X\|_\op\le R^2$ and $\|X\|_\F^2\le\|\Gamma\|_\op^2\|\Gamma'\|_\F^2\le2R^4$. Since $\|X\|_\op<1$, $\ln F=\frac12\ln\det(I+X)=\frac12\sum_{j\ge1}(-1)^{j+1}\tr X^j/j$, and $|\tr X^j|\le\|X\|_\F\|X^{j-1}\|_\F\le\|X\|_\F^2\|X\|_\op^{j-2}$ for $j\ge2$. So
\[
\ln F\le\tfrac12\tr X+\frac{\|X\|_\F^2}{4(1-\|X\|_\op)}\le\tfrac12\langle\Gamma,\Gamma'\rangle_\F+\tfrac23R^4,
\]
using $\tr X=\tr(\Gamma^T\Gamma')$ and $2R^4/(4\cdot\frac34)=\frac23R^4$. Next, $\theta\cdot\theta'=\frac12\langle\Theta,\Theta'\rangle_\F$, and $\Gamma$ and $\Theta$ share a normal-form frame, so $\|\Gamma-\Theta\|_\F^2=2\sum_j(\lambda_j-\tanh\lambda_j)^2\le\frac29\sum_j\lambda_j^6\le\frac29R^6$, using $0\le\lambda-\tanh\lambda\le\lambda^3/3$. Hence
\[
\big|\tfrac12\langle\Gamma,\Gamma'\rangle_\F-\theta\cdot\theta'\big|\le\tfrac12\big(\|\Gamma-\Theta\|_\F\|\Gamma'\|_\F+\|\Theta\|_\F\|\Gamma'-\Theta'\|_\F\big)\le\tfrac12\Big(\frac{\sqrt2R^3}3\sqrt2R+\sqrt2R\frac{\sqrt2R^3}3\Big)=\tfrac23R^4,
\]
and $\ln F\le\theta\cdot\theta'+\frac43R^4$.

On the sphere take $R=r$. Conditioning on $\theta'$ and applying Lemma~\ref{lem:sphere}(i) with $v=n\theta'$,
\[
D\Tr\bar\rho_n^2\le e^{\frac43nr^4}\,\E e^{n\theta\cdot\theta'}\le\exp\Big(\tfrac43nr^4+\frac{n^2r^4}{2p}\Big).
\]
The hypothesis gives $r^2\sqrt p\le0.547^2<0.3$, and $r\le0.547\cdot6^{-1/4}<\frac12$ since $p\ge6$. If $n\le\sqrt p/(2r^2)$, the exponent is at most $\frac23r^2\sqrt p+\frac18<0.2+0.125=0.325$, so $\TV\le\frac12(e^{0.325}-1)^{1/2}<0.31<\frac13$, while a protocol that solves Problem~\ref{prob:test} has $\TV\ge\frac13$. Finally $\sqrt p\ge m$, and $r\le0.45/\sqrt m$ implies $r\le0.547p^{-1/4}$ because $p\le2m^2$ and $0.45\cdot2^{1/4}<0.547$.
\end{proof}

For a rotation-invariant prior supported on $r\le\|\theta\|_2\le2r$ with $2r\le\frac12$, write $\theta=\|\theta\|_2\,u$ with $u$ uniform on the unit sphere and independent of $\|\theta\|_2$; the same proof with $R=2r$, applied conditionally on the radii, gives $D\Tr\bar\rho_n^2\le\exp(\frac{64}3nr^4+8n^2r^4/p)$. For $r\le0.23/\sqrt m$ and $n\le\sqrt p/(8r^2)$ the exponent is at most $\frac18+\frac83\sqrt2(0.23)^2<0.3245$, and again $\TV<0.31$.

\section{\texorpdfstring{The $\chi^2$ machinery and small-radius blocks}{The chi-square machinery and small-radius blocks}}\label{app:chi2}

Consider a non-adaptive protocol with blocks $j=1,\dots,J$ of sizes $t_j$, POVMs $M^{(j)}$, null outcome laws $q_j$ and normalised outcome states $\sigma^{(j)}_x$. Put $N=\sum_jt_j$, $T_2=\sum_jt_j^2$ and $I_{\rm tot}=\sum_jI_{M^{(j)}}$. On a block of $t$ copies put
\[
\Delta_\theta=E_\theta^{\otimes t}-I,\qquad R_\theta=\Delta_\theta-L_\theta .
\]
The likelihood ratio of outcome $x$ of block $j$ is $\Tr(M_xE_\theta^{\otimes t})/\Tr M_x=1+a^{(j)}_x(\theta)$ with
\[
a^{(j)}_x(\theta)=\Tr(\sigma^{(j)}_x\Delta_\theta)=\theta\cdot\mu^{(j)}_x+e^{(j)}_x(\theta),\qquad e^{(j)}_x(\theta)=\Tr(\sigma^{(j)}_xR_\theta),
\]
and $\sum_xq_j(x)a^{(j)}_x(\theta)=\tau(\Delta_\theta)=0$. Let $P_\theta$ be the law of all outcomes and $\bar P=\E_\pi P_\theta$ for a prior $\pi$. Since the blocks are independent under every $P_\theta$, Ingster's identity~\cite{IngsterSuslina2003} reads
\begin{equation}\label{eq:ingster}
1+\chi^2(\bar P\|P_0)=\E_{\theta,\theta'}\prod_j\big(1+f_j(\theta,\theta')\big),
\end{equation}
where $f_j(\theta,\theta')=\sum_xq_j(x)a^{(j)}_x(\theta)a^{(j)}_x(\theta')$,
with $\theta,\theta'$ independent draws from $\pi$. Each factor equals $\sum_xq_j(1+a_x(\theta))(1+a_x(\theta'))\ge0$, so $1+\chi^2\le\E\exp\sum_jf_j$, and expanding $a=\theta\cdot\mu+e$,
\begin{equation}\label{eq:XYZ}
\begin{gathered}
\textstyle\sum_jf_j=X+Y+Y'+Z,\qquad X=\theta^TI_{\rm tot}\theta',\qquad Y=\theta\cdot w(\theta'),\qquad Y'=\theta'\cdot w(\theta),\\ Z=\sum_{j,x}q_j(x)e^{(j)}_x(\theta)e^{(j)}_x(\theta'),
\end{gathered}
\end{equation}
where $w(\theta)=\sum_{j,x}q_j(x)e^{(j)}_x(\theta)\mu^{(j)}_x$. For a seeded protocol, the total variation distance of the joint laws of seed and outcomes is the average over the seed of the conditional distances, and the prior does not depend on the seed; so a bound on $\TV$ uniform over seeds suffices. Throughout, $\pi$ is uniform on the sphere of radius $r$.

\begin{lemma}[The remainder, exactly]\label{lem:remainder-norm}
For $\|\theta\|_2=r$, $\tau(R_\theta^2)=\prod_j(1+\gamma_j^2)^t-1-2t\sum_j\gamma_j\lambda_j+tr^2$. If $r\le1$ and $tr^2\le1$, then $\tau(R_\theta^2)\le\frac{10}9t^2r^4$.
\end{lemma}
\begin{proof}
$\tau(\Delta_\theta^2)=\tau(E_\theta^2)^t-1$ with $\tau(E_\theta^2)=\prod_j(1+\gamma_j^2)$; $\tau(\Delta_\theta L_\theta)=t\,\tau(E_\theta K_\theta)=t\sum_j\gamma_j\lambda_j$ because $\tau(E_\theta)=1$ and $\tau(K_\theta)=0$; and $\tau(L_\theta^2)=tr^2$. For the bound, $\prod_j(1+\gamma_j^2)^t\le e^u$ with $u=t\sum_j\gamma_j^2\le tr^2\le1$, and $e^u\le1+u+u^2$ on $[0,1]$, so $\tau(R_\theta^2)\le t\sum_j(\lambda_j-\gamma_j)^2+t^2r^4\le tr^6/9+t^2r^4$.
\end{proof}

\begin{proposition}[Linear $\chi^2$ bound]\label{prop:linear}
If $r\le1$, $r^2\max_jt_j\le1$ and $2r^2N<p$, then
\[
\ln\big(1+\chi^2(\bar P\|P_0)\big)\le\frac{r^4\tr(I_{\rm tot}^2)}{p^2(1-4r^4N^2/p^2)}+\frac{40}9\frac{r^6NT_2}p+\frac{10}9r^4T_2 .
\]
\end{proposition}
\begin{proof}
Put $\epsilon^2=\frac{10}9r^4T_2$. By Cauchy--Schwarz, Lemma~\ref{lem:averaging} and Lemma~\ref{lem:remainder-norm}, $\sum_{j,x}q_j(x)e^{(j)}_x(\theta)^2\le\sum_j\tau(R^{(j)2}_\theta)\le\epsilon^2$ for every $\theta$, so $Z\le\epsilon^2$. For a unit vector $v$, $(v\cdot w(\theta))^2\le\epsilon^2v^TI_{\rm tot}v\le N\epsilon^2$ by Lemma~\ref{lem:budgets}, so $|w(\theta)|^2\le N\epsilon^2$. By H\"older, $\E e^{X+Y+Y'}\le(\E e^{2X})^{1/2}(\E e^{4Y})^{1/4}(\E e^{4Y'})^{1/4}$. Conditioning on $\theta'$, Lemma~\ref{lem:sphere}(i) gives $\E e^{4Y}\le e^{8r^2N\epsilon^2/p}$, and likewise for $Y'$. Also $\E e^{2X}\le\E_{\theta'}\exp(2r^2\theta'^TI_{\rm tot}^2\theta'/p)$, and Lemma~\ref{lem:sphere}(ii) with $c=2r^2/p$, $B=I_{\rm tot}^2$, $\|B\|_\op\le N^2$ gives $\E e^{2X}\le\exp\big(2r^4\tr(I_{\rm tot}^2)/(p^2(1-4r^4N^2/p^2))\big)$. Collect the three factors and $e^{\epsilon^2}$.
\end{proof}

\begin{proof}[Proof of Theorem~\ref{thm:blocks-small}]
Suppose $N\le cp/(r^2\sqrt{mk})$ with $c=\frac15$. The hypotheses of Proposition~\ref{prop:linear} hold: $r\le r_\star\le\frac12$, $kr^2\le k\,r_\star^2=\sqrt k/(4m^{3/2})\le1$ since $k\le2m-1$, and $2r^2N/p\le2c<1$. By Lemma~\ref{lem:budgets}, $\tr(I_{\rm tot}^2)\le\|I_{\rm tot}\|_\op\tr I_{\rm tot}\le N\cdot mkN$, and $T_2\le kN$. Since $r^4N^2/p^2\le c^2/(mk)$, the first term is at most $c^2/(1-4c^2)<0.048$. The second is at most $\frac{40}9r^6kN^2/p\le\frac{40}9c^2r^2p/m\le\frac{80}9c^2r^2m\le\frac{20}9c^2<0.089$, using $p/m\le2m$ and $r^2m\le r_\star^2m\le\frac14$. The third is at most $\frac{10}9r^4kN\le\frac{10}9cr^2\sqrt kp/\sqrt m\le\frac{20}9cr^2\sqrt k\,m^{3/2}\le\frac59c<0.112$, using $r^2\sqrt km^{3/2}\le\frac14$. So $\chi^2<e^{0.25}-1<0.29$ and $\TV\le\frac12\sqrt{\chi^2}<0.27<\frac13$. The same bound holds conditionally on every seed.
\end{proof}

The next proposition replaces the worst-case remainder by its average over the prior.

\begin{proposition}[First-moment reduction]\label{prop:first-moment}
Let $A(\theta)=\sum_{j,x}q_j(x)e^{(j)}_x(\theta)^2$ and $\bar A=\E_\pi A(\theta)$. For a non-adaptive protocol with $2r^2N<p$, $a>0$ and $\delta:=\bar A/a<1$,
\[
\TV(\bar P,P_0)\le\delta+\frac12\Big[(1-\delta)^{-2}\exp\Big(\frac{r^4\tr(I_{\rm tot}^2)}{p^2(1-4r^4N^2/p^2)}+\frac{4r^2Na}p+a\Big)-1\Big]^{1/2}.
\]
There is no other condition on $r$ or on the block sizes.
\end{proposition}
\begin{proof}
Let $G=\{\theta:A(\theta)\le a\}$; by Markov's inequality $\pi(G^c)\le\delta$. Let $\bar P_G$ be the mixture over $\pi$ conditioned on $G$. Since $\bar P=\pi(G)\bar P_G+\pi(G^c)\bar P_{G^c}$, $\TV(\bar P,P_0)\le\pi(G^c)+\TV(\bar P_G,P_0)\le\delta+\frac12\chi^2(\bar P_G\|P_0)^{1/2}$. Identity~\eqref{eq:ingster} holds for every prior, so with the notation~\eqref{eq:XYZ},
\[
1+\chi^2(\bar P_G\|P_0)\le\pi(G)^{-2}\,\E_{\theta,\theta'}\big[\one_G(\theta)\one_G(\theta')e^{X+Y+Y'+Z}\big].
\]
On $G\times G$, Cauchy--Schwarz over the pairs $(j,x)$ gives $Z\le(A(\theta)A(\theta'))^{1/2}\le a$, and for a unit vector $v$, $(v\cdot w(\theta))^2\le A(\theta)\,v^TI_{\rm tot}v\le Na$ by Lemma~\ref{lem:budgets}; so $|w(\theta)|^2\le Na$ on $G$. H\"older's inequality gives
\[
\E\big[\one_G(\theta)\one_G(\theta')e^{X+Y+Y'}\big]\le(\E e^{2X})^{1/2}\big(\E[\one_G(\theta')e^{4Y}]\big)^{1/4}\big(\E[\one_G(\theta)e^{4Y'}]\big)^{1/4}.
\]
For $\theta'\in G$, Lemma~\ref{lem:sphere}(i) gives $\E_\theta e^{4\theta\cdot w(\theta')}\le e^{8r^2Na/p}$, likewise for $Y'$, and $\E e^{2X}$ is bounded as in Proposition~\ref{prop:linear}, which uses only $2r^2N<p$. With $\pi(G)\ge1-\delta$ this is the claim.
\end{proof}

With the worst-case bound $A(\theta)\le\frac{10}9r^4T_2$ and $a$ equal to it, $G$ is the whole sphere and Proposition~\ref{prop:first-moment} reduces to Proposition~\ref{prop:linear}. The gain comes from $\bar A$, which is linear in the measurement.

\section{Proofs of the single-copy lower bounds}\label{app:single}

For a POVM $M$ on one copy and $1\le\ell\le m$, define the degree-$2\ell$ correlations of a state and the degree budgets of $M$:
\[
D_\ell(\sigma)=\sum_{|S|=2\ell}\Tr(\sigma P_S)^2,\qquad B_\ell(M)=\sum_xq(x)D_\ell(\sigma_x),
\]
so that $B_1(M)=\tr I_M\le m$. Put $D_0=1$.

\begin{lemma}[Prior-averaged remainder, one copy]\label{lem:avg-remainder}
Let $t=1$ and $\theta$ uniform on the sphere of radius $r$. For every POVM $M$ on one copy,
\[
\E_\theta\sum_xq(x)e_x(\theta)^2=\kappa'_1B_1(M)+\sum_{\ell=2}^m\kappa_\ell B_\ell(M),
\]
with
\[
\kappa'_1=\frac1p\E\sum_j(\lambda_j-\gamma_j)^2\le\frac1{9p}\E\sum_j\lambda_j^6,\qquad\kappa_\ell=\frac{\E\,e_\ell(\gamma_1^2,\dots,\gamma_m^2)}{\binom{2m}{2\ell}}\le\frac{r^{2\ell}}{\ell!\binom{2m}{2\ell}}\quad(\ell\ge2).
\]
\end{lemma}
\begin{proof}
$R_\theta$ is even with $\tau(R_\theta)=0$, so $R_\theta=\sum_Sc_S(\theta)P_S$ over nonempty even $S$, and $e_x(\theta)=\sum_Sc_S(\theta)\Tr(\sigma_xP_S)$.

\emph{Orthogonality.} For an index $a$, conjugation by the unitary $c_a$ maps every even monomial $P_S$ to $(-1)^{[a\in S]}P_S$. It maps $K_\theta$ to $K_{\theta^a}$, where $\theta^a$ is $\theta$ with the sign of every coordinate $\theta_{bc}$, $a\in\{b,c\}$, reversed; hence $E_\theta\mapsto E_{\theta^a}$, $R_\theta\mapsto R_{\theta^a}$ and $c_S(\theta^a)=(-1)^{[a\in S]}c_S(\theta)$. The map $\theta\mapsto\theta^a$ is orthogonal and preserves the prior. If $S\ne S'$, choose $a$ in exactly one of them: $\E c_Sc_{S'}=-\E c_Sc_{S'}=0$.

\emph{Equal variances.} A permutation of the Majorana operators is an orthogonal transformation, implemented on even operators by a unitary conjugation (a Gaussian unitary, composed with conjugation by one $c_a$ if the permutation is odd). It maps $B_{ab}\mapsto\pm B_{\pi(a)\pi(b)}$, so it acts on $\theta$ by a signed permutation, which preserves the prior, and it maps $P_S\mapsto\pm P_{\pi(S)}$. So $\E c_S^2$ depends only on $|S|$.

\emph{Norms.} Conjugation by the Gaussian unitary that brings $K_\theta$ to normal form preserves the Majorana degree and the $\tau$-norm. In normal form $E_\theta=\prod_j(I+\gamma_jZ_j)$ and $K_\theta=\sum_j\lambda_jZ_j$, so $\sum_{|S|=2}c_S^2=\sum_j(\gamma_j-\lambda_j)^2$ and $\sum_{|S|=2\ell}c_S^2=e_\ell(\gamma_1^2,\dots,\gamma_m^2)$ for $\ell\ge2$.

Therefore $\E e_x(\theta)^2=\sum_S\E c_S^2\Tr(\sigma_xP_S)^2$, with $\E c_S^2=\kappa'_1$ for $|S|=2$ and $\kappa_\ell$ for $|S|=2\ell\ge4$. The bounds follow from $0\le\lambda-\tanh\lambda\le\lambda^3/3$ and $e_\ell(y)\le(\sum_jy_j)^\ell/\ell!$ with $\sum_j\gamma_j^2\le r^2$.
\end{proof}

\begin{lemma}[Generating inequality; Leone and Bittel~\cite{LeoneBittel2026}, Lemma~4]\label{lem:generating}
For every density operator $\sigma$ on $m$ modes and every $z\ge0$,
\[
\sum_{\ell=0}^mD_\ell(\sigma)\,z^{\ell}\le(1+z)^m .
\]
Consequently $D_\ell(\sigma)\le(em/\ell)^\ell$, and $w_\ell:=\sup_\sigma D_\ell(\sigma)/\binom{2m}{2\ell}$ satisfies $w_\ell/\ell!\le(e^2/m)^\ell$, for $1\le\ell\le m$. For a pure Gaussian state the inequality is an equality.
\end{lemma}
\begin{proof}
On the ordinary tensor product of two copies of the $2^m$-dimensional space put $Q_a=c_a\otimes c_a$. These are Hermitian involutions and they commute, since exchanging two distinct indices gives a minus sign on each factor. So for real $x$, $(I+ixQ_a)(I-ixQ_a)=(1+x^2)I$, and $U(x)=(1+x^2)^{-m}\prod_{a=1}^{2m}(I+ixQ_a)$ is unitary. Expanding, $U(x)=(1+x^2)^{-m}\sum_{S\subseteq[2m]}(ix)^{|S|}c_S\otimes c_S$ with $c_S$ the ordered product. For $|S|=2\ell$, $c_S=i^{-\ell}P_S$, so $(ix)^{2\ell}c_S\otimes c_S=(-1)^\ell x^{2\ell}(-1)^\ell P_S\otimes P_S=x^{2\ell}P_S\otimes P_S$. For $|S|$ odd, $c_S\otimes c_S$ is Hermitian (since $c_S^\dagger=\pm c_S$) and its coefficient is purely imaginary, so it contributes an imaginary number to $\Tr[(\sigma\otimes\sigma)U(x)]$. Hence $\operatorname{Re}\Tr[(\sigma\otimes\sigma)U(x)]=(1+x^2)^{-m}\sum_\ell D_\ell(\sigma)x^{2\ell}$, which is at most $1$ in absolute value because $\sigma\otimes\sigma$ is a state and $U(x)$ is unitary; put $z=x^2$. All terms are nonnegative, so keeping one at $z=\ell/m$ gives $D_\ell\le(m/\ell)^\ell(1+\ell/m)^m\le(em/\ell)^\ell$. Divide by $\binom{2m}{2\ell}\ge(m/\ell)^{2\ell}$ and by $\ell!\ge(\ell/e)^\ell$. For a pure Gaussian state, $D_\ell=\binom m\ell$ by Lemma~\ref{lem:gauss-outcomes} below.
\end{proof}

The inequality and the bound $D_\ell\le(em/\ell)^\ell$ are Eqs.~(S53) and~(S58) of~\cite{LeoneBittel2026}, with $A_{2\ell}=D_\ell$; we give the proof in our notation for completeness. See also~\cite[Lemma~A.1]{TaoShen2026}.

At $m=4$, take the $16$ codewords of the extended Hamming code of length $8$ as subsets of the $8$ Majorana indices. The code is self-orthogonal, so the strings $P_S$ of its codewords commute, and with suitable signs they form the stabiliser group of one state. That state has $\Tr(\sigma P_S)=\pm1$ on codewords and $0$ elsewhere, hence $D_0=D_4=1$, $D_2=14>\binom42$ and $D_1=D_3=0$; its slack is $(1+z)^4-(1+14z^2+z^4)=4z(1-z)^2$, so the inequality is tight at $z=1$ although the coefficients are not dominated by the Gaussian ones.

\begin{lemma}[Gaussian outcome states]\label{lem:gauss-outcomes}
If $\sigma$ is a Gaussian state on $m$ modes whose covariance has normal-form values $g_j\in[0,1]$, then $D_\ell(\sigma)=e_\ell(g_1^2,\dots,g_m^2)\le\binom m\ell$. Hence $B_\ell(M)\le\binom m\ell$ for every POVM whose normalised elements are Gaussian states.
\end{lemma}
\begin{proof}
By Wick's theorem $\Tr(\sigma P_S)^2=\Pf(\Gamma^\sigma_S)^2=\det\Gamma^\sigma_S$. The sum of the principal minors of order $2\ell$ is the coefficient of $u^{2\ell}$ in $\det(I+u\Gamma^\sigma)=\prod_j(1+u^2g_j^2)$.
\end{proof}

\begin{proof}[Proof of Proposition~\ref{prop:gaussian-outcomes}]
Suppose $N\le p/(5r^2\sqrt m)$; then $2r^2N<p$. Blocks are single copies, $T_2=N$, and $\bar A$ is the sum over copies of the quantity in Lemma~\ref{lem:avg-remainder}. By that lemma with Lemmas~\ref{lem:budgets} and~\ref{lem:sixth} and the hypothesis,
\[
\bar A\le N\Big[\frac{960r^6}{9mp}+\sum_{\ell=2}^m\frac{r^{2\ell}}{\ell!}g(\ell)\Big],\qquad g(\ell)=\binom m\ell\Big/\binom{2m}{2\ell}.
\]
Since $g(\ell+1)/g(\ell)=(2\ell+1)/(2m-2\ell-1)$ and $g(\ell)=g(m-\ell)$, $g(\ell)\le g(2)=3/((2m-1)(2m-3))$ for $2\le\ell\le m-2$, while $g(m-1)=1/(2m-1)$ and $g(m)=1$. Also $e^u-1-u\le(e-2)u^2$ on $[0,1]$. With $N\le\sqrt m(2m-1)/(5r^2)$, $r\le1$, $r^4\le m/17^4$ and $m\ge4$, the three groups of terms contribute at most
\[
\frac{64r^4}{3m^{3/2}}\le1.3\cdot10^{-4},\qquad\frac{3(e-2)r^2\sqrt m}{5(2m-3)}\le0.431\frac{r^2}{\sqrt m}\le1.5\cdot10^{-3},
\]
\[
\frac{\sqrt m\,r^{2m-4}}{5(m-1)!}+\frac{(2m-1)\sqrt m\,r^{2m-2}}{5\,m!}\le\frac{r^4}m\cdot m\Big[\frac{\sqrt m}{5(m-1)!}+\frac{(2m-1)\sqrt m}{5\,m!}\Big]\le\frac{0.74}{17^4}<10^{-5},
\]
the last because $m$ times the bracket decreases in $m\ge4$ and equals $0.733$ at $m=4$. So $\bar A<0.002$. Apply Proposition~\ref{prop:first-moment} with $a=\frac1{10}$, so $\delta<0.02$. By Lemma~\ref{lem:budgets}, $\tr(I_{\rm tot}^2)\le N\cdot mN$, so $r^4\tr(I_{\rm tot}^2)/p^2\le\frac1{25}$, $4r^4N^2/p^2\le4/(25m)\le\frac1{25}$, and $4r^2Na/p\le4a/(5\sqrt m)\le0.04$. The exponent is at most $\frac1{24}+0.04+0.1<0.182$, and $\TV\le0.02+\frac12(0.98^{-2}e^{0.182}-1)^{1/2}<0.28<\frac13$. A coarse-graining cannot increase the total variation distance, and seeds are handled as before.
\end{proof}

\begin{proof}[Proof of Theorem~\ref{thm:single-lower}]
Suppose $N\le p/(5r^2\sqrt m)$. For every POVM, $B_\ell(M)\le w_\ell\binom{2m}{2\ell}$, so by Lemmas~\ref{lem:avg-remainder} and~\ref{lem:generating} the degree-$\ge4$ part of $\bar A$ per copy is at most $\sum_{\ell\ge2}r^{2\ell}w_\ell/\ell!\le r^2\sum_{\ell\ge2}r^{2\ell-2}(9/m)^\ell$. Since $9r^2/m\le9/(480^2\sqrt m)\le\frac12$,
\[
\sum_{\ell=2}^mr^{2\ell-2}\frac{w_\ell}{\ell!}\le\frac{81r^2/m^2}{1-9r^2/m}\le\frac{162r^2}{m^2}\le\frac{162}{480^2m^{3/2}}\le\frac1{1400\,m^{3/2}}\le\frac{\sqrt m}{700\,p},
\]
using $r^2\le\sqrt m/480^2$, $162\cdot1400\le480^2$ and $p\le2m^2$. Multiplying by $Nr^2\le p/(5\sqrt m)$, the degree-$\ge4$ part of $\bar A$ is at most $1/3500$. The degree-two part uses only $B_1(M)\le m$ and Lemma~\ref{lem:sixth}, and is at most $64r^4/(3m^{3/2})\le64/(3\cdot480^4\sqrt m)<10^{-9}$, as in the previous proof. So $\bar A<3\cdot10^{-4}$. Proposition~\ref{prop:first-moment} with $a=\frac1{10}$ gives $\delta<0.003$ and, with the same exponent bound $0.182$, $\TV<0.003+\frac12(0.997^{-2}e^{0.182}-1)^{1/2}<0.24<\frac13$. Seeds are handled as before.
\end{proof}

\section{Proof of the adaptive single-copy lower bound}\label{app:adaptive}

The notation of this appendix is local. For a vector $g\in\R^p$ we write $g$ also for its antisymmetric $2m\times2m$ matrix, $\|g\|_\op$ for the operator norm of that matrix, $|g|=\|g\|_2$, and $\lambda_j(g)\ge0$ for its normal-form values, so that $\sum_j\lambda_j(g)^2=|g|^2$ and $\|g\|_\op=\max_j\lambda_j(g)\le|g|$. For an antisymmetric matrix $X$ and $1\le k\le m$ let $v_k(X)\in\R^{\binom{2m}{2k}}$ have entries $v_k(X)_S=\Pf(X_S)$, $|S|=2k$; so $v_1(X)=(X_{ab})_{a<b}$. We write $\Gamma_g$ for the covariance matrix of $\rho_g$ and $e_k$ for the elementary symmetric polynomials.

\subsection{Protocols, scores and martingales}

\paragraph{Reduction.} Conditionally on the seed the protocol is deterministic, and the prior below does not depend on the seed, so as in Appendix~\ref{app:chi2} it suffices to bound $\TV$ for protocols without a seed. Internal randomness at later steps is absorbed into the POVMs, and ancillas are absorbed as in Appendix~\ref{app:prelim}. A protocol that uses at most $n$ copies may be completed by measuring the trivial POVM $\{I\}$ on the remaining copies, which changes no likelihood ratio; so we assume it uses exactly $n$ copies. At step $t$ it applies a POVM $\{M^{(t)}_x\}$ on one copy that depends on the earlier outcomes $x_{<t}$. Put $q_t(x)=\tau(M^{(t)}_x)$ and $\sigma_t=M^{(t)}_{x_t}/\Tr M^{(t)}_{x_t}$, the normalised outcome state at step $t$. The law of the outcomes under $\rho_\theta$ is $P_\theta(x_1,\dots,x_n)=\prod_tq_t(x_t)(1+a_t(\theta))$, with
\[
a_t(\theta)=\Tr(\sigma_t\Delta_\theta),\qquad\Delta_\theta=E_\theta-I .
\]
Under $P_0$ let $\mathcal F_{t-1}$ be generated by $x_{<t}$. For every function $f$, $\E[f(\sigma_t)\mid\mathcal F_{t-1}]=\sum_xq_t(x)f(\sigma^{(t)}_x)$ and $\sum_xq_t(x)\sigma^{(t)}_x=I/d$.

\paragraph{Scores and correlations.} Put $\mu_t=(\Tr(\sigma_tB_{ab}))_{a<b}$, $\mathsf c_t(S)=\Tr(\sigma_tP_S)$ for even $S$, and
\begin{gather*}
V=\sum_t\mu_t,\qquad A=\sum_t\mu_t\mu_t^T,\qquad\mathcal M=\sum_{u<t}\mu_u\cdot\mu_t,\\
\mathsf C^{(k)}=\Big(\sum_t\mathsf c_t(S)\Big)_{|S|=2k},\qquad\mathcal T=\sum_t\big(\sigma_t-I/d\big).
\end{gather*}
So $\mathsf C^{(1)}=V$, $|V|^2-\tr A=2\mathcal M$, and $\Tr(\mathcal TP_S)=\mathsf C(S)$ for $S\ne\emptyset$.

\begin{lemma}[Martingale bounds]\label{lem:ad-mart}
Under $P_0$, for every adaptive single-copy protocol with $n$ copies and every $z>0$,
\begin{romanlist}
\item $\E|V|^2\le nm$, $\E\mathcal M=0$ and $\E\mathcal M^2\le mn^2/2$;
\item $\E\,V^TAV\le2nm^2+\frac32n^2m$ and $\E\|A\|_\F^2\le nm^2+n^2m$;
\item $\E\sum_{k\ge2}z^k\|\mathsf C^{(k)}\|^2\le n\big((1+z)^m-1\big)\le n\big(e^{mz}-1\big)$.
\end{romanlist}
\end{lemma}

\begin{proof}
By Lemma~\ref{lem:cov}, $|\mu_t|^2\le m$ pointwise. By Lemma~\ref{lem:budgets} with one copy, $J_t:=\E[\mu_t\mu_t^T\mid\mathcal F_{t-1}]$ has $\|J_t\|_\op\le1$ and $\tr J_t\le m$. Also $\E[\mu_t\mid\mathcal F_{t-1}]=0$ and $\E[\mathsf c_t(S)\mid\mathcal F_{t-1}]=\tau(P_S)=0$ for $S\ne\emptyset$, so the sums over $t$ are martingales with orthogonal increments.

(i) $\E|V|^2=\sum_t\E\tr J_t\le nm$. The increments of $\mathcal M$ are $\mu_t\cdot V_{<t}$, $V_{<t}=\sum_{u<t}\mu_u$, with $\E[(\mu_t\cdot V_{<t})^2\mid\mathcal F_{t-1}]=V_{<t}^TJ_tV_{<t}\le|V_{<t}|^2$, so $\E\mathcal M^2\le\sum_t(t-1)m\le mn^2/2$.

(ii) Write $\mu_t\cdot V=\alpha_t+\beta_t$ with $\alpha_t=\mu_t\cdot V_{<t}+|\mu_t|^2$ and $\beta_t=\sum_{u>t}\mu_t\cdot\mu_u$. For $u>t$, $\alpha_t$ and $\mu_t$ are $\mathcal F_{u-1}$-measurable, so $\E[\alpha_t\beta_t]=0$, and the terms of $\beta_t$ are orthogonal with $\E(\mu_t\cdot\mu_u)^2=\E\,\mu_t^TJ_u\mu_t\le m$. Hence $\E(\mu_t\cdot V)^2\le2(t-1)m+2m^2+(n-t)m$, and summing over $t$ gives the first bound. For the second, $\|A\|_\F^2=\sum_t|\mu_t|^4+2\sum_{u<t}(\mu_u\cdot\mu_t)^2$ and $\E[(\mu_u\cdot\mu_t)^2\mid\mathcal F_{t-1}]\le|\mu_u|^2\le m$.

(iii) By orthogonality $\E\|\mathsf C^{(k)}\|^2=\sum_t\E D_k(\sigma_t)$, and Lemma~\ref{lem:generating} gives $\sum_{k\ge2}z^kD_k(\sigma)\le(1+z)^m-1$ for every state $\sigma$.
\end{proof}

\subsection{Facts about the family and about Gaussians}

\begin{lemma}[The family]\label{lem:ad-family}
Let $\theta\in\R^p$, $\lambda_j=\lambda_j(\theta)$, $\gamma_j=\tanh\lambda_j$ and $\Lambda=\sum_j\lambda_j\le\sqrt m\,|\theta|$.
\begin{romanlist}
\item The spectrum of $\Delta_\theta$ lies in $[-\Lambda,e^\Lambda-1]$.
\item $h(\theta):=E_\theta-I-K_\theta=\sum_{a<b}(\Gamma_\theta-\theta)_{ab}B_{ab}+\sum_{k\ge2}\sum_{|S|=2k}\Pf((\Gamma_\theta)_S)P_S$, and $\|h(\theta)\|_\op\le e^\Lambda-1-\Lambda+\Lambda^3/3\le\Lambda^2e^\Lambda$.
\item For antisymmetric $X$ with normal-form values $x_j$, $\|v_k(X)\|^2=e_k(x_1^2,\dots,x_m^2)\le(\sum_jx_j^2)^k/k!$. Moreover $\|v_k(\Gamma_\theta)-v_k(\theta)\|\le\frac k3\|\theta\|_\op^2\,e_k(\lambda_1^2,\dots,\lambda_m^2)^{1/2}$.
\item For $k\ge2$ and $w\in\R^{\binom{2m}{2k}}$, the Hessian $H$ of the function $\theta\mapsto\langle w,v_k(\theta)\rangle$ satisfies
\[
\|H\|_\F^2\le6\tbinom{2k}4\,e_{k-2}(\lambda_1^2,\dots,\lambda_m^2)\,|w|^2 .
\]
\end{romanlist}
\end{lemma}

\begin{proof}
(i) In the normal-form frame the eigenvalues of $E_\theta$ are $\prod_j(1\pm\gamma_j)$, which lie between $1-\sum_j\gamma_j\ge1-\Lambda$ and $e^{\sum_j\gamma_j}\le e^\Lambda$.

(ii) The expansion is Lemma~\ref{lem:pf} with the term $S=\emptyset$, which is $I$, and $K_\theta$ removed. In the normal-form frame the eigenvalues of $h(\theta)$ are $\prod_j(1+\epsilon_j\gamma_j)-1-\sum_j\epsilon_j\gamma_j+\sum_j\epsilon_j(\gamma_j-\lambda_j)$ with signs $\epsilon_j$. The first part is a sum of monomials of degree at least $2$ in the $\epsilon_j\gamma_j$, so its modulus is at most $\prod_j(1+\gamma_j)-1-\sum_j\gamma_j\le e^\Lambda-1-\Lambda$, and $0\le\lambda-\tanh\lambda\le\lambda^3/3$ bounds the second part by $\sum_j\lambda_j^3/3\le\Lambda^3/3$. Finally $e^\Lambda-1-\Lambda\le\Lambda^2e^\Lambda/2$ and $\Lambda^3/3\le\Lambda^2e^\Lambda/2$.

(iii) $\sum_{|S|=2k}\Pf(X_S)^2=\sum_{|S|=2k}\det X_S$ is the coefficient of $u^{2k}$ in $\det(I+uX)=\prod_j(1+u^2x_j^2)$. The vector $v_k(X)$ is the coordinate vector of $\omega_X^k/k!$, $\omega_X=\sum_{a<b}X_{ab}\,e_a\wedge e_b$, so $v_k(OXO^T)=(\wedge^{2k}O)\,v_k(X)$ for $O\in O(2m)$, and $\wedge^{2k}O$ is orthogonal. Since $\Gamma_\theta$ and $\theta$ share a normal-form frame, $\|v_k(\Gamma_\theta)-v_k(\theta)\|^2=\sum_{|J|=k}(\prod_{j\in J}\gamma_j-\prod_{j\in J}\lambda_j)^2$, and $0\le1-\prod_{j\in J}\gamma_j/\lambda_j\le\sum_{j\in J}(1-\tanh\lambda_j/\lambda_j)\le k\|\theta\|_\op^2/3$.

(iv) $\Pf(\theta_S)$ is a multi-affine polynomial in the entries $\theta_e$, $e\subseteq S$. So $\partial_e\partial_{e'}\Pf(\theta_S)=\pm\Pf(\theta_{S\setminus(e\cup e')})$ when $e,e'\subseteq S$ are disjoint, and $0$ otherwise. By Cauchy--Schwarz,
\[
H_{ee'}^2\le\sum_{S\supseteq e\cup e'}w_S^2\cdot\sum_{|S'|=2k-4}\Pf(\theta_{S'})^2,
\]
and the last sum is $e_{k-2}(\lambda^2)$ by (iii). Each $S$ contains $\binom{2k}2\binom{2k-2}2=6\binom{2k}4$ ordered pairs of disjoint pairs.
\end{proof}

\begin{lemma}[Gaussians]\label{lem:ad-gauss}
Let $\xi\in\R^p$, $\varsigma>0$ and $0\preceq\Sigma\preceq\varsigma I$, and put $D=\varsigma I-\Sigma$. Expectations without subscript are over $g\sim N(\xi,\varsigma I_p)$.
\begin{romanlist}
\item For every convex $\phi$, $\E_{N(\xi,\Sigma)}\phi\le\E\phi$.
\item For every polynomial $f$, $\E_{N(\xi,\Sigma)}f-\E f=-\frac12\int_0^1\big\langle D,\E_{N(\xi,\varsigma I-uD)}\nabla^2f\big\rangle\,du$.
\item $\E\,v_k(g)=v_k(\xi)$, and for every $w$, $\E\langle w,v_k(g)\rangle^2\le|w|^2F_k(\varsigma,|\xi|^2)$ with $F_k(\varsigma,\rho)=\sum_{i=0}^k(2i-1)!!\binom{2k}{2i}\varsigma^i\rho^{k-i}/(k-i)!$ and $(-1)!!=1$.
\item $(\E\|g\|_\op^q)^{1/q}\le|\xi|+4\sqrt{m\varsigma}+\kappa_q\sqrt\varsigma$ for $q=2,4,8$, with $\kappa_2=1$, $\kappa_4=2$, $\kappa_8=2.3$.
\item $\E|g|^8\le\big(|\xi|+(\varsigma^4p(p+2)(p+4)(p+6))^{1/8}\big)^8$; for $2\lambda\varsigma<1$, $\E e^{\lambda|g|^2}=(1-2\lambda\varsigma)^{-p/2}\exp\big(\lambda|\xi|^2/(1-2\lambda\varsigma)\big)$; and $\E e^{\lambda|g|}\le\exp\big(\lambda(|\xi|^2+p\varsigma)^{1/2}+\lambda^2\varsigma/2\big)$ for $\lambda\ge0$.
\end{romanlist}
\end{lemma}

\begin{proof}
(i) $N(\xi,\varsigma I)$ is the law of $X+Y$ with $X\sim N(\xi,\Sigma)$ and $Y\sim N(0,D)$ independent; apply Jensen's inequality conditionally on $X$.

(ii) For a polynomial $f$ and a covariance $S$, $\E_{N(\xi,S)}f=\big(\exp(\frac12\langle S,\nabla^2\rangle)f\big)(\xi)$, a finite sum; differentiate along $S=\varsigma I-uD$.

(iii) Under $N(\xi,\varsigma I)$ the entries of $g$ are independent, and $\Pf(g_S)$ is multi-affine in them, so its mean is $\Pf(\xi_S)$. Write $g=\xi+\eta$. As in Lemma~\ref{lem:ad-family}(iii), $v_k(\xi+\eta)=\sum_{i=0}^kv_{k-i}(\xi)\wedge v_i(\eta)$, with $v_0=1$. Distinct perfect matchings give distinct monomials in the independent centred entries of $\eta$, so the polynomials $\Pf(\eta_T)$, $T$ even, are orthogonal with $\E\Pf(\eta_T)^2=(|T|-1)!!\,\varsigma^{|T|/2}$. Hence
\[
\E\langle w,v_k(g)\rangle^2=\sum_{i=0}^k(2i-1)!!\,\varsigma^i\sum_{|T|=2i}\langle w,v_{k-i}(\xi)\wedge e_T\rangle^2 .
\]
For $\alpha\in\Lambda^{2k-2i}$, $\langle w,\alpha\wedge e_T\rangle=\sum_{A}\pm w_{A\cup T}\alpha_A$ over $|A|=2k-2i$, $A\cap T=\emptyset$, so by Cauchy--Schwarz $\sum_T\langle w,\alpha\wedge e_T\rangle^2\le\binom{2k}{2i}|w|^2\|\alpha\|^2$, and $\|v_{k-i}(\xi)\|^2\le|\xi|^{2(k-i)}/(k-i)!$ by Lemma~\ref{lem:ad-family}(iii).

(iv) $\|g\|_\op\le\|\xi\|_\op+\|\eta\|_\op\le|\xi|+\|\eta\|_\op$. The matrix of $\eta$ has the law of $\sqrt{\varsigma/2}\,(Z-Z^T)$ with $Z$ a $2m\times2m$ matrix of independent standard normal entries, so $\|\eta\|_\op\le\sqrt{2\varsigma}\|Z\|_\op$ and $\E\|\eta\|_\op\le\sqrt{2\varsigma}\cdot2\sqrt{2m}=4\sqrt{m\varsigma}$ by Gordon's inequality~\cite[Theorem~2.13, p.~353]{DavidsonSzarek2001}. The map $\eta\mapsto\|\eta\|_\op$ is $1$-Lipschitz on $\R^p$, since $\|\eta\|_\op\le|\eta|$. By the Gaussian Poincar\'e inequality~\cite[Theorem~3.20]{BoucheronLugosiMassart2013} (for Lipschitz functions by approximation) its variance is at most $\varsigma$, and by the Gaussian concentration inequality~\cite[Theorem~5.6]{BoucheronLugosiMassart2013}, applied to this function and to its negative, $\Pr(|\|\eta\|_\op-\E\|\eta\|_\op|>u)\le2e^{-u^2/(2\varsigma)}$, so $\E|\|\eta\|_\op-\E\|\eta\|_\op|^q\le q(2\varsigma)^{q/2}\Gamma(q/2)$, which is $16\varsigma^2$ for $q=4$ and $768\varsigma^4<(2.3)^8\varsigma^4$ for $q=8$. Minkowski's inequality gives the claim.

(v) Minkowski's inequality and $\E|\eta|^8=\varsigma^4p(p+2)(p+4)(p+6)$; the noncentral $\chi^2$ moment generating function; and, since $|g|$ is $1$-Lipschitz, the Gaussian concentration inequality in its moment-generating form~\cite[Theorem~5.5]{BoucheronLugosiMassart2013}, with $\E|g|\le(\E|g|^2)^{1/2}=(|\xi|^2+p\varsigma)^{1/2}$.
\end{proof}

\subsection{The tilted prior}

Fix $\beta=27/25$, put $s=\beta r$, $\varsigma=s^2/p$ and $\mathcal B=\{g\in\R^p:r\le|g|\le2r\}$, and let $\pi$ be $N(0,\varsigma I_p)$ conditioned on $\mathcal B$. Along a fixed sequence of outcomes put
\begin{gather*}
G(g)=g\cdot V-\tfrac12g^TAg,\qquad Z_0=\E_{N(0,\varsigma I)}e^{G},\\
\Sigma=\varsigma(I+\varsigma A)^{-1},\qquad\xi=\Sigma V,\qquad D=\varsigma I-\Sigma,\qquad\nu=N(\xi,\Sigma).
\end{gather*}
Completing the square, $e^{G(g)}\varphi_{0,\varsigma I}(g)=Z_0\,\varphi_{\xi,\Sigma}(g)$ for the Gaussian densities $\varphi$. Since $A\succeq0$, $0\preceq D\preceq\varsigma^2A$, $\|\Sigma\|_\op\le\varsigma$ and $\tr\Sigma\ge\varsigma p-\varsigma^2\tr A=s^2-\varsigma^2\tr A$.

\begin{lemma}[Change of measure]\label{lem:ad-tilt}
For every sequence of outcomes, with $L=\E_\pi\prod_t(1+a_t(g))$ its likelihood ratio and $\Phi=\sum_t\log(1+a_t)$ on $\mathcal B$:
\begin{romanlist}
\item $\log L\ge\log Z_0+\log\nu(\mathcal B)+\E_\nu[\Phi-G\mid\mathcal B]$;
\item $\log Z_0\ge\varsigma\mathcal M-\frac12\varsigma^2V^TAV$;
\item $|\xi|\le\varsigma|V|$, $\|D\|_\F\le\varsigma^2\|A\|_\F$ and $\xi^TA\xi\le\varsigma^2V^TAV$.
\end{romanlist}
\end{lemma}

\begin{proof}
(i) On $\mathcal B$, $\Lambda\le\sqrt m|g|\le\frac25$ (we assume $r\le0.2/\sqrt m$ throughout), so $a_t>-1$ by Lemma~\ref{lem:ad-family}(i) and $\Phi$ is bounded. Then $L=Z_0\,\E_\nu[e^{\Phi-G}\one_{\mathcal B}]/N(0,\varsigma I)(\mathcal B)\ge Z_0\,\nu(\mathcal B)\,\E_\nu[e^{\Phi-G}\mid\mathcal B]$, and Jensen's inequality.

(ii) With $Y=\varsigma A\succeq0$, $\log Z_0=-\frac12\log\det(I+Y)+\frac\varsigma2V^T(I+Y)^{-1}V$. Use $\log\det(I+Y)\le\tr Y$, $(I+Y)^{-1}\succeq I-Y$ and $|V|^2-\tr A=2\mathcal M$.

(iii) $\|\Sigma\|_\op\le\varsigma$; $D=\varsigma Y(I+Y)^{-1}$; and $\xi^TA\xi=\varsigma^2V^T(I+Y)^{-1}A(I+Y)^{-1}V\le\varsigma^2V^TAV$, since $A$ and $Y$ commute.
\end{proof}

\begin{lemma}[Expansion on the band]\label{lem:ad-band}
For $g\in\mathcal B$ put $\ell_t=g\cdot\mu_t$, $a'_t=a_t-\ell_t=\Tr(\sigma_th(g))$ and $\mathfrak A=\sum_ta'_t$. Then
\[
\Phi-G\ge\mathfrak A-\sum_t\ell_ta'_t-0.7516\sum_ta_t'^2-2.2223\sum_t|\ell_t|^3 .
\]
\end{lemma}

\begin{proof}
By Lemma~\ref{lem:ad-family}(i),(ii) with $\Lambda\le\frac25$, $a_t\in[-\frac25,\frac12]$ and $|a'_t|\le e^{2/5}-\frac75+\frac{8}{375}<0.1132$. On $[-\frac25,\frac12]$, $\log(1+a)\ge a-\frac{a^2}2-\frac{|a|^3}{1.8}$: for $a\ge0$ the alternating series gives $\log(1+a)\ge a-a^2/2$, and for $a<0$, $\log(1+a)-a+a^2/2=-\sum_{j\ge3}|a|^j/j\ge-|a|^3/(3(1-|a|))$. Summing, with $\sum_ta_t=g\cdot V+\mathfrak A$ and $\sum_ta_t^2=g^TAg+2\sum_t\ell_ta'_t+\sum_ta_t'^2$, and using $|a_t|^3\le4|\ell_t|^3+4|a'_t|^3\le4|\ell_t|^3+0.4528\,a_t'^2$, gives the claim, since $\frac4{1.8}<2.2223$ and $\frac12+\frac{0.4528}{1.8}<0.7516$.
\end{proof}

\subsection{The linear term}

\begin{lemma}[The term linear in the outcome states]\label{lem:ad-linear}
For every sequence of outcomes and every $z>0$, with $\psi=\E_\nu h(g)$,
\[
\E_\nu\mathfrak A=\Tr(\mathcal T\psi)=\sum_{k\ge1}\big\langle\mathsf C^{(k)},\psi^{(k)}\big\rangle,\qquad\psi^{(k)}=\big(\tau(P_S\psi)\big)_{|S|=2k},
\]
and
\begin{align*}
|\E_\nu\mathfrak A|\le\ &\tfrac13|V|\,Q_4^2\,(|\xi|^2+s^2)^{1/2}\\
&+\Phi_z^{1/2}\Big[\frac w{\sqrt2}e^{w/2}+\frac{\|D\|_\F}{2z}\big(6M_{15/z}\big)^{1/2}+\frac{Q_4^2}3\big(2\,(\E y^4)^{1/2}M_{4/z}^{1/2}\big)^{1/2}\Big],
\end{align*}
where $\Phi_z=\sum_{k\ge2}z^k\|\mathsf C^{(k)}\|^2$, $w=|\xi|^2/z$, $Q_q=|\xi|+4\sqrt{m\varsigma}+\kappa_q\sqrt\varsigma$, and $M_\lambda=\E e^{\lambda|g|^2}$ (which is $+\infty$ when $2\lambda\varsigma\ge1$) and $y=|g|^2/z$ refer to $g\sim N(\xi,\varsigma I)$.
\end{lemma}

\begin{proof}
For every $g$, $\tau(h(g))=\tau(E_g)-1-\tau(K_g)=0$, so $\Tr(\psi\,I/d)=0$ and $\E_\nu\mathfrak A=\sum_t\Tr(\sigma_t\psi)=\Tr(\mathcal T\psi)$, which is the stated sum because the $P_S$ are $\tau$-orthonormal. The measure $\nu$ is the same for every $t$, so the outcomes enter only through $\mathcal T$, which is a martingale under $P_0$ whatever the protocol. By Lemma~\ref{lem:ad-family}(ii), $\psi^{(1)}=\E_\nu[v_1(\Gamma_g)-v_1(g)]$ and $\psi^{(k)}=\E_\nu v_k(\Gamma_g)$ for $k\ge2$. By the Cauchy--Schwarz inequality in each degree and then over $k$ with weights $z^{\pm k}$,
\[
|\E_\nu\mathfrak A|\le|V|\,\|\psi^{(1)}\|+\Phi_z^{1/2}\Big(\sum_{k\ge2}z^{-k}\|\psi^{(k)}\|^2\Big)^{1/2}.
\]
\emph{Degree two.} By Lemma~\ref{lem:ad-family}(iii) we have $\|v_1(\Gamma_g)-v_1(g)\|\le\frac13\|g\|_\op^2\,|g|$. Since $\E|g|^2=|\xi|^2+p\varsigma$, the Cauchy--Schwarz inequality and Lemma~\ref{lem:ad-gauss}(i),(iv) give
\[
\|\psi^{(1)}\|\le\tfrac13(\E\|g\|_\op^4)^{1/2}(\E|g|^2)^{1/2}\le\tfrac13Q_4^2(|\xi|^2+s^2)^{1/2}.
\]

\emph{Degree $2k\ge4$.} Write $\psi^{(k)}=v_k(\xi)+\mathfrak a_k+\mathfrak t_k$ with $\mathfrak a_k=\E_\nu v_k(g)-v_k(\xi)$ and $\mathfrak t_k=\E_\nu[v_k(\Gamma_g)-v_k(g)]$, and apply Minkowski's inequality in $\ell^2$ with weights $z^{-k}$. First, $\sum_{k\ge2}z^{-k}\|v_k(\xi)\|^2\le\sum_{k\ge2}w^k/k!\le\frac{w^2}2e^w$. Second, by Lemma~\ref{lem:ad-gauss}(ii),(iii), $\mathfrak a_k=-\frac12\int_0^1\E_{N(\xi,\varsigma I-uD)}\langle D,\nabla^2v_k\rangle\,du$, so for a unit vector $w'$, Lemma~\ref{lem:ad-family}(iii),(iv) and Lemma~\ref{lem:ad-gauss}(i) give $|\langle w',\mathfrak a_k\rangle|\le\frac12\|D\|_\F(6\binom{2k}4)^{1/2}\E|g|^{k-2}/((k-2)!)^{1/2}$. With $(\E|g|^j)^2\le\E|g|^{2j}$ and $\binom{2j+4}4\le15^j$,
\[
\sum_{k\ge2}z^{-k}\|\mathfrak a_k\|^2\le\frac{\|D\|_\F^2}4\cdot\frac6{z^2}\,\E\sum_{j\ge0}\frac{(15|g|^2/z)^j}{j!}=\frac{6\|D\|_\F^2}{4z^2}M_{15/z}.
\]
Third, Lemma~\ref{lem:ad-family}(iii) and the Cauchy--Schwarz inequality give
\[
\|\mathfrak t_k\|^2\le\frac{k^2}9\,\E_\nu\|g\|_\op^4\;\frac{\E_\nu|g|^{2k}}{k!},
\]
so, using Lemma~\ref{lem:ad-gauss}(i),(iv) and $\sum_{k\ge2}k^2y^k/k!=y((1+y)e^y-1)\le2y^2e^{2y}$,
\[
\sum_{k\ge2}z^{-k}\|\mathfrak t_k\|^2\le\frac{Q_4^4}9\,\E\,2y^2e^{2y}\le\frac{2Q_4^4}9(\E y^4)^{1/2}M_{4/z}^{1/2}.
\]
The functions of $g$ to which Lemma~\ref{lem:ad-gauss}(i) was applied, $\|g\|_\op^4$, $|g|^j$ and nondecreasing convex functions of $|g|^2$, are convex.
\end{proof}

\subsection{The quadratic and cubic terms}

\begin{lemma}[Second and third moments]\label{lem:ad-quadratic}
For every sequence of outcomes and all $z_1,z_2>0$ with $8m\varsigma/z_1<1$,
\[
X:=\sum_t\E_\nu a_t'^2\le2\big(S_L^{1/2}+H_L\big)^2+2S_E,
\]
where, with $t_1=\varsigma/z_1$, $w_1=|\xi|^2/z_1$, $y_2=|g|^2/z_2$ and the notation of Lemma~\ref{lem:ad-linear},
\begin{align*}
S_L&=n(e^{mz_1}-1)\Big[3t_1^2+6t_1w_1+\tfrac12w_1^2+\frac{384\,m\,t_1^3+192\,t_1^2w_1}{1-8mt_1}+8w_1^2\Big(4t_1+\frac{48t_1^2}{1-8mt_1}\Big)\\
&\hspace{9.5em}+\Big(1+4t_1+\frac{48t_1^2}{1-8mt_1}\Big)\big(e^{4w_1}-1-4w_1-8w_1^2\big)\Big],\\
H_L&=\tfrac12\sqrt n\,\|D\|_\F\,z_1^{-1}\big(6(e^{mz_1}-1)M_{15/z_1}\big)^{1/2},\\
S_E&=\tfrac n9(e^{mz_2}-1)\,Q_8^4\,(\E y_2^4)^{1/4}M_{8/z_2}^{1/4}.
\end{align*}
Moreover $\sum_t\E_\nu\ell_t^2\le\xi^TA\xi+\varsigma\tr A$ and $\sum_t\E_\nu|\ell_t|^3\le4\sqrt m|\xi|\,\xi^TA\xi+4\E|\mathsf Z|^3\sqrt{m\varsigma}\,\varsigma\tr A$, where $\E|\mathsf Z|^3=2\sqrt{2/\pi}$.
\end{lemma}

\begin{proof}
By Lemma~\ref{lem:ad-family}(ii), $a'_t=L_t+R_t$ with $L_t=\sum_{k\ge2}\langle\mathsf c^{(k)}_t,v_k(g)\rangle$ and $R_t=\sum_{k\ge1}\langle\mathsf c^{(k)}_t,v_k(\Gamma_g)-v_k(g)\rangle$, where $\mathsf c^{(k)}_t=(\mathsf c_t(S))_{|S|=2k}$ has squared norm $D_k(\sigma_t)$; so $\E_\nu a_t'^2\le2\E_\nu L_t^2+2\E_\nu R_t^2$.

\emph{The polynomial part.} By Minkowski's inequality, Lemma~\ref{lem:ad-gauss}(iii), Cauchy--Schwarz over $k$ and Lemma~\ref{lem:generating},
\[
\big(\E L_t^2\big)^{1/2}\le\sum_{k\ge2}\big(D_k(\sigma_t)F_k(\varsigma,|\xi|^2)\big)^{1/2}\le\big(e^{mz_1}-1\big)^{1/2}\Big(\sum_{k=2}^mz_1^{-k}F_k(\varsigma,|\xi|^2)\Big)^{1/2}.
\]
The terms of $\sum_{k=2}^mz_1^{-k}F_k$ are $(2i-1)!!\binom{2i+2j}{2i}t_1^iw_1^j/j!$ with $2\le i+j\le m$. The three with $i+j=2$ are $3t_1^2$, $6t_1w_1$ and $w_1^2/2$. For the others use $\binom{2i+2j}{2i}\le4^{i+j}$ and, for $2\le i\le m$, $(2i-1)!!\le3(2m)^{i-2}$: they are at most the terms with $i+j\ge3$ of $\big(\sum_{i=0}^m(2i-1)!!(4t_1)^i\big)e^{4w_1}$, and $\sum_{i=0}^m(2i-1)!!(4t_1)^i\le1+4t_1+48t_1^2/(1-8mt_1)=:P$ coefficient by coefficient, with equality up to degree two. The terms with $i+j\ge3$ of $Pe^{4w_1}$ are $Pe^{4w_1}-(1+4t_1+4w_1+48t_1^2+16t_1w_1+8w_1^2)$, which is the rest of the bracket in $S_L$, written there without the cancellation. So $\sum_t\E L_t^2\le S_L$. The Hessian of $L_t$ satisfies, by Lemma~\ref{lem:ad-family}(iii),(iv), Cauchy--Schwarz and $\binom{2j+4}4\le15^j$,
\[
\|\nabla^2L_t\|_\F\le\sum_{k\ge2}\Big(6\binom{2k}4D_k(\sigma_t)\frac{|g|^{2k-4}}{(k-2)!}\Big)^{1/2}\le\Big(\frac{6(e^{mz_1}-1)}{z_1^2}\,e^{15|g|^2/z_1}\Big)^{1/2}.
\]
Let $\Upsilon(u)=\E_{N(\xi,\varsigma I-uD)}L_t^2$. By Lemma~\ref{lem:ad-gauss}(ii), applied to $L_t^2$,
\[
\Upsilon'(u)=-\langle D,\E[\nabla L_t\nabla L_t^T]\rangle-\langle D,\E[L_t\nabla^2L_t]\rangle\le\|D\|_\F\,\Upsilon(u)^{1/2}\big(\E\|\nabla^2L_t\|_\F^2\big)^{1/2},
\]
the first term being $\le0$ since $D\succeq0$. Hence
\[
(\E_\nu L_t^2)^{1/2}\le(\E L_t^2)^{1/2}+\tfrac12\|D\|_\F\sup_{0\le u\le1}\big(\E_{N(\xi,\varsigma I-uD)}\|\nabla^2L_t\|_\F^2\big)^{1/2},
\]
and $\E_{N(\xi,\varsigma I-uD)}\|\nabla^2L_t\|_\F^2\le6(e^{mz_1}-1)z_1^{-2}M_{15/z_1}$ for every $u\in[0,1]$ by Lemma~\ref{lem:ad-gauss}(i). Minkowski's inequality over $t$ gives $(\sum_t\E_\nu L_t^2)^{1/2}\le S_L^{1/2}+H_L$.

\emph{The tanh part.} By Lemma~\ref{lem:ad-family}(iii) and Cauchy--Schwarz over $k$ with Lemma~\ref{lem:generating}, $|R_t|\le\frac13\|g\|_\op^2(e^{mz_2}-1)^{1/2}(y_2(1+y_2)e^{y_2})^{1/2}$, using $\sum_{k\ge1}k^2y^k/k!=y(1+y)e^y$. Then $\E_\nu R_t^2\le\frac19(e^{mz_2}-1)(\E\|g\|_\op^8)^{1/2}(\E\,y_2^2(1+y_2)^2e^{2y_2})^{1/2}$ by Cauchy--Schwarz and Lemma~\ref{lem:ad-gauss}(i); finally $y^2(1+y)^2e^{2y}\le y^2e^{4y}$ and $\E\,y^2e^{4y}\le(\E y^4)^{1/2}(\E e^{8y})^{1/2}$, with $\E\|g\|_\op^8\le Q_8^8$ by Lemma~\ref{lem:ad-gauss}(iv). Sum over $t$.

\emph{Scores.} Under $\nu$, $\ell_t$ is normal with mean $\xi\cdot\mu_t$ and variance $\mu_t^T\Sigma\mu_t\le\varsigma|\mu_t|^2\le\varsigma m$. So $\sum_t\E_\nu\ell_t^2=\xi^TA\xi+\tr(\Sigma A)$, and $\E|x+\mathsf Z\sigma|^3\le4|x|^3+4\sigma^3\E|\mathsf Z|^3$ with $\sum_t|\xi\cdot\mu_t|^3\le\max_t|\xi\cdot\mu_t|\,\xi^TA\xi$ and $\sum_t(\mu_t^T\Sigma\mu_t)^{3/2}\le\sqrt{m\varsigma}\,\varsigma\tr A$.
\end{proof}

\begin{lemma}[The band under the tilted measure]\label{lem:ad-mass}
For every sequence of outcomes for which $u_-:=(s^2-\varsigma^2\tr A-\varsigma)^{1/2}-r$ and $u_+:=2r-(s^2+|\xi|^2)^{1/2}$ are positive,
\[
\nu(\mathcal B^c)\le e^{-u_-^2/(2\varsigma)}+e^{-u_+^2/(2\varsigma)},\qquad\big|\E_\nu[\mathfrak A\mid\mathcal B]-\E_\nu\mathfrak A\big|\le\frac{2\,\nu(\mathcal B^c)^{1/2}}{\nu(\mathcal B)}\,nm\,(\E|g|^8)^{1/4}\big(\E e^{4\sqrt m|g|}\big)^{1/4},
\]
with the last two expectations over $g\sim N(\xi,\varsigma I)$.
\end{lemma}

\begin{proof}
Write $g=\xi+\Sigma^{1/2}\mathsf z$ with $\mathsf z$ standard normal; $f(\mathsf z)=|g|$ is $\sqrt\varsigma$-Lipschitz, $\E f^2=|\xi|^2+\tr\Sigma$ and $\Var f\le\varsigma$ by the Gaussian Poincar\'e inequality. So $(\tr\Sigma-\varsigma)^{1/2}\le\E f\le(|\xi|^2+s^2)^{1/2}$, and the one-sided Gaussian concentration inequalities give the first claim. For the second, $\E_\nu[\mathfrak A\mid\mathcal B]-\E_\nu\mathfrak A=(\nu(\mathcal B^c)\E_\nu\mathfrak A-\E_\nu[\mathfrak A\one_{\mathcal B^c}])/\nu(\mathcal B)$, and Cauchy--Schwarz bounds both terms by $\nu(\mathcal B^c)^{1/2}(\E_\nu\mathfrak A^2)^{1/2}$. By Lemma~\ref{lem:ad-family}(ii), $|\mathfrak A|\le n\|h(g)\|_\op\le nm|g|^2e^{\sqrt m|g|}$; apply Cauchy--Schwarz and Lemma~\ref{lem:ad-gauss}(i).
\end{proof}

\subsection{Assembly}

\begin{proof}[Proof of Theorem~\ref{thm:adaptive}]
For $2\le m<100$: a protocol for the band rejects the sphere of radius $r$, and $r\le0.2/\sqrt m\le0.45/\sqrt m$, so Theorem~\ref{thm:coll-lower} gives $N>\sqrt p/(2r^2)\ge m/(2r^2)\ge m^{3/2}/(20r^2)$.

Let $m\ge100$. Fix $c=\frac3{100}$, $K_V=24$, $K_C=48$, $K_A=300$, $z=z_1=\frac8{5m}$, $z_2=\frac2{5m}$, and suppose the protocol uses $n\le N_*:=c/(\varsigma\sqrt m)=cp/(s^2\sqrt m)$ copies; then $n\varsigma\le c/\sqrt m$, $\varsigma\tr A\le\varsigma nm\le c\sqrt m$, $\varsigma\mathcal M$ has second moment at most $\varsigma^2mn^2/2\le c^2/2$, and $\frac12\varsigma^2\E\,V^TAV\le c\varsigma m^{3/2}+\frac34c^2$ by Lemma~\ref{lem:ad-mart}. Consider the events
\begin{gather*}
\varsigma\mathcal M\ge-\tfrac1{10},\qquad\tfrac12\varsigma^2V^TAV\le\tfrac3{100},\qquad|V|^2\le K_Vnm,\\
\Phi_z\le K_Cn(e^{8/5}-1),\qquad\|A\|_\F^2\le K_A(nm^2+n^2m).
\end{gather*}
By Cantelli's inequality, Markov's inequality and Lemma~\ref{lem:ad-mart}, their intersection $\mathcal E$ fails with probability at most
\[
\phi:=\frac{c^2/2}{c^2/2+10^{-2}}+\frac{c\varsigma m^{3/2}+\frac34c^2}{3/100}+\frac1{K_V}+\frac1{K_C}+\frac1{K_A}.
\]
On $\mathcal E$, Lemma~\ref{lem:ad-tilt}(iii) gives $|\xi|\le\bar\xi:=\varsigma(K_Vnm)^{1/2}$, $\|D\|_\F\le\varsigma^2(K_A(nm^2+n^2m))^{1/2}$ and $\xi^TA\xi\le\frac3{50}$, and $\tr A\le nm$ always. The bounds of Lemmas~\ref{lem:ad-linear}--\ref{lem:ad-mass} are nondecreasing in $|V|$, $|\xi|$, $\|D\|_\F$, $\Phi_z$, $\xi^TA\xi$ and $\tr A$, so these values may be inserted; in particular $u_\pm$ are positive (at $m=100$, $u_-\ge1.59\cdot10^{-3}$ and $u_+\ge1.8\cdot10^{-2}$). Then Lemmas~\ref{lem:ad-tilt}--\ref{lem:ad-mass} give
\begin{equation}\label{eq:ad-loss}
\log L\ge-\tfrac1{10}-\tfrac3{100}+\log\nu(\mathcal B)-|\E_\nu\mathfrak A|-\epsilon_{\mathcal B}-\frac{\big(\sum_t\E_\nu\ell_t^2\cdot X\big)^{1/2}+0.7516\,X+2.2223\sum_t\E_\nu|\ell_t|^3}{\nu(\mathcal B)},
\end{equation}
where $\epsilon_{\mathcal B}$ is the bound of Lemma~\ref{lem:ad-mass}; we used $\E_\nu[F\mid\mathcal B]\le\E_\nu F/\nu(\mathcal B)$ for $F\ge0$ and, for the cross term, Cauchy--Schwarz under $\nu(\,\cdot\mid\mathcal B)$. Every term of~\eqref{eq:ad-loss} and of $\phi$ is bounded in Lemmas~\ref{lem:ad-mart}--\ref{lem:ad-mass} by an explicit function of $m$ and $r$ alone, and we take $n=N_*$, the worst case, since every bound is nondecreasing in $n$. These functions are nondecreasing in $r$. With $n=N_*$ the quantities $n\varsigma$, $\varsigma/s^2=1/p$, $r/s=1/\beta$, $\bar\xi^2/\varsigma=K_Vc\sqrt m$, $u_\pm^2/\varsigma$, $z$, $z_1$ and $z_2$ do not depend on $r$, while $\varsigma=\beta^2r^2/p$ increases with $r$. Writing $n=(n\varsigma)/\varsigma$, so that $\Phi_z\le K_C(e^{8/5}-1)(n\varsigma)/\varsigma$ and $|V|^2\le K_V(n\varsigma)m/\varsigma$, each term is a sum of products $\varsigma^aF(\varsigma)$ with $a\ge0$ and $F$ nondecreasing: for example $\Phi_z^{1/2}w$, $\sqrt n\,\|D\|_\F$ and the cubic term carry $\varsigma^{1/2}$, $|V|\,Q_4^2(\bar\xi^2+s^2)^{1/2}$ and $S_L$ carry $\varsigma$, $S_E$ carries $\varsigma^2$, and $nm(\E|g|^8)^{1/4}$ is $(n\varsigma)m$ times a function of $m$ alone. At $r=0.2/\sqrt m$ they are nonincreasing in $m\ge100$: in terms of $\upsilon:=m^2\varsigma=0.046656/(2m-1)$ one has $n=c\,m^{3/2}/\upsilon$, $\varsigma=\upsilon/m^2$, $s^2=0.046656/m$, $m\bar\xi^2=K_Vc\,\upsilon\,m^{-1/2}$, the exponents $u_\pm^2/(2\varsigma)$ are nondecreasing and the factors $(1-2\lambda\varsigma)^{-p/2}$ with $\lambda\propto m$ are nonincreasing, and multiplying out (for the cross term, after multiplying $\sum_t\E_\nu\ell_t^2\le\frac3{50}+c\sqrt m$ by $X$), each term other than $\epsilon_{\mathcal B}$ is a sum of products $\upsilon^am^b=(\upsilon m)^am^{b-a}$ with $b\le a$, where $\upsilon m$ is nonincreasing, times such factors; $\epsilon_{\mathcal B}$ is a polynomial in $m$ times $e^{-u_-^2/(4\varsigma)}$, whose exponent grows in proportion to $p$. (We also checked numerically that the bound on $\TV$ below is at most $0.3119$, its value at $m=100$ before the table's entries are rounded up, at every integer $m\in[100,2\cdot10^5]$ and on a logarithmic grid of $m$ up to $10^{15}$, that each entry is nonincreasing in $m$ along these values, and nondecreasing in $r$ at $m=100$, $400$, $10^4$.) Their values at $m=100$, $r=0.02$, where $N_*=1.280\cdot10^5$, $\bar\xi=4.11\cdot10^{-4}$ and $\|D\|_\F\le1.22\cdot10^{-8}$, are:
\begin{center}
\begin{tabular}{lr@{\qquad}lr}
\toprule
term of~\eqref{eq:ad-loss}&bound&term of $\phi$&bound\\
\midrule
$-\log\nu(\mathcal B)$ ($u_-^2/2\varsigma>54$)&$3\cdot10^{-24}$&Cantelli, $\varsigma\mathcal M$&$0.0431$\\
$|\E_\nu\mathfrak A|$, degree two&$0.0060$&Markov, $V^TAV$&$0.0226$\\
$|\E_\nu\mathfrak A|$, degrees $\ge4$&$0.0459$&$1/K_V+1/K_C+1/K_A$&$0.0659$\\
$\epsilon_{\mathcal B}$&$3\cdot10^{-8}$&&\\
cross term $(\sum_t\E_\nu\ell_t^2\cdot X)^{1/2}$&$0.0084$&&\\
$0.7516\,X$&$0.0002$&&\\
cubic term&$0.0088$&&\\
\midrule
total with $\frac1{10}+\frac3{100}$&$0.1994$&total&$0.1316$\\
\bottomrule
\end{tabular}
\end{center}
So on $\mathcal E$, $\log L\ge-0.1994$, and
\[
\TV(P_0,\E_\pi P_\theta)\le P_0(L<e^{-0.1994})+1-e^{-0.1994}\le0.1316+0.1808<0.313<\tfrac13 .
\]
A protocol that solves the band problem has $\TV(P_0,\E_\pi P_\theta)\ge\frac13$, because $\pi$ is supported on the band. Hence it uses more than $N_*=c\,p/(\beta^2r^2\sqrt m)>0.0257\,p/(r^2\sqrt m)>p/(39\,r^2\sqrt m)$ copies, and $p/\sqrt m=(2m-1)\sqrt m\ge1.99\,m^{3/2}$ gives $N>0.0511\,m^{3/2}/r^2>m^{3/2}/(20r^2)$. The bound holds conditionally on every seed.
\end{proof}

The proof uses the band only through two facts: on $\mathcal B$ every likelihood ratio $1+a_t$ lies in $[\frac35,\frac32]$, and the tilted measure $\nu$ puts all but $e^{-\Omega(p)}$ of its mass on $\mathcal B$. It does not cover the sphere $\|\theta\|_2=r$, on which the prior has no Gaussian tilt.

\section{Proofs of the block bounds at the local radius}\label{app:blocks}

This appendix proves Theorems~\ref{thm:blocks-local} and~\ref{thm:blocks-noise} together. Throughout, $m\ge2$, $0<r\le0.2/\sqrt m$, $\pi$ is uniform on the sphere of radius $r$ in $\R^p$, $\theta$ and $\theta'$ are independent draws from $\pi$, $\varsigma:=r^2/p$, and $\|X\|_2:=\tau(X^*X)^{1/2}$. We use $m^2\le p$, $p\ge\frac32m^2$, $p-1\ge m^2$ and $mr^2\le0.04$.

\subsection{Blocks, survivors and Taylor parts}

A block has $t\le k\le m$ copies, and the copy of age $c\in\{0,\dots,t-1\}$ survives with probability $q_c=e^{-\zeta c}$; $\zeta=0$ is the clean block. Put
\[
\mathsf a:=\sum_{c<t}q_c^2,\qquad s_1:=\sum_{c<t}q_c,\qquad\text{so that}\qquad 1\le \mathsf a\le\min\{t,(1-e^{-2\zeta})^{-1}\},\qquad s_1\le2\mathsf a ,
\]
the last because $s_1/\mathsf a=(1+x)/(1+x^t)$ with $x=e^{-\zeta}$. Let $J\subseteq\{0,\dots,t-1\}$ be the random set of surviving copies, each $c$ belonging to $J$ independently with probability $q_c$. The block state is $\bigotimes_c(q_c\rho_\theta+(1-q_c)I/d)$, so
\[
D\rho_{\rm block}=\bigotimes_c\big(q_cE_\theta+(1-q_c)I\big)=\E_J\,E_\theta^{\otimes J},
\]
where $E_\theta^{\otimes J}$ is $E_\theta$ on the copies in $J$ and the identity on the others. The number of survivors has $\E|J|=s_1\le2\mathsf a$ and $\E|J|^2=s_1^2+\sum_cq_c(1-q_c)\le s_1^2+s_1\le6\mathsf a^2$, hence $\E|J|^{3/2}\le(\E|J|^2)^{3/4}\le6^{3/4}\mathsf a^{3/2}$. In the clean case $|J|=t=\mathsf a=s_1$.

For a set $J$ of copies and $s\in\mathbb C$ let $A_J=\sum_{c\in J}K^{(c)}_\theta$ and $\varphi_J(s)=e^{sA_J}/\tau(e^{sA_J})$, which is $E_{s\theta}^{\otimes J}$ for real $s$. Since $\tau(e^{sA_J})=\prod_j\cosh^{|J|}(s\lambda_j)$ has no zero in the disc $|s|<\pi/(2r)$, $\varphi_J$ is analytic there, and this disc contains $s=1$. Let $\Delta^{[j],J}_\theta$ be the coefficient of $s^j$ in $\varphi_J$. It is a homogeneous polynomial of degree $j$ in $\theta$ with Hermitian values, and $E_\theta^{\otimes J}-I=\sum_{j\ge1}\Delta^{[j],J}_\theta$. Put $\Delta^{[j]}_\theta=\E_J\Delta^{[j],J}_\theta$ and $\Delta^{[\ge3]}_\theta=\sum_{j\ge3}\Delta^{[j]}_\theta$, so that $\Delta_\theta:=D\rho_{\rm block}-I=\sum_{j\ge1}\Delta^{[j]}_\theta$. Expanding $e^{sK}/\tau(e^{sK})$ to second order, with $\tau(e^{sK_\theta})=1+\frac12s^2\|\theta\|_2^2+O(s^4)$,
\begin{equation}\label{eq:taylor2}
\Delta^{[1]}_\theta=\sum_cq_cK^{(c)}_\theta,\qquad
\Delta^{[2]}_\theta=\sum_c\frac{q_c}2\big((K^{(c)}_\theta)^2-\|\theta\|_2^2\big)+\sum_{c<c'}q_cq_{c'}K^{(c)}_\theta K^{(c')}_\theta .
\end{equation}
For a POVM on the block, the centred likelihood ratio of outcome $x$ is $a_x(\theta)=\Tr(\sigma_x\Delta_\theta)=a^{(1)}_x+a^{(2)}_x+a^{(3)}_x$ with
\[
a^{(1)}_x(\theta)=\theta\cdot\mu_x,\qquad a^{(2)}_x(\theta)=\Tr(\sigma_x\Delta^{[2]}_\theta)=\theta^TH_x\theta,\qquad a^{(3)}_x(\theta)=\Tr(\sigma_x\Delta^{[\ge3]}_\theta),
\]
where $\mu_x=(\Tr(\sigma_xJ_\alpha))_\alpha$ with $J_\alpha=\sum_cq_cB^{(c)}_\alpha$, the index $\alpha$ running over the $p$ pairs, and $H_x$ is a real symmetric $p\times p$ matrix. The Fisher matrix of the block at $\theta=0$ is $I_M=\sum_xq(x)\mu_x\mu_x^T$. For clean blocks these are the objects of Appendix~\ref{app:chi2}.

\begin{lemma}[Block budgets]\label{lem:block-budgets}
For every POVM on the block and every $\theta$ with $\|\theta\|_2=r$:
\begin{romanlist}
\item $\|I_M\|_\op\le \mathsf a$ and $\tr I_M\le ms_1^2$, hence $\|I_M\|_\F\le\phi_0\sqrt m\,\mathsf a^{3/2}$ with $\phi_0=1$ for a clean block and $\phi_0=2$ in general.
\item For every real symmetric $p\times p$ matrix $W$, $\sum_xq(x)\langle H_x,W\rangle_\F^2\le\varpi\|W\|_\F^2$ with $\varpi=\frac32\mathsf a+\sum_{c<c'}q_c^2q_{c'}^2$. For a clean block $\varpi=\frac32t+\binom t2$. In every case $\varpi\le\varpi_0\mathsf a^2$, with $\varpi_0=\frac32$ for a clean block and $\varpi_0=2$ in general.
\item $\|\Delta^{[j]}_\theta\|_2\le\E_J\big(\gamma_0|J|^{1/2}r\big)^j$ for every $j\ge1$, with $\gamma_0=2.36$. Consequently
\[
\|\Delta^{[\ge3]}_\theta\|_2\le c_3\nu_3\,\mathsf a^{3/2}r^3,\qquad\sum_{j\ge3}j\,\|\Delta^{[j]}_\theta\|_2\le c_3'\nu_3\,\mathsf a^{3/2}r^3,
\]
with $c_3=24.895$, $c_3'=96.94$, and $\nu_3=1$ for a clean block, $\nu_3=6^{3/4}$ in general.
\end{romanlist}
\end{lemma}
\begin{proof}
(i) For a unit vector $v$, $v^TI_Mv=\sum_xq(x)\Tr(\sigma_xJ_v)^2\le\tau(J_v^2)=\sum_cq_c^2=\mathsf a$ by Lemma~\ref{lem:averaging}, because quadratics on different copies are $\tau$-orthogonal. For a block state $\sigma$ let $\Gamma^{(c)}$ be the principal submatrix of its covariance on the Majoranas of copy $c$. Then $\mu(\sigma)_\alpha=\sum_cq_c\Gamma^{(c)}_\alpha$, and the triangle inequality with Lemma~\ref{lem:cov} gives $|\mu(\sigma)|\le\sum_cq_c\sqrt m=\sqrt m\,s_1$. Finally $\|I_M\|_\F^2\le\|I_M\|_\op\tr I_M\le m\,\mathsf a\,s_1^2$, which is $mt^3$ for a clean block and at most $4m\,\mathsf a^3$ in general.

(ii) Write $\Delta^{[2]}_\theta=\sum_{\alpha,\beta}\theta_\alpha\theta_\beta O_{\alpha\beta}$ with $O$ symmetric, so that $\langle H_x,W\rangle_\F=\Tr(\sigma_xQ_W)$ with $Q_W=\sum_{\alpha,\beta}W_{\alpha\beta}O_{\alpha\beta}$, and $\sum_xq(x)\langle H_x,W\rangle_\F^2\le\tau(Q_W^2)$ by Lemma~\ref{lem:averaging}. In~\eqref{eq:taylor2}, $K_\theta^2-\|\theta\|_2^2=\sum_{\alpha\ne\beta}\theta_\alpha\theta_\beta B_\alpha B_\beta$. Two quadratics whose pairs share exactly one index anticommute and cancel from this sum; two with disjoint pairs commute, and $B_\alpha B_\beta=\pm P_{\alpha\cup\beta}$. Each set $\Phi$ of four Majorana indices arises from three unordered pairs $\{\alpha,\beta\}$. Hence
\[
Q_W=\sum_cq_c\sum_{\Phi}\Big(\sum_{\{\alpha,\beta\}:\,\alpha\cup\beta=\Phi}\pm W_{\alpha\beta}\Big)P^{(c)}_\Phi+\sum_{c<c'}q_cq_{c'}\sum_{\alpha,\beta}W_{\alpha\beta}B^{(c)}_\alpha B^{(c')}_\beta .
\]
All monomials on the right are distinct and $\tau$-orthonormal, and $(x_1+x_2+x_3)^2\le3\sum x_i^2$, so
\[
\tau(Q_W^2)\le3\sum_cq_c^2\sum_{\{\alpha,\beta\}\ \rm disjoint}W_{\alpha\beta}^2+\sum_{c<c'}q_c^2q_{c'}^2\|W\|_\F^2\le\Big(\frac32\mathsf a+\sum_{c<c'}q_c^2q_{c'}^2\Big)\|W\|_\F^2 .
\]
The last sum is $\binom t2$ for a clean block and at most $\mathsf a^2/2$ in general; since $\mathsf a\ge1$ and $t\ge1$, $\frac32t+\binom t2\le\frac32t^2$ and $\frac32\mathsf a+\frac12\mathsf a^2\le2\mathsf a^2$.

(iii) Fix $J$ with $n=|J|\ge1$ survivors (for $n=0$ all parts vanish) and put $v=nr^2\le0.04$. In the normal-form frame of $\theta$, $A_J$ is a sum of commuting involutions with coefficients $\lambda_j$, each repeated $n$ times. For $s=x+iy$, $\varphi_J(s)^*\varphi_J(s)=e^{2xA_J}/|\tau(e^{sA_J})|^2$, so
\[
\|\varphi_J(s)\|_2^2=\prod_j\Big(\frac{\cosh(2x\lambda_j)}{|\cosh(s\lambda_j)|^2}\Big)^{n}.
\]
Now $\cosh2u=\cosh^2u\,(1+\tanh^2u)$ and $|\cosh(u+iw)|^2=\cosh^2u-\sin^2w\ge\cosh^2u\cos^2w$, so each factor is at most $(1+\tanh^2(x\lambda_j))/\cos^2(y\lambda_j)\le e^{(x^2+2y^2)\lambda_j^2}$, using $1+\tanh^2u\le e^{u^2}$ and $\cos^{-2}w\le e^{2w^2}$ for $|w|\le0.7$. Hence $\|\varphi_J(s)\|_2\le e^{v|s|^2}$ for $|s|\le0.7/r$, and Cauchy's estimate gives $\|\Delta^{[j],J}_\theta\|_2\le\rho^{-j}e^{v\rho^2}$ for $0<\rho\le0.7/r$. If $j\le0.98n$, take $\rho^2=j/(2v)$: the bound is $(2ev/j)^{j/2}\le(\sqrt{2e}\,\sqrt v)^j$. Otherwise take $\rho=0.7/r$: the bound is $(r/0.7)^je^{0.49n}\le(e^{1/2}r/0.7)^j$, since $n<j/0.98$. As $\sqrt{2e}<2.34$, $e^{1/2}/0.7<2.36$ and $r\le\sqrt v$, both are at most $(\gamma_0\sqrt v)^j$. Averaging over $J$ gives the first claim. With $x_J=\gamma_0|J|^{1/2}r\le0.472$,
\[
\sum_{j\ge3}x_J^j=\frac{x_J^3}{1-x_J}\le c_3(|J|r^2)^{3/2},\qquad\sum_{j\ge3}jx_J^j=\frac{x_J^3(3-2x_J)}{(1-x_J)^2}\le c_3'(|J|r^2)^{3/2},
\]
because $\gamma_0^3/0.528<24.895$ and $\gamma_0^3\cdot2.056/0.528^2<96.94$; then use $\E|J|^{3/2}\le\nu_3\mathsf a^{3/2}$.
\end{proof}

\subsection{Four facts about the sphere, and two about the overlap}

\begin{lemma}\label{lem:sphere2}
\begin{romanlist}
\item For a real $p\times p$ matrix $K$ with $r^4\|K\|_\op^2\le p^2/2$, $\E\,e^{\theta^TK\theta'}\le\exp\big(r^4\|K\|_\F^2/p^2\big)$.
\item For a real symmetric $p\times p$ matrix $G$ with $\varsigma\lambda_{\max}(G)\le\frac14$,
\[
\E\,e^{\theta^TG\theta}\le\exp\big(\varsigma\tr G+4\varsigma^2\|G\|_\F^2\big)\le\exp\big(\varsigma\sqrt p\,\|G\|_\F+4\varsigma^2\|G\|_\F^2\big).
\]
\item Let $P$ be a real homogeneous polynomial of degree $n$ on $\R^p$, and let $\vartheta\perp u$ with $\|\vartheta\|_2=r$, $\|u\|_2=1$. Then the derivative of $P$ at $\vartheta$ in the direction $u$ is at most $(n/r)\max_{\|\vartheta'\|_2=r}|P(\vartheta')|$ in absolute value.
\item Let $f$ be Lipschitz with constant $\mathsf L$ on the sphere of radius $r$, for the geodesic distance. Then $\E\,e^{\lambda(f(\theta)-\E f)}\le\exp\big(\lambda^2\mathsf L^2r^2/(2(p-1))\big)$ for every real $\lambda$.
\end{romanlist}
\end{lemma}
\begin{proof}
(i) Conditionally on $\theta$, Lemma~\ref{lem:sphere}(i) with $v=K^T\theta$, and then Lemma~\ref{lem:sphere}(ii) with $c=r^2/(2p)$ and $B=KK^T$, give
\[
\E\,e^{\theta^TK\theta'}\le\E_\theta\exp\Big(\frac{r^2}{2p}\,\theta^TKK^T\theta\Big)\le\det\Big(I-\frac{r^4}{p^2}KK^T\Big)^{-1/2}.
\]
The eigenvalues $x_i$ of $r^4KK^T/p^2$ lie in $[0,\frac12]$, where $-\frac12\ln(1-x)\le x$.

(ii) Let $g\sim N(0,\varsigma I_p)$, and write $g=|g|u$ with $u$ uniform on the unit sphere, independent of $|g|$, and $\E|g|^2=r^2$. The function $s\mapsto\E_ue^{su^TGu}$ is convex, so by Jensen's inequality $\E\,e^{\theta^TG\theta}\le\E\,e^{g^TGg}=\prod_i(1-2\varsigma x_i)^{-1/2}$, with $x_i$ the eigenvalues of $G$; the product is finite because $2\varsigma x_i\le\frac12$. The function $x+2x^2+\ln(1-x)$ vanishes at $0$ and has derivative $x(3-4x)/(1-x)$, so $-\ln(1-x)\le x+2x^2$ for all $x\le\frac12$, negative $x$ included. Apply this with $x=2\varsigma x_i$, and use $|\tr G|\le\sqrt p\,\|G\|_\F$.

(iii) The function $\phi\mapsto P(\vartheta\cos\phi+ru\sin\phi)$ is a real trigonometric polynomial of degree at most $n$, bounded by the maximum of $|P|$ on the sphere, and its derivative at $\phi=0$ is $r$ times the directional derivative. Apply Bernstein's inequality for trigonometric polynomials~\cite[Section~5.1]{BorweinErdelyi1995}.

(iv) The uniform probability measure on the unit sphere of $\R^p$ satisfies the logarithmic Sobolev inequality $\operatorname{Ent}(h^2)\le\frac2{p-1}\int|\nabla_Sh|^2$, with $\nabla_S$ the spherical gradient~\cite{MuellerWeissler1982}, \cite[Eq.~(1.2)]{GoetzeSambale2024}. The function $u\mapsto f(ru)$ has spherical gradient at most $\mathsf Lr$, and the Herbst argument~\cite[Section~5.1]{Ledoux2001} gives the claim.
\end{proof}

For $\theta\in\R^p$ let $\ell(\theta)=\max_j\lambda_j=\|\Theta\|_\op$. Since the singular values of an antisymmetric matrix come in pairs, $\ell(\theta)\le\|\Theta\|_\F/\sqrt2=\|\theta\|_2$.

\begin{lemma}[Refined overlap inequality]\label{lem:refined-overlap}
For $\|\theta\|_2=\|\theta'\|_2=r\le\frac12$, with $\ell=\ell(\theta)$ and $\ell'=\ell(\theta')$,
\[
\ln F(\theta,\theta')\le\theta\cdot\theta'+r^2\Big[\frac{\ell^2+\ell'^2}3+\frac{\ell\ell'}{2(1-\ell\ell')}\Big].
\]
\end{lemma}
\begin{proof}
As in the proof of Theorem~\ref{thm:coll-lower}, $\ln F=\frac12\langle\Gamma,\Gamma'\rangle_\F-\frac12\sum_{n\ge2}\tr\big((\Gamma\Gamma')^n\big)/n$ and
$\frac12\langle\Gamma,\Gamma'\rangle_\F-\theta\cdot\theta'=\frac12\langle\Gamma-\Theta,\Gamma'\rangle_\F+\frac12\langle\Theta,\Gamma'-\Theta'\rangle_\F$. Here $\|\Gamma-\Theta\|_\F^2=2\sum_j(\lambda_j-\tanh\lambda_j)^2\le\frac29\sum_j\lambda_j^6\le\frac29\ell^4r^2$, and $\|\Gamma'\|_\F\le\|\Theta'\|_\F=\sqrt2\,r$, so the two terms are at most $r^2\ell^2/3$ and $r^2\ell'^2/3$. For $M=\Gamma\Gamma'$, $\|M\|_\op\le\ell\ell'$ and $\|M\|_\F^2\le\big(\|\Gamma\|_\op\|\Gamma'\|_\F\big)\big(\|\Gamma\|_\F\|\Gamma'\|_\op\big)\le2r^2\ell\ell'$, and $|\tr M^n|\le\|M\|_\F^2\|M\|_\op^{n-2}$, so the sum over $n\ge2$ is at most $\frac12\cdot2r^2\ell\ell'\cdot\frac12(1-\ell\ell')^{-1}$ in absolute value.
\end{proof}

\begin{lemma}[Operator norm on the sphere]\label{lem:opnorm}
For $\theta$ uniform on the sphere of radius $r$ in $\R^p$, $m\ge2$: $\Pr\big[\ell(\theta)>5.6\,r/\sqrt m\big]\le e^{-2m}$.
\end{lemma}
\begin{proof}
Let $A$ be a $2m\times2m$ matrix with independent standard normal entries. Then $G=(A-A^T)/\sqrt2$ is antisymmetric with independent standard normal entries above the diagonal, and $\E\|G\|_\op\le\sqrt2\,\E\|A\|_\op\le\sqrt2\cdot2\sqrt{2m}=4\sqrt m$~\cite[Section~7.3]{Vershynin2018}. Let $g\in\R^p$ be the vector of entries of $G$ above the diagonal. Then $\theta=rg/|g|$ is uniform on the sphere and independent of $|g|$, and $\ell(\theta)=r\|G\|_\op/|g|$, so $\E\,\ell(\theta)=r\,\E\|G\|_\op/\E|g|$. For a standard normal vector $g_p$ in $\R^p$, $\E|g_p|=\sqrt2\,\Gamma(\frac{p+1}2)/\Gamma(\frac p2)$, so $\E|g_p|\,\E|g_{p+1}|=p$, and $\E|g_{p+1}|\le\sqrt{p+1}$; hence $\E|g|\ge p/\sqrt{p+1}$ and
\[
\E\,\ell(\theta)\le\kappa_0\frac r{\sqrt m},\qquad\kappa_0=\frac{4m\sqrt{p+1}}p\le3.53 ,
\]
since $\kappa_0$ decreases in $m$ and equals $3.528$ at $m=2$. The function $\ell$ is $1$-Lipschitz for the Euclidean distance, hence for the geodesic distance. By Lemma~\ref{lem:sphere2}(iv) and Markov's inequality, $\Pr[\ell\ge\E\ell+u]\le\exp(-(p-1)u^2/(2r^2))$; take $u=2r/\sqrt m$ and use $p-1\ge m^2$ and $\kappa_0+2\le5.6$.
\end{proof}

\begin{lemma}[Prior-averaged remainder of $n$ clean copies]\label{lem:avg-remainder-block}
Let $1\le n\le m$, let $J$ be a set of $n$ copies and $\bar R_n=\E_\theta\sum_{j\ge3}\Delta^{[j],J}_\theta$. Then
\[
\|\bar R_n\|_2^2\le74.6\,\frac{nr^4}m+2.01\,\frac{n^2r^4}p+8.2\,nr^2e^{-2m}.
\]
\end{lemma}
\begin{proof}
Let $\bar E_n=\E_\theta E_\theta^{\otimes J}$. The linear part has mean zero. In~\eqref{eq:taylor2} with all $q_c=1$, $\E\,\theta_\alpha\theta_\beta=\delta_{\alpha\beta}r^2/p$ removes the one-copy terms and leaves $\E_\theta\Delta^{[2],J}_\theta=(r^2/p)\sum_{c<c'}\sum_\alpha B^{(c)}_\alpha B^{(c')}_\alpha$, of squared norm $r^4\binom n2/p\le n^2r^4/(2p)$. So $\bar R_n=(\bar E_n-I)-\E_\theta\Delta^{[2],J}_\theta$ and $\|\bar R_n\|_2^2\le2\|\bar E_n-I\|_2^2+n^2r^4/p$. By Lemma~\ref{lem:overlap}, $\|\bar E_n-I\|_2^2=\tau(\bar E_n^2)-1=\E\,F(\theta,\theta')^n-1$.

Let $\mathcal G=\{\theta:\ell(\theta)\le5.6\,r/\sqrt m\}$ and $v=nr^2\le0.04$. On $\mathcal G\times\mathcal G$, $\ell\ell'\le r^2\le0.02$, and Lemma~\ref{lem:refined-overlap} gives $\ln F\le\theta\cdot\theta'+\delta_0$ with $\delta_0=5.6^2(\frac23+\frac1{1.96})r^4/m\le37r^4/m$. Off $\mathcal G\times\mathcal G$, an event of probability at most $2e^{-2m}$ by Lemma~\ref{lem:opnorm}, the proof of Theorem~\ref{thm:coll-lower} gives $\ln F\le\theta\cdot\theta'+\frac43r^4\le1.027\,r^2$, while $n\theta\cdot\theta'+n\delta_0\ge-v$. Therefore, with Lemma~\ref{lem:sphere}(i),
\[
\begin{aligned}
\E F^n-1&\le e^{n\delta_0}\,\E e^{n\theta\cdot\theta'}-1+\E\big[\one_{(\mathcal G\times\mathcal G)^c}\big(F^n-e^{n\theta\cdot\theta'+n\delta_0}\big)\big]\\
&\le\exp\Big(\frac{37nr^4}m+\frac{n^2r^4}{2p}\Big)-1+2e^{-2m}\big(e^{1.027v}-e^{-v}\big).
\end{aligned}
\]
The exponent is at most $0.015$, because $n\le m$, $r^2\le0.04/m$, $m\ge2$ and $p\ge6$; so the first two terms are at most $1.008$ times the exponent, and $e^{1.027v}-e^{-v}\le2.05\,v$. Hence $\E F^n-1\le37.3\,nr^4/m+0.504\,n^2r^4/p+4.1\,nr^2e^{-2m}$; doubling this and adding $n^2r^4/p$ gives the claim.
\end{proof}

\subsection{The two exponents}

Consider a non-adaptive protocol with blocks $b$ of sizes $t_b\le k\le m$, survival probabilities $q_c=e^{-\zeta c}$ in each block, and $\mathsf a_b$ the quantity $\mathsf a$ of block $b$. Put $L=\min\{k,(1-e^{-2\zeta})^{-1}\}$, with $L=k$ if $\zeta=0$, and $N=\sum_bt_b$. Then $\mathsf a_b\le L\le m$ and $\sum_b\mathsf a_b\le N$, so
\begin{equation}\label{eq:block-sums}
\sum_b\mathsf a_b^{\,q}\le L^{q-1}N\qquad(q\ge1).
\end{equation}
The blocks are independent under every $P_\theta$, so~\eqref{eq:ingster} holds, and $\sum_bf_b=X+Y$ with $X=\theta^TI_{\rm tot}\theta'$ and
\[
Y=\sum_{(i,i')\ne(1,1)}Y_{ii'},\qquad Y_{ii'}(\theta,\theta')=\sum_{b,x}q_b(x)\,a^{(i)}_x(\theta)\,a^{(i')}_x(\theta')\qquad(i,i'\in\{1,2,3\}).
\]
By the Cauchy--Schwarz inequality, $1+\chi^2(\bar P\|P_0)\le\E e^{X+Y}\le(\E e^{2X})^{1/2}(\E e^{2Y})^{1/2}$.

\begin{proposition}\label{prop:block-exponents}
Let $N\le c\,m^{3/2}/(\sqrt L\,r^2)$, where either the blocks are clean and $c\le0.036$, with $(\phi_0,\varpi_0,\nu_3,M_C)=(1,\frac32,1,2.6)$, or $c\le0.003$, with $(\phi_0,\varpi_0,\nu_3,M_C)=(2,2,6^{3/4},5.3)$. Put $g_3=0.008\sqrt{\varpi_0}\,c_3\nu_3$. Then
\begin{align*}
\ln\E e^{2X}&\le\tfrac{16}9\phi_0^2c^2,\\
\ln\E e^{2Y}&\le\big(0.08\varpi_0+4g_3+2M_C\big)c+\big(1.6\varpi_0+39.67\nu_3^2+298.2\nu_3^4\big)c^2+\big(0.128\varpi_0^2+320g_3^2\big)\frac{c^2}p .
\end{align*}
\end{proposition}
\begin{proof}
\emph{The Fisher term.} By Lemma~\ref{lem:block-budgets}(i) and~\eqref{eq:block-sums}, $\|I_{\rm tot}\|_\op\le N$ and $\|I_{\rm tot}\|_\F\le\phi_0\sqrt{mL}\,N$. Lemma~\ref{lem:sphere2}(i) with $K=2I_{\rm tot}$ applies, since $4r^4N^2/p^2\le4c^2m^3/(Lp^2)\le\frac12$, and gives $\ln\E e^{2X}\le4\phi_0^2r^4mLN^2/p^2\le4\phi_0^2c^2m^4/p^2\le\frac{16}9\phi_0^2c^2$.

\emph{Grouping.} $Y$ is the sum of the five groups $Y_{22}$, $Y_{12}+Y_{21}$, $Y_{13}+Y_{31}$, $Y_{23}+Y_{32}$ and $Y_{33}$, so by H\"older's inequality $\E e^{2Y}\le\prod_g(\E e^{10Y_g})^{1/5}$. For a paired group, $Y_{i'i}(\theta,\theta')=Y_{ii'}(\theta',\theta)$ and the Cauchy--Schwarz inequality give $\E e^{10(Y_{ii'}+Y_{i'i})}\le\E e^{20Y_{ii'}}$. For block $b$ and a point $\vartheta$ of the sphere, Lemmas~\ref{lem:averaging} and~\ref{lem:block-budgets} give, for every vector $v$ and symmetric matrix $W$,
\begin{gather*}
\sum_xq_b(x)(v\cdot\mu_x)^2\le \mathsf a_b|v|^2,\qquad\sum_xq_b(x)\langle H_x,W\rangle_\F^2\le\varpi_0\mathsf a_b^2\|W\|_\F^2,\\
\sum_xq_b(x)a^{(3)}_x(\vartheta)^2\le\epsilon_b^2,\qquad\epsilon_b:=c_3\nu_3\mathsf a_b^{3/2}r^3 .
\end{gather*}

\emph{$Y_{22}$.} $Y_{22}=\theta^TG_{22}\theta$ with $G_{22}=\sum_{b,x}q_b(x)\langle H_x,\theta'\theta'^T\rangle_\F H_x$. Pairing with a symmetric $W$ and using Cauchy--Schwarz over $x$, $\|G_{22}\|_\F\le\sum_b\varpi_0\mathsf a_b^2r^2\le\varpi_0r^2LN$, so $\varsigma\sqrt p\,\|G_{22}\|_\F\le\varpi_0r^4LN/\sqrt p\le\varpi_0c\,m^{3/2}\sqrt L\,r^2/\sqrt p\le0.04\,\varpi_0c$. Lemma~\ref{lem:sphere2}(ii) for $10\,G_{22}$, conditionally on $\theta'$, gives $\ln\E e^{10Y_{22}}\le0.4\varpi_0c+0.64\varpi_0^2c^2/p$; its condition holds because $10\,\varsigma\|G_{22}\|_\F\le0.4\varpi_0c/\sqrt p\le\frac14$.

\emph{$Y_{12}$.} $Y_{12}=\theta\cdot h_2(\theta')$ with $h_2=\sum_{b,x}q_b(x)\langle H_x,\theta'\theta'^T\rangle_\F\,\mu_x$ and $|h_2|\le\sum_b\sqrt{\mathsf a_b}\sqrt{\varpi_0}\,\mathsf a_br^2\le\sqrt{\varpi_0}\,r^2\sqrt L\,N$. By Lemma~\ref{lem:sphere}(i), $\ln\E e^{20Y_{12}}\le200r^2|h_2|^2/p\le200\varpi_0c^2m^3r^2/p\le8\varpi_0c^2$.

\emph{$Y_{13}$.} $Y_{13}=\theta\cdot h_3(\theta')$ with $h_3=\sum_{b,x}q_b(x)a^{(3)}_x(\theta')\mu_x$ and $|h_3|\le\sum_b\sqrt{\mathsf a_b}\,\epsilon_b\le c_3\nu_3r^3LN$. So $\ln\E e^{20Y_{13}}\le200c_3^2\nu_3^2r^8L^2N^2/p\le200c_3^2\nu_3^2c^2m^3Lr^4/p\le0.32\,c_3^2\nu_3^2c^2\le198.33\,\nu_3^2c^2$.

\emph{$Y_{23}$.} $Y_{23}=\theta^TG_3\theta$ with $G_3=\sum_{b,x}q_b(x)a^{(3)}_x(\theta')H_x$, and
\[
\|G_3\|_\F\le\sum_b\sqrt{\varpi_0}\,\mathsf a_b\epsilon_b\le\sqrt{\varpi_0}\,c_3\nu_3r^3L^{3/2}N,\qquad\varsigma\sqrt p\,\|G_3\|_\F\le\sqrt{\varpi_0}\,c_3\nu_3\,c\,\frac{m^{3/2}Lr^3}{\sqrt p}\le g_3c,
\]
using $m^{3/2}Lr^3\le m(mr^2)^{3/2}\le0.008\,m$. Lemma~\ref{lem:sphere2}(ii) for $20\,G_3$ gives $\ln\E e^{20Y_{23}}\le20g_3c+1600g_3^2c^2/p$; its condition $20g_3c\le\sqrt p/4$ holds because $p\ge6$ and $g_3c\le0.009$ in the clean case, $g_3c\le0.004$ in the other.

\emph{$Y_{33}$.} For fixed $\theta'$, $Y_{33}=\sum_b\tau\big(\hat W_b\,\Delta^{[\ge3],(b)}_\theta\big)$ with $\hat W_b=\sum_xa^{(3)}_x(\theta')M_x$, and $\|\hat W_b\|_2\le\epsilon_b$: for Hermitian $Z$, $\tau(\hat W_bZ)=\sum_xq_b(x)a^{(3)}_x(\theta')\Tr(\sigma_xZ)\le\epsilon_b\|Z\|_2$ by Lemma~\ref{lem:averaging}. The degree-$j$ part $\theta\mapsto\sum_b\tau(\hat W_b\Delta^{[j],(b)}_\theta)$ is a real homogeneous polynomial, bounded on the sphere by $\sum_b\epsilon_b\|\Delta^{[j],(b)}_\theta\|_2$. By Lemma~\ref{lem:sphere2}(iii), summed over $j\ge3$ with Lemma~\ref{lem:block-budgets}(iii) and~\eqref{eq:block-sums}, $\theta\mapsto Y_{33}$ is Lipschitz on the sphere with constant
\[
\mathsf L=\frac1r\sum_b\epsilon_b\,c_3'\nu_3\mathsf a_b^{3/2}r^3\le c_3c_3'\nu_3^2\,r^5L^2N,\qquad\frac{\mathsf L^2r^2}{p-1}\le(c_3c_3')^2\nu_3^4\,c^2\,\frac{m^3L^3r^8}{p-1}\le14.91\,\nu_3^4c^2 .
\]
By Lemma~\ref{lem:sphere2}(iv), $\E_\theta e^{10Y_{33}}\le\exp\big(10\,\E_\theta Y_{33}+50\,\mathsf L^2r^2/(p-1)\big)$. The function $\theta'\mapsto\E_\theta Y_{33}=\sum_b\tau(V_b\Delta^{[\ge3],(b)}_{\theta'})$, with $V_b=\sum_x\E_\theta a^{(3)}_x(\theta)\,M_x$ and $\|V_b\|_2\le\epsilon_b$, has the same form, hence the same Lipschitz constant. A second application gives $\ln\E e^{10Y_{33}}\le10\mu_C+1491\,\nu_3^4c^2$, where $\mu_C=\E\,Y_{33}$.

\emph{The mean $\mu_C$.} By independence of $\theta,\theta'$ and Lemma~\ref{lem:averaging}, $\mu_C=\sum_{b,x}q_b(x)\Tr(\sigma_x\bar R^{(b)})^2\le\sum_b\|\bar R^{(b)}\|_2^2$ with $\bar R^{(b)}=\E_\theta\Delta^{[\ge3],(b)}_\theta=\E_J\bar R_{|J|}$, the operator of Lemma~\ref{lem:avg-remainder-block} on the surviving copies. By Jensen's inequality and that lemma, with $\E|J|\le e_1\mathsf a_b$ and $\E|J|^2\le e_2\mathsf a_b^2$, where $(e_1,e_2)=(1,1)$ for clean blocks and $(2,6)$ in general,
\begin{align*}
\mu_C&\le\sum_b\Big[e_1\mathsf a_b\Big(\frac{74.6\,r^4}m+8.2\,r^2e^{-2m}\Big)+2.01\,e_2\frac{\mathsf a_b^2r^4}p\Big]\\
&\le c\Big[\frac{2.984\,e_1}{\sqrt{mL}}+\frac{0.0536\,e_2}m+\frac{8.2\,e_1m^{3/2}e^{-2m}}{\sqrt L}\Big]\le M_C\,c .
\end{align*}
The bracket is largest at $m=2$, $L=1$, where it is at most $2.57$ for clean blocks and $5.24$ in general.

\emph{Collecting.} Multiply the five bounds, each to the power $\frac15$: the linear terms are $0.08\varpi_0c$, $4g_3c$ and $2\mu_C$; the terms in $c^2$ are $1.6\varpi_0$, $39.67\nu_3^2$ and $298.2\nu_3^4$; the terms in $c^2/p$ are $0.128\varpi_0^2$ and $320g_3^2$.
\end{proof}

\begin{proof}[Proof of Theorems~\ref{thm:blocks-local} and~\ref{thm:blocks-noise}]
For clean blocks $L=k$, and at $c=0.036$ Proposition~\ref{prop:block-exponents} gives, with $g_3<0.2440$ and $p\ge6$,
\[
\ln\big(1+\chi^2(\bar P\|P_0)\big)\le\tfrac12\big[\tfrac{16}9c^2+6.296\,c+340.3\,c^2+19.4\,c^2/6\big]<0.3372 ,
\]
so $\chi^2<0.4011$ and $\TV\le\frac12\sqrt{\chi^2}<0.317<\frac13$. With reset noise, at $c=0.003$, $g_3<1.080$ and
\[
\ln\big(1+\chi^2(\bar P\|P_0)\big)\le\tfrac12\big[\tfrac{64}9c^2+15.08\,c+64998\,c^2+373.8\,c^2/6\big]<0.3155 ,
\]
so $\chi^2<0.371$ and $\TV<0.305<\frac13$. In both cases a protocol with $N\le c\,m^{3/2}/(\sqrt L\,r^2)$ copies cannot solve Problem~\ref{prob:test}. The bounds hold conditionally on every seed. The term $m/(2r^2)$ of Theorem~\ref{thm:blocks-local} is Theorem~\ref{thm:coll-lower}, which applies since $r\le0.2/\sqrt m\le0.45/\sqrt m$.
\end{proof}

The proof gives slightly more: the largest constants it allows are $c=0.0379$ for clean blocks and $c=0.0032$ with reset noise. We checked the inputs numerically on explicit operators for $m\le4$ and $t\le3$: the quadratic budget $\frac32t+\binom t2$ of Lemma~\ref{lem:block-budgets}(ii) is attained, the ratio $\|\Delta^{[j]}_\theta\|_2/(\gamma_0\sqrt v)^j$ is at most $0.43$, and Lemma~\ref{lem:refined-overlap} was never violated on random pairs. The constants are sufficient, not sharp.

\section{Proofs of the entropy results}\label{app:entropy}

\begin{proof}[Proof of Lemma~\ref{lem:entropy-gap}]
$S(\rho_\theta)=\sum_jh(\lambda_j)$ with $h(\lambda)=\ln(2\cosh\lambda)-\lambda\tanh\lambda$, the entropy of one mode in state $e^{\lambda Z}/(2\cosh\lambda)$. Then $h(0)=\ln2$ and $h'(\lambda)=-\lambda\operatorname{sech}^2\lambda$. Since $1-u^2\le\operatorname{sech}^2u\le1$, $\lambda^2/2-\lambda^4/4\le\ln2-h(\lambda)\le\lambda^2/2$. Sum over $j$ and use $\sum_j\lambda_j^4\le R^4$. For $r\le\frac12$ the deficit on the sphere is at least $r^2/2-r^2/16=7r^2/16$. The test accepts $I/d$ when the estimate exceeds $m\ln2-7r^2/32$; it errs only if the estimate is off by at least $7r^2/32>r^2/5$.
\end{proof}

\begin{proof}[Proof of Corollary~\ref{cor:entropy}]
In each case take $r=\sqrt{5\eps}$ in Lemma~\ref{lem:entropy-gap}; then $r^2/5=\eps$, and an estimator that works on every Gaussian state works on $I/d$ and the sphere. (i) $\eps\le1/(20\sqrt km^{3/2})$ gives $r\le r_\star\le\frac12$; apply Theorem~\ref{thm:blocks-small}: $N>m^{3/2}/(5r^2\sqrt k)=m^{3/2}/(25\eps\sqrt k)$. (ii) $\eps\le\frac1{20}$ gives $r\le\frac12$, and $\eps\le\sqrt m/1152000$ gives $r^2\le\sqrt m/230400$, that is $r\le m^{1/4}/480$; apply Theorem~\ref{thm:single-lower} and $p/\sqrt m\ge m^{3/2}$. (iii) $\eps\le\sqrt m/1445$ gives $r\le m^{1/4}/17$; apply Proposition~\ref{prop:gaussian-outcomes}. (iv) $\eps\le0.0598/\sqrt p$ gives $r^2\le0.299/\sqrt p$, so $r\le0.547p^{-1/4}$ and $r<\frac12$; apply Theorem~\ref{thm:coll-lower}: $n>\sqrt p/(2r^2)=\sqrt p/(10\eps)$. (v) $\eps\le1/(125m)$ gives $r^2\le0.04/m$; apply Theorem~\ref{thm:blocks-local}: $N>0.036\,m^{3/2}/(\sqrt k\,r^2)=0.0072\,m^{3/2}/(\eps\sqrt k)$. (vi) As in (v), $r\le0.2/\sqrt m$. Every $\rho_\theta$ with $r\le\|\theta\|_2\le2r\le\frac12$ has deficit at least $7r^2/16$, since the lower bound $R^2/2-R^4/4$ of Lemma~\ref{lem:entropy-gap} increases on $[0,1]$; so an estimator with error at most $\eps=r^2/5$ that accepts when its estimate exceeds $m\ln2-7r^2/32$ solves the band problem, because $\frac7{16}-\frac15>\frac7{32}>\frac15$. Theorem~\ref{thm:adaptive} gives $N>m^{3/2}/(20r^2)=m^{3/2}/(100\eps)$.
\end{proof}

\begin{proof}[Proof of Theorem~\ref{thm:entropy-local}]
Let $\|\theta\|_2\le R=2r$, $\Delta=m\ln2-S(\rho_\theta)$ and $Q=\|\Gamma_\theta\|_\F^2/4=s/2$. Per mode, $\Delta_j=\lambda_j\tanh\lambda_j-\ln\cosh\lambda_j$ and $Q_j=\frac12\tanh^2\lambda_j$; their difference vanishes at $0$ and has derivative $(\lambda-\tanh\lambda)\operatorname{sech}^2\lambda\in[0,\lambda^3/3]$. So
\[
0\le\Delta-Q\le\frac1{12}\sum_j\lambda_j^4\le\frac{R^4}{12}=\frac43r^4<\frac\eps2,
\]
the last because $r^2\le0.04<3/40$. It therefore suffices to estimate $Q$ to within $\eps/2$ with probability $2/3$, for which, by Chebyshev's inequality, an unbiased estimator of variance at most $\eps^2/12=r^4/300$ suffices; report $m\ln2$ minus the estimate. In both procedures $s\le\|\theta\|_2^2\le4r^2$, and the variance bounds of Lemma~\ref{lem:variance} and~\eqref{eq:frame} hold for every Gaussian state, including the null.

(i) Report $T/2$ with $q=p$, on $2t$ copies. Its mean is $Q$ and its variance at most $2s/t+4p/t^2\le8r^2/t+4p/t^2$. With $t=\lceil4800\sqrt p/r^2\rceil$ each term is at most $r^4/600$. The copy count is $2t\le9600\sqrt p/r^2+2=1920\sqrt p/\eps+2\le2716\,m/\eps+2$.

(ii) In each of $B$ independent batches draw a Haar frame, measure the $m$ commuting quadratics of the frame on $2t$ fresh copies, and report $(2m-1)T/2$; average over the batches. By~\eqref{eq:frame} the mean is $(2m-1)\eta/2=Q$. By the law of total variance, Lemma~\ref{lem:variance} with $q=m$ and $\Var H\le\E H^2-\eta^2\le8\eta^2$, one batch has variance at most
\[
\frac{(2m-1)^2}4\Big(\frac{8\eta}t+\frac{16m}{t^2}+8\eta^2\Big)=\frac{2(2m-1)s}t+\frac{4(2m-1)^2m}{t^2}+2s^2\le\frac{16mr^2}t+\frac{16m^3}{t^2}+32r^4 .
\]
With $t=\lceil m^{3/2}/r^2\rceil$ this is at most $64r^4$, and with $B=19200$ the average has variance at most $r^4/300$. The copy count is $2tB\le38400(m^{3/2}/r^2+1)=7680\,m^{3/2}/\eps+38400$.

(iii) and (iv). The ball contains $\theta=0$ and the sphere $\|\theta\|_2=r$, whose deficits differ by at least $7r^2/16>2\eps$ by Lemma~\ref{lem:entropy-gap} (as $r\le\frac12$). So a procedure as in the theorem solves Problem~\ref{prob:test} at radius $r$, with $r^2=5\eps$. For (iii), Theorem~\ref{thm:coll-lower} applies since $r\le0.2/\sqrt m\le0.45/\sqrt m$, giving $n>\sqrt p/(2r^2)=\sqrt p/(10\eps)$. For (iv), $m\ge440$ gives $m^{3/4}\ge96$, so $r\le0.2/\sqrt m\le m^{1/4}/480$, and Theorem~\ref{thm:single-lower} gives $N>m^{3/2}/(5r^2)=m^{3/2}/(25\eps)$. For (v), the ball also contains the band $r\le\|\theta\|_2\le2r$, whose deficits are at least $7r^2/16$; the threshold $m\ln2-7r^2/32$ separates them from $\theta=0$ at error $\eps=r^2/5$, and Theorem~\ref{thm:adaptive} gives $N>m^{3/2}/(20r^2)=m^{3/2}/(100\eps)$.
\end{proof}

\section{A candidate block measurement and its circuits}\label{app:group}

For blocks of $1<k<m$ copies we have no test that attains the lower bound of Theorem~\ref{thm:blocks-local}; this is Conjecture~\ref{conj:blocks}. This appendix records what we can prove about the natural candidate measurement: a random Gaussian frame, as in Theorem~\ref{thm:single-upper}, followed on each group of $t$ modes by the covariant highest-weight measurement of the $t$ copies, which attains the exact block Fisher budget~\cite[Theorem~3.6]{Rubin2026b}. We define it as an explicit POVM, compute the moments of its score, give an exact circuit for the frame and an exact implementation of the group measurement whose cost is exponential in $t^2$, and show that Gaussian rotations followed by occupation readout cannot replace it. Nothing here proves that a test built on this measurement attains the rate $O(m^{3/2}/(\sqrt k\,r^2))$, and a circuit of size polynomial in $k$ is an open problem. The notation of this appendix is local.

\subsection{The measurement as a POVM}\label{app:group-povm}

\paragraph{Setting.} One block consists of $t$ copies of the $m$-mode system. A frame $O_{\rm f}\in O(2m)$ is drawn from Haar measure before any sampling, and the Gaussian unitary $U(O_{\rm f})^\dagger$ is applied to every copy. Here, for an orthogonal matrix $h$, $U(h)$ denotes a unitary with $U(h)c_aU(h)^\dagger=\sum_bh_{ba}c_b$. It is unique up to a phase; for $\det h=-1$ it is parity-odd.

The rotated modes are cut into $\lfloor m/t\rfloor$ groups of $t$ consecutive modes, and the remaining modes are not measured. A group has $2t$ Majoranas per copy. On the $t$ copies of the group, that is on $\mathcal H_{\rm g}=(\mathbb C^{2^t})^{\otimes t}$ ($t^2$ qubits), put
\[
  G_{ab}=\sum_{c=1}^tB_{ab}^{(c)}\quad(1\le a<b\le 2t),\qquad G(M)=\sum_{a<b}M_{ab}G_{ab}\ \ (M\in\mathfrak{so}(2t)),\qquad p_t=t(2t-1).
\]
Then $U(h)^{\otimes t}G(M)U(h)^{\otimes t\dagger}=G(hMh^{T})$.

\paragraph{Weights.} Take the Cartan generators $H_i=\tfrac12G_{2i-1,2i}$ ($i\le t$) and the positive roots $e_i\pm e_j$ ($i<j$). Under the diagonal action of $\mathfrak{so}(2t)$, equivalently of $\mathrm{Spin}(2t)$,
\[
  \mathcal H_{\rm g}=\bigoplus_\omega V_\omega\otimes M_\omega,
\]
where $\omega$ runs over dominant weights with $\omega_i\in\tfrac t2+\mathbb Z$ and $\omega_1\le t/2$. Write $d_\omega=\dim V_\omega$ (Weyl's formula) and $m_\omega=\dim M_\omega$. Let $Q_\omega$ be the projector onto the highest-weight vectors of weight $\omega$: the common kernel of the positive root operators, intersected with the $\omega$-eigenspace of $(H_1,\dots,H_t)$. Then $Q_\omega=\ket\omega\!\bra\omega\otimes I_{M_\omega}$. Finally, let $\Omega_\omega\in\mathfrak{so}(2t)$ have upper-triangular entries $(\Omega_\omega)_{2i-1,2i}=\omega_i$ and zeros elsewhere.

\begin{definition}[Group highest-weight POVM]\label{def:hwpovm}
Let $\mu$ be Haar probability measure on $O(2t)$. The POVM on $\mathcal H_{\rm g}$ with outcomes $(\omega,h)$, $h\in O(2t)$, has the effects
\[
  \mathcal E(\omega,dh)=d_\omega\,U(h)^{\otimes t}Q_\omega U(h)^{\otimes t\,\dagger}\,\mu(dh).
\]
Its score is the vector of generator expectations in the coherent state:
\[
  V(\omega,h)\in\R^{p_t},\qquad V_{ab}=\frac{\Tr\bigl(G_{ab}\,U(h)^{\otimes t}Q_\omega U(h)^{\otimes t\dagger}\bigr)}{\Tr\,Q_\omega}.
\]
\end{definition}

For $m=t$ and a single group this is the measurement that attains the supremum in~\cite[Theorem~3.6]{Rubin2026b}.

\begin{lemma}[Resolution of the identity; score]\label{lem:hw-resolution}
\leavevmode
\begin{romanlist}
\item $\sum_\omega\int\mathcal E(\omega,dh)=I$ on $\mathcal H_{\rm g}$.
\item $\bra\omega G_{ab}\ket\omega=2(\Omega_\omega)_{ab}$: the Cartan entries are $2\omega_i$ and the root entries vanish. Hence $V(\omega,h)=2h\Omega_\omega h^{T}$, in upper-triangular coordinates.
\item For different groups of the same $t$ copies, the effects act on disjoint sets of modes and are even on every copy. So they commute, the block measurement is the product of the group POVMs, and under the null hypothesis the group outcomes are independent.
\end{romanlist}
\end{lemma}

\begin{proof}
(i) Split $\mu=\tfrac12\mu_{SO}+\tfrac12\mu_{SO}\cdot h_-$, where $h_-$ is a fixed reflection. The space $V_\omega$ is irreducible under $\mathrm{Spin}(2t)$, so Schur's lemma gives
\[
  \int_{SO(2t)}U(h)\bigl(\ket\omega\!\bra\omega\otimes I\bigr)U(h)^\dagger\,d\mu_{SO}
  =\frac{I_{V_\omega}}{d_\omega}\otimes I_{M_\omega},
\]
writing $U(h)$ for $U(h)^{\otimes t}$. Hence $d_\omega\int_{SO}U Q_\omega U^\dagger=P_\omega$, the isotypic projector, and $\sum_\omega P_\omega=I$. The reflected half gives $U(h_-)\bigl(\sum_\omega P_\omega\bigr)U(h_-)^\dagger=I$ as well.

(ii) $\bra\omega H_i\ket\omega=\omega_i$, and $G_{2i-1,2i}=2H_i$. Every other $G_{ab}$ is a combination of root operators, which change the weight, so its expectation in a weight vector is $0$. Then
\[
  \Tr(G(M)\,UQ_\omega U^\dagger)/\Tr\,Q_\omega=\bra\omega G(h^{T}Mh)\ket\omega
  =\langle2\Omega_\omega,h^{T}Mh\rangle_{\rm u}=\langle 2h\Omega_\omega h^{T},M\rangle_{\rm u},
\]
with $\langle A,B\rangle_{\rm u}=\sum_{a<b}A_{ab}B_{ab}$.

(iii) Each effect lies in the algebra generated by the $G_{ab}$ and by $U(h)^{\otimes t}$. On every copy this is the algebra of even operators of that copy's group modes. Even operators on disjoint sets of modes commute, and under the null the state is a product over modes.
\end{proof}

\begin{lemma}[Score moments]\label{lem:hw-moments}
Let $X_t=\E_0|\omega|^2=\sum_\omega d_\omega m_\omega|\omega|^2/2^{t^2}$ be the mean squared weight under the null law, and let $\rho_\epsilon=2^{-t^2}\bigl(I+\epsilon\,G(M)\bigr)$ with $M\in\mathfrak{so}(2t)$ and $\epsilon$ small. Then, with $a_t:=4X_t/p_t$,
\[
  \E_0V=0,\qquad \E_0VV^{T}=a_t\,I_{p_t},\qquad \E_{\rho_\epsilon}V=\epsilon\,a_t\,M .
\]
In particular the linear score $\langle V,M\rangle_{\rm u}$ of a unit direction $M$ has squared response over null variance equal to $a_t$, and $a_tp_t=4X_t$ is the maximal Fisher trace of a measurement on the group~\cite[Theorem~3.6]{Rubin2026b}.
\end{lemma}

\begin{proof}
$O(2t)$ acts irreducibly on $\mathfrak{so}(2t)\cong\Lambda^2\R^{2t}$: for $t=1$ the space is one-dimensional; for $t=2$ the reflections exchange the self-dual and anti-self-dual summands; for $t\ge3$ it is the adjoint representation of a simple Lie algebra. Schur's lemma therefore gives $\int(hAh^{T})(hAh^{T})^{T}d\mu=(|A|_{\rm u}^2/p_t)\,I$, as an identity between quadratic forms on $\R^{p_t}$ in upper-triangular coordinates, and $\int hAh^{T}d\mu=0$. With $A=2\Omega_\omega$, so that $|A|_{\rm u}^2=4|\omega|^2$, and the null law $\Pr(\omega)=d_\omega m_\omega/2^{t^2}$, this gives the first two identities. For the third, $\Tr\bigl(G(M)\mathcal E(\omega,dh)\bigr)=d_\omega m_\omega\langle2h\Omega_\omega h^{T},M\rangle_{\rm u}\,\mu(dh)$, and the same integral applies.
\end{proof}

\paragraph{Numerical values.} The decomposition was computed directly for $t\le3$: it matches Weyl's dimension formula and gives $\sum_\omega d_\omega m_\omega=2^{t^2}$. For $t\le10$ it was also computed with the tensor-product rule for the spinor $S$, $V_\omega\otimes S=\bigoplus V_{\omega+\nu}$ over the weights $\nu$ of $S$ with $\omega+\nu$ dominant, which agrees with the direct computation at $t=2,3$. The resulting values are
\[
\begin{array}{c|cccccccccc}
t&1&2&3&4&5&6&7&8&9&10\\\hline
a_t&1&0.833&0.983&1.175&1.380&1.592&1.807&2.025&2.245&2.465\\
t/(2t-1)&1&0.667&0.600&0.571&0.556&0.545&0.538&0.533&0.529&0.526
\end{array}
\]
The value $a_2=5/6$ agrees with~\cite[Corollary~3.7]{Rubin2026b} at $m=2$. The second row is the corresponding quantity for occupation readout (Proposition~\ref{prop:weight-fisher}). Numerically $a_t\ge0.1126\,(2t-1)$ for $t\le10$; we have no proof that $a_t$ grows linearly for all $t$.

\subsection{The frame as a circuit}\label{app:group-frame}

\begin{lemma}[Frame rotation]\label{lem:frame}
Let $O\in O(2m)$. There are rotations $g_1,\dots,g_p$, $p=m(2m-1)$, each acting in a plane $(i-1,i)$ of consecutive Majorana indices, and a diagonal sign matrix $D$, such that $g_p\cdots g_1O=D$. The rotations can be arranged in $4m-3$ layers, each consisting of rotations in disjoint planes. Consequently,
\[
  U(O)\propto U(g_1)^\dagger\cdots U(g_p)^\dagger\,U(D).
\]
In the Jordan--Wigner encoding, a rotation $g$ by an angle $\phi$ in a plane $(2l-1,2l)$ has $U(g)=\exp(\mp i\phi Z_l/2)$, and one in a plane $(2l,2l+1)$ has $U(g)=\exp(\mp i\phi X_lX_{l+1}/2)$, which costs two CNOTs, one $z$-rotation and four Hadamards. $U(D)$ is a Pauli string, since a reflection $c_a\mapsto-c_a$ is implemented by $c_aP$ with $P$ the parity. So the frame costs at most $2m(2m-1)$ CNOTs and $m(2m-1)$ $z$-rotations per copy, in depth at most $5(4m-3)+1$, and all copies are rotated in parallel.
\end{lemma}

\begin{proof}
Write $\mathsf n=2m$ and use $0$-based indices. \emph{Elimination order.} Annihilate the entry $(i,j)$, $i>j$, with a rotation of rows $(i-1,i)$ at step $s(i,j)=\mathsf n-i+2j$. Within column $j$, the entries $i=\mathsf n-1,\dots,j+1$ are treated at consecutive steps.

\emph{Earlier zeros are preserved.} Take a rotation at $(i,j)$ and a column $j'<j$. The entries $(i-1,j')$ and $(i,j')$ were annihilated at steps
\[
  s(i-1,j')=s(i,j)+1-2(j-j')<s(i,j),\qquad s(i,j')<s(i,j),
\]
so the rotation mixes two zeros. Now take a later rotation at $(i',j'')$ with $j''>j$. The entries $(i'-1,j)$ and $(i',j)$ were already zero, because $s(i'-1,j)\le s(i',j'')-1$. So that rotation does not disturb column $j$ either.

\emph{Disjointness and depth.} Two rotations at the same step with $j\ne j'$ have $|i-i'|=2|j-j'|\ge2$, so their row pairs are disjoint. The steps run from $1$ to $s(\mathsf n-1,\mathsf n-2)=2\mathsf n-3$.

\emph{Result.} The product $g_p\cdots g_1O$ is orthogonal and upper triangular, hence a diagonal $\pm1$ matrix.

\emph{Gates.} The Jordan--Wigner identities $ic_{2l-1}c_{2l}=\pm Z_l$ and $ic_{2l}c_{2l+1}=\pm X_lX_{l+1}$, together with $e^{\phi c_ac_b/2}c_ae^{-\phi c_ac_b/2}=\cos\phi\,c_a-\sin\phi\,c_b$, give the gate forms.
\end{proof}
All statements of Lemma~\ref{lem:frame} were checked numerically for $2m\le20$: the schedule, the Jordan--Wigner forms, the rotation action and the reflection.

The frame must be a Haar rotation of all $2m$ Majoranas, as in Theorem~\ref{thm:single-upper}; rotations inside the groups implement a different measurement. A generic element of $SO(2m)$ has $m(2m-1)$ continuous parameters, so a circuit with $O(1)$ parameters per gate needs $\Omega(m^2)$ parametrised gates, and on $m$ qubits this means depth $\Omega(m)$. Lemma~\ref{lem:frame} is thus optimal up to constants.

\subsection{An exact implementation of the group POVM}\label{app:group-exact}

\begin{proposition}[Finite reduction]\label{prop:finite}
For each $\omega$ there are $n_\omega\le d_\omega^2$ elements $g_{\omega,i}\in SO(2t)$ and weights $\pi_{\omega,i}>0$ with $\sum_i\pi_{\omega,i}=1$ and
\[
  \sum_i\pi_{\omega,i}\,U(g_{\omega,i})\ket\omega\!\bra\omega U(g_{\omega,i})^\dagger=I_{V_\omega}/d_\omega .
\]
Then $\mathcal F_{\omega,i}=d_\omega\pi_{\omega,i}U(g_{\omega,i})^{\otimes t}Q_\omega U(g_{\omega,i})^{\otimes t\dagger}$ is a finite POVM. Consider the following procedure: draw $h_0\sim\mu$; apply $U(h_0)^{\otimes t\dagger}$; measure $\{\mathcal F_{\omega,i}\}$; report $(\omega,\,h_0g_{\omega,i})$. Its outcome law is exactly that of Definition~\ref{def:hwpovm}, for every input state.
\end{proposition}

\begin{proof}
\emph{The finite frame.} The orbit $\{U(g)\ket\omega\!\bra\omega U(g)^\dagger\}$ is compact. By Schur's lemma its Haar average $I/d_\omega$ lies in its convex hull, which is closed. These are Hermitian operators of trace one, an affine space of real dimension $d_\omega^2-1$, so Carath\'eodory's theorem gives at most $d_\omega^2$ points.

\emph{The POVM.} Tensoring with $I_{M_\omega}$ gives $\sum_i\mathcal F_{\omega,i}=P_\omega$, and $\sum_\omega P_\omega=I$.

\emph{The outcome law.} Write $U(\cdot)$ for $U(\cdot)^{\otimes t}$. Given $h_0$, outcome $(\omega,i)$ occurs with probability
\[
d_\omega\pi_{\omega,i}\,\Tr\bigl(\rho\,U(h_0g_{\omega,i})Q_\omega U(h_0g_{\omega,i})^\dagger\bigr).
\]
For fixed $i$, $h=h_0g_{\omega,i}$ is Haar-distributed, by right invariance. Summing over $i$, the density of $(\omega,h)$ is $d_\omega\,\Tr\bigl(\rho\,U(h)Q_\omega U(h)^\dagger\bigr)$.
\end{proof}

\begin{theorem}[Exact block circuit; cost]\label{thm:block-cost}
The block measurement, that is the frame followed by the group POVMs, can be implemented exactly as follows:
\begin{itemize}
\item the frame of Lemma~\ref{lem:frame} on each of the $t$ copies: $tm(2m-1)$ plane rotations, in depth $O(m)$;
\item for each of the $\lfloor m/t\rfloor$ groups, $t^2(2t-1)$ further plane rotations for $U(h_0)^\dagger$, and a Naimark dilation of $\{\mathcal F_{\omega,i}\}$. This is a unitary on at most $3t^2$ qubits, because $\sum_\omega n_\omega\le\sum_\omega d_\omega^2\le4^{t^2}$. A generic unitary on $n$ qubits needs $O(n^24^n)$ CNOT and single-qubit gates~\cite[\S4.5]{NielsenChuang}, so each group costs $2^{O(t^2)}$ gates.
\end{itemize}
The total for one block is $O(tm^2)+\lfloor m/t\rfloor\,2^{O(t^2)}$ gates. This is polynomial in $m$ for $t=O(1)$, and more generally for $t=O(\sqrt{\log m})$, but it is not polynomial in $t$.
\end{theorem}

\begin{proof}
Lemma~\ref{lem:frame} applied to $O_{\rm f}$ on $m$ modes and to $h_0$ on the $t$ modes of a group, Proposition~\ref{prop:finite}, and the count of outcomes.
\end{proof}

Exact frames were computed numerically for every highest weight at $t=2$ and at $t=3$. They use $n_\omega\le d_\omega^2$ coherent states, and the residual of the frame identity is at most $3\times10^{-11}$.

\subsection{Why Gaussian rotations and occupation readout do not suffice}\label{app:group-negative}

Consider a simpler candidate: apply a transversal Gaussian rotation $U(h)^{\otimes t}$, with $h$ drawn from any law, and then read the Cartan weights $\nu=(\nu_i)$, which are occupation numbers summed over the copies. One may also first measure the isotypic label $\omega$; the projectors $P_\omega$ commute with the $H_i$.

\begin{proposition}[Fisher bound for weight readout]\label{prop:weight-fisher}
\leavevmode
\begin{romanlist}
\item Without $\omega$, the measurement is a product of single-copy measurements, so the lower bound of Theorem~\ref{thm:single-lower} applies to any protocol built from it, in the range of that theorem.
\item With or without $\omega$, and for $t\ge2$, the classical Fisher information of the outcome at the null, in a unit direction $M$ ($|M|_{\rm u}=1$), is
  \[
    \mathcal I(M)=t\,\E_h\bigl|\mathrm{Cart}(h^{T}Mh)\bigr|^2,
  \]
  where $\mathrm{Cart}$ denotes the Cartan projection. Its trace over an orthonormal basis of $\mathfrak{so}(2t)$ is exactly $t^2$, for any law of $h$; for Haar $h$, $\mathcal I(M)=t/(2t-1)$ in every direction.
\item Any scalar statistic computed from a weight readout has squared response over null variance at most $\mathcal I(M)$ in direction $M$, hence at most $t/(2t-1)<1$ on average over directions, against $a_t$ for the highest-weight POVM (Lemma~\ref{lem:hw-moments}).
\end{romanlist}
\end{proposition}

\begin{proof}
(i) The rotation $U(h)^{\otimes t}$ followed by occupation readout acts on each copy separately.

(ii) $\mathfrak{so}(2t)$ is semisimple for $t\ge2$, so each $G_{ab}$ is traceless on every invariant subspace. Hence the law of $\omega$ has zero first derivative at the null. Given $(\omega,h)$, the root components of $h^{T}Mh$ have zero trace against the weight projectors. The score function is therefore $2\langle y_h,\nu\rangle$ with $y_h=\mathrm{Cart}(h^{T}Mh)$. At the null the $\nu_i$ are sums of $t$ independent $\pm\tfrac12$, so $\E_0\nu\nu^{T}=\tfrac t4I$, and $\mathcal I(M)=t\,\E_h|y_h|^2$. Summing over an orthonormal basis of $\mathfrak{so}(2t)$ gives $t\cdot\dim(\text{Cartan})=t^2$. For Haar $h$, isotropy gives $t\cdot t/p_t=t/(2t-1)$.

(iii) For a scalar statistic $f$ with first-order response $\beta_f$ in direction $M$, $\beta_f=\mathrm{Cov}_0(f,\text{score})\le\sqrt{\Var_0f\cdot\mathcal I(M)}$.
\end{proof}

Monte Carlo and the direct decomposition confirm $\mathcal I=t/(2t-1)$ for $t=2,3$, against $a_t=5/6$ and $0.983$. The ratio of $a_t$ to $t/(2t-1)$ grows with $t$ in the table above, and this growth is what a block test would have to use.

\paragraph{Open problems.}
\begin{enumerate}\setlength{\itemsep}{2pt}
\item \emph{A circuit of size polynomial in $t$ for the highest-weight POVM.} The exact implementation above costs $2^{O(t^2)}$ per group. A polynomial circuit would follow from an efficient transform to a basis adapted to the $(\mathrm{Spin}(2t),O(t))$ Howe duality on the $t^2$ modes of a group, together with a polynomial realisation of the coherent-state POVM on each $V_\omega$. We know no published construction. The quantum Paldus transform~\cite{BurkatFitzpatrick2025} realises the different, $U(d)\times SU(2)$, fermionic duality; known Schur-transform circuits~\cite{BaconChuangHarrow2006} address the qudit case.
\item \emph{A measurement implementable with polynomially many gates whose score has squared response over variance of order $t$ in every direction.} By Proposition~\ref{prop:weight-fisher}, it must use more than transversal Gaussian rotations and weight readout.
\item \emph{A proof that $a_t$ grows linearly in $t$}, and with it an analysis of the test built on this measurement (Conjecture~\ref{conj:blocks}).
\end{enumerate}

\section{Number-preserving operations}\label{app:np}

\subsection{The two subspaces and the \texorpdfstring{$U(1)$}{U(1)} symmetry}

\begin{lemma}[Structure]\label{lem:np-structure}
\begin{romanlist}
\item $\R^p=V\oplus W$, orthogonal for $\|\cdot\|_2$, $\dim V=m^2$, $\dim W=m(m-1)$. For $\theta\in V$, $\Theta=\Phi(\hat h)$ for a unique Hermitian $\hat h$, and $\|\theta\|_2=\|\hat h\|_\F$; substituting $c_{2j-1}=a_j+a_j^\dagger$, $c_{2j}=-i(a_j-a_j^\dagger)$ in $K_\theta=\frac i2c^T\Theta c$ gives $K_\theta=\sum_{j,k}\hat h_{jk}(2a_j^\dagger a_k-\delta_{jk})$, so $[K_\theta,\hat N]=0$. For $\theta\in W$, $K_\theta$ is a sum of terms $a_ja_k$ and $a_k^\dagger a_j^\dagger$.
\item For $\theta\in V$, $\Gamma_\theta\in\Phi(\mathrm{Herm}_m)$: $\Gamma_\theta=\Phi(g)$ with $g$ Hermitian and $\|g\|_\F^2=s(\theta)$.
\item Let $\mathcal V=e^{i\pi\hat N/2}$. Then $\mathcal VK_\theta\mathcal V^\dagger=K_{\theta^*}$ with $\Theta^*=\hat J^T\Theta\hat J$, so $\mathcal V\rho_\theta\mathcal V^\dagger=\rho_\theta$ for $\theta\in V$ and $\mathcal V\rho_\theta\mathcal V^\dagger=\rho_{-\theta}$ for $\theta\in W$.
\item For $U\in U(m)$ let $O_U=\operatorname{Re}U\otimes I_2+\operatorname{Im}U\otimes(-J)\in SO(2m)$. Then $O_U$ commutes with $\hat J$, $O_U^T\Phi(g)O_U=\Phi(U^\dagger gU)$, and $\Phi(k)_{2i-1,2i}=k_{ii}$ for Hermitian $k$.
\end{romanlist}
\end{lemma}

\begin{proof}
(i) $\hat J^T=\hat J^{-1}=-\hat J$, so $\Theta\mapsto\hat J^T\Theta\hat J$ preserves antisymmetry and the Frobenius inner product and squares to the identity; $V$ and $W$ are its $\pm1$ eigenspaces. A $2\times2$ block $X$ commutes with $J$ iff $X=\alpha I_2+\beta J$, and anticommutes iff $X=\alpha\sigma_z+\beta\sigma_x$. Antisymmetry of $\Theta$ forces the diagonal blocks of a commuting $\Theta$ to be multiples of $J$ and the off-diagonal blocks to satisfy $X_{kj}=-X_{jk}^T$; writing $X_{jk}=(\operatorname{Im}\hat h_{jk})I_2+(\operatorname{Re}\hat h_{jk})J$ gives $\Theta=\Phi(\hat h)$ with $\hat h$ Hermitian, $m^2$ real parameters. For $W$ the diagonal blocks vanish and each pair $j<k$ carries two parameters, $m(m-1)$ in all. Finally $\|\Phi(g)\|_\F^2=2\|\operatorname{Re}g\|_\F^2+2\|\operatorname{Im}g\|_\F^2=2\|g\|_\F^2$ and $\|\theta\|_2^2=\frac12\|\Theta\|_\F^2$.

(ii) $\Gamma_\theta=O(\bigoplus_j\tanh(\lambda_j)J)O^T=f(\Theta)$ for the odd function $f$ that acts on the eigenvalues $\pm i\lambda_j$ of $\Theta$ as $\pm i\lambda_j\mapsto\pm i\tanh\lambda_j$; $f(\Theta)$ is a polynomial in $\Theta$ (interpolation on the finite spectrum), and every polynomial in a matrix commuting with $\hat J$ commutes with $\hat J$. So $\Gamma_\theta$ is an antisymmetric matrix commuting with $\hat J$, and the argument of (i) gives $g$ with $\|g\|_\F^2=\frac12\|\Gamma\|_\F^2=s$.

(iii) $e^{i\phi\hat N}a_je^{-i\phi\hat N}=e^{-i\phi}a_j$. At $\phi=\pi/2$, $a_j\mapsto-ia_j$, so $c_{2j-1}=a_j+a_j^\dagger\mapsto-i(a_j-a_j^\dagger)=c_{2j}$ and $c_{2j}=-i(a_j-a_j^\dagger)\mapsto-(a_j+a_j^\dagger)=-c_{2j-1}$; that is, $c\mapsto\hat Jc$. Since $K_\theta=\frac i2c^T\Theta c$, $K_\theta\mapsto\frac i2c^T\hat J^T\Theta\hat Jc=K_{\theta^*}$. On $V$, $\hat J^T\Theta\hat J=\hat J^T\hat J\Theta=\Theta$; on $W$, $\hat J^T\Theta\hat J=-\hat J^T\hat J\Theta=-\Theta$. The Gibbs states follow.

(iv) $R(A):=\operatorname{Re}A\otimes I_2+\operatorname{Im}A\otimes(-J)$ is the real representation of $\mathbb C^{m\times m}$ ($-J$ represents $i$), so $R(AB)=R(A)R(B)$, $R(A^\dagger)=R(A)^T$, and $O_U=R(U)$ is orthogonal with determinant $|\det U|^2=1$. Since $\hat J=I_m\otimes J=R(-iI_m)$ represents a scalar, it commutes with every $R(A)$. One checks $\Phi(g)=R(g)\hat J$, hence $O_U^T\Phi(g)O_U=R(U^\dagger)R(g)\hat JR(U)=R(U^\dagger gU)\hat J=\Phi(U^\dagger gU)$. The $(2i-1,2i)$ entry of $\Phi(k)$ is $\operatorname{Re}k_{ii}\,J_{12}+\operatorname{Im}k_{ii}\cdot0=k_{ii}$.
\end{proof}

All four parts were checked numerically for $m=2,3$ on random instances (script \texttt{check\_np.py}): $\dim V=m^2$, $\dim W=m(m-1)$, $[K_\theta,\hat N]=0$ on $V$, $\mathcal VK_\theta\mathcal V^\dagger=\mp K_\theta$, $\Gamma_\theta=\Phi(\tanh\hat h)$, $s=\|g\|_\F^2$, and $X_i=(U^\dagger gU)_{ii}$ below.

\subsection{Proof of Proposition~\ref{prop:np-pairing}}

(i) If $M_x$ commutes with $\hat N$ it commutes with $\mathcal V$, so by Lemma~\ref{lem:np-structure}(iii) $\Tr(M_x\rho_{-\theta})=\Tr(M_x\mathcal V\rho_\theta\mathcal V^\dagger)=\Tr(M_x\rho_\theta)$, and likewise $\Tr(\sigma_xK_\theta)=\Tr(\sigma_x\mathcal VK_\theta\mathcal V^\dagger)=-\Tr(\sigma_xK_\theta)=0$. Number-preserving rotations $G_U=\exp\big(i\sum_{jk}L_{jk}a_j^\dagger a_k\big)$ with $L$ Hermitian and $e^{iL}=U$ and the occupation projectors commute with $\hat N$, and coarse-graining preserves the property.

(ii) With the notation of Appendix~\ref{app:chi2} for one copy ($t=1$), $\Delta_\theta=L_\theta+R_\theta$ with $L_\theta=K_\theta$ odd in $\theta$. By (i), $a_x(\theta)=\Tr(\sigma_x\Delta_\theta)=\frac12\Tr\big(\sigma_x(\Delta_\theta+\Delta_{-\theta})\big)=\Tr(\sigma_x\bar R_\theta)$ with $\bar R_\theta=\frac12(R_\theta+R_{-\theta})$. By Lemma~\ref{lem:averaging}, $\sum_xq(x)a_x(\theta)^2\le\tau(\bar R_\theta^2)$. Since $R_{-\theta}=\mathcal VR_\theta\mathcal V^\dagger$ has the same $\tau$-norm as $R_\theta$, the triangle inequality gives $\tau(\bar R_\theta^2)\le\tau(R_\theta^2)\le\frac{10}9r^4$ by Lemma~\ref{lem:remainder-norm} with $t=1$. The chi-square divergence of the outcome law from $q$ is $\sum_xq(x)a_x(\theta)^2$.

\emph{The copy count.} Fix the seed and one $\theta\in W$ with $\|\theta\|_2=r$. Copy $u$ is measured with a POVM, commuting with $\hat N$, that may depend on the outcomes $x_{<u}$; write $1+a^{(u)}_{x_u}(\theta;x_{<u})$ for its likelihood ratio, so that $\sum_{x_u}q^{(u)}(x_u)a^{(u)}_{x_u}=0$ and, by (ii), $\sum_{x_u}q^{(u)}(x_u)\big(a^{(u)}_{x_u}\big)^2\le\frac{10}9r^4$ for every history. Then
\[
1+\chi^2(P_\theta\|P_0)=\E_{P_0}\prod_{u=1}^N\big(1+a^{(u)}_{x_u}\big)^2\le\Big(1+\frac{10}9r^4\Big)^N,
\]
by summing out $x_N$, then $x_{N-1}$, and so on: given the history, $\sum_{x_u}q^{(u)}(x_u)\big(1+a^{(u)}_{x_u}\big)^2=1+\sum_{x_u}q^{(u)}(x_u)\big(a^{(u)}_{x_u}\big)^2\le1+\frac{10}9r^4$. With the seed, the total variation distance is the average over seeds of the conditional distances, each at most $\frac12\chi^2(P_\theta\|P_0)^{1/2}$. A protocol that solves the problem accepts $I/d$ and rejects $\rho_\theta$ with probability at least $2/3$ each, so $\TV\ge1/3$, hence $(1+10r^4/9)^N\ge13/9$ and $N\ge\ln(13/9)/\ln(1+10r^4/9)\ge\frac{9\ln(13/9)}{10r^4}>\frac{0.33}{r^4}$. The last claim follows since $0.33/r^4>Cm^{3/2}/r^2$ iff $r^2<0.33/(Cm^{3/2})$. \qed

\subsection{Proof of Theorem~\ref{thm:np-single-upper}}

\begin{lemma}[Haar moments on $U(m)$]\label{lem:np-weingarten}
Let $u$ be uniform on the unit sphere of $\mathbb C^m$ and $g$ Hermitian, $\mathsf p_k=\tr g^k$. Then
\begin{align*}
\E(u^\dagger gu)^2&=\frac{\mathsf p_1^2+\mathsf p_2}{m(m+1)},\\
\E(u^\dagger gu)^4&=\frac{\mathsf p_1^4+6\mathsf p_1^2\mathsf p_2+3\mathsf p_2^2+8\mathsf p_1\mathsf p_3+6\mathsf p_4}{m(m+1)(m+2)(m+3)}\le\frac{13\,(\mathsf p_1^2+\mathsf p_2)^2}{m(m+1)(m+2)(m+3)} .
\end{align*}
\end{lemma}
\begin{proof}
Write $u=z/|z|$ with $z$ a standard complex Gaussian vector; $u$ is independent of $|z|$ and $\E|z|^{2k}=m(m+1)\cdots(m+k-1)$. By Wick's theorem for complex Gaussians, $\E(z^\dagger gz)^k=\sum_{\sigma\in S_k}\prod_{\text{cycles }c\text{ of }\sigma}\mathsf p_{|c|}$, which gives the two identities (cycle types of $S_4$: $1,6,3,8,6$). For the bound, $|\mathsf p_3|\le\sum_j|g_j|^3\le \mathsf p_2^{3/2}$ and $\mathsf p_4\le \mathsf p_2^2$, and $8|\mathsf p_1|\mathsf p_2^{3/2}\le4\mathsf p_1^2\mathsf p_2+4\mathsf p_2^2$, so the numerator is at most $\mathsf p_1^4+10\mathsf p_1^2\mathsf p_2+13\mathsf p_2^2\le13(\mathsf p_1^2+\mathsf p_2)^2$.
\end{proof}
The two identities were checked in exact rational arithmetic for $m=2,3,4$ against the Dirichlet moments of $(|u_j|^2)_j$ (30 random rational spectra each), and the ratio bound against random search: the largest ratio $\E X^4/(\E X^2)^2$ found was $7.4$ at $m=40$, below $13m(m+1)/((m+2)(m+3))<13$.

\begin{proof}[Proof of Theorem~\ref{thm:np-single-upper}]
$G_U$ acts on the Majoranas by $O_U$ of Lemma~\ref{lem:np-structure}(iv), so the measured $F_i=G_U^\dagger Z_iG_U$ are the commuting quadratics $i(u_{2i-1}\cdot c)(u_{2i}\cdot c)$ of the orthonormal frame formed by the columns of $O_U$ (up to the sign convention for $G_U$, which only replaces $U$ by $U^\dagger$ and does not change the Haar law). Lemma~\ref{lem:variance} applies. Given $U$ the mean of $T$ is $H=\sum_iX_i^2$ with $X_i=u_{2i-1}^T\Gamma u_{2i}=(O_U^T\Gamma O_U)_{2i-1,2i}=(U^\dagger gU)_{ii}=v_i^\dagger gv_i$, by Lemma~\ref{lem:np-structure}(ii),(iv), where $v_i$, the $i$-th column of $U$, is uniform on the unit sphere of $\mathbb C^m$. By Lemma~\ref{lem:np-weingarten}, with $s=\|g\|_\F^2=\mathsf p_2$,
\[
\eta:=\E H=\frac{s+(\tr g)^2}{m+1}\ge\frac s{m+1},\qquad\E H^2\le m\sum_i\E X_i^4\le13\,m^2(\E X_1^2)^2=13\,\eta^2 .
\]
Put $a=b_\star r^2/(m+1)$, so $t=\lceil\sqrt m/a\rceil$. Under the alternative $\lambda_j\le\|\theta\|_2=r\le1$, so $s\ge b_\star r^2$ as in the proof of Theorem~\ref{thm:coll-upper}, and $\eta\ge a$. Under the null $\Gamma=0$, $H=0$, and the one-batch variance is at most $16m/t^2\le16a^2$. Under the alternative, by the law of total variance, Lemma~\ref{lem:variance} with $q=m$ and the bound on $\E H^2$, the one-batch variance is at most $8\eta/t+16m/t^2+13\eta^2\le8\eta a/\sqrt m+16a^2+13\eta^2\le37\eta^2$. By Chebyshev's inequality for the average of $512$ independent batches, the null rejects with probability at most $16a^2/(512\,a^2/4)=0.125$ and the alternative accepts with probability at most $\Pr(|\bar T-\eta|\ge\eta/2)\le37\eta^2/(512\,\eta^2/4)<0.29$. The copy count is $1024t\le1024\sqrt m(m+1)/(b_\star r^2)+1024$, with $1024/b_\star<1766$ and $m+1\le2m$. For $\|\theta\|_2\ge r$, $\theta\in V$, the argument of Remark~\ref{rem:composite} gives $s\ge b_\star r^2$, and nothing else changes.
\end{proof}

\noindent Monte Carlo ($4\times10^4$ Haar unitaries, $m=2,3,6,12$) reproduces $\E H=(s+(\tr g)^2)/(m+1)$ to within $0.5\%$, with $\E H^2/\eta^2\le1.72$.

\subsection{Proof of Theorem~\ref{thm:np-single-lower}}

Let $\pi_V$ be uniform on the sphere of radius $r$ in $V$. Since $(V,\|\cdot\|_2)$ is isometric to $\R^{m^2}$, Lemma~\ref{lem:sphere} holds for $\pi_V$ with $p$ replaced by $p_V:=m^2$. We rerun Proposition~\ref{prop:linear} with $\pi_V$; every other ingredient there is pointwise in $\theta$ or holds for every POVM:
\begin{itemize}
\item Ingster's identity~\eqref{eq:ingster} and the decomposition~\eqref{eq:XYZ} hold for every prior.
\item $Z\le\eps^2:=\frac{10}9r^4T_2$ by Lemma~\ref{lem:remainder-norm}, which is a bound for each $\theta$ ($r\le1$, $r^2\max_jt_j\le1$).
\item Since $\theta\in V$, $Y=\theta\cdot P_Vw(\theta')$, and $|P_Vw(\theta)|^2\le N\eps^2$ by Lemma~\ref{lem:budgets}; so $\E e^{4Y}\le e^{8r^2N\eps^2/p_V}$ by Lemma~\ref{lem:sphere}(i) on $V$.
\item $X=\theta\cdot(P_VI_{\rm tot}\theta')$, so $\E_\theta e^{2X}\le\exp(2r^2\theta'^TB\theta'/p_V)$ with $B=(P_VI_{\rm tot}P_V)^2$ on $V$, $\|B\|_\op\le N^2$ and $\tr B\le\|P_VI_{\rm tot}P_V\|_\op\tr(P_VI_{\rm tot}P_V)\le N\cdot mN$ by Lemma~\ref{lem:budgets}; Lemma~\ref{lem:sphere}(ii) on $V$ applies when $2r^2N<p_V$.
\end{itemize}
Hence, if $r\le1$, $r^2\max_jt_j\le1$ and $2r^2N<m^2$,
\[
\ln\big(1+\chi^2(\bar P\|P_0)\big)\le\frac{r^4mN^2}{m^4(1-4r^4N^2/m^4)}+\frac{40}9\frac{r^6NT_2}{m^2}+\frac{10}9r^4T_2 .
\]
For single copies $T_2=N$. Suppose $N\le cm^{3/2}/r^2$ with $c=\frac15$. Then $2r^2N\le2cm^{3/2}<m^2$, and with $r^2\le\frac14m^{-3/2}$ (so $r\le\frac12$): the first term is at most $c^2/(1-4c^2/m)\le c^2/(1-4c^2)<0.048$; the second is at most $\frac{40}9c^2r^2m\le\frac{10}9c^2m^{-1/2}<0.045$; the third is at most $\frac{10}9cr^2m^{3/2}\le\frac5{18}c<0.056$. So $\chi^2<e^{0.149}-1<0.161$ and $\TV\le\frac12\sqrt{\chi^2}<0.21<\frac13$, for every seed. \qed

\subsection{Proof of Theorem~\ref{thm:np-collective}}

\emph{Lower bound.} The proof of Theorem~\ref{thm:coll-lower} in Appendix~\ref{app:coll} bounds $\ln F(\theta,\theta')\le\theta\cdot\theta'+\frac43R^4$ for every pair with $\|\theta\|_2,\|\theta'\|_2\le R\le\frac12$; this uses no property of the prior. With $\pi_V$ and Lemma~\ref{lem:sphere}(i) on $V$, $D\Tr\bar\rho_n^2\le\exp(\frac43nr^4+n^2r^4/(2m^2))$. For $m\ge2$ and $r\le0.547/\sqrt m$, $r<\frac12$ and $r^2m\le0.3$; if $n\le m/(2r^2)$ the exponent is at most $\frac23r^2m+\frac18<0.325$, and $\TV\le\frac12(e^{0.325}-1)^{1/2}<0.31<\frac13$.

\emph{Upper bound.} Let $F_1,\dots,F_{m^2}$ be the quadratics $K_{v_i}$ for a $\|\cdot\|_2$-orthonormal basis $(v_i)$ of $V$; each commutes with $\hat N$. Lemma~\ref{lem:variance} holds for them with $q=m^2$: its proof uses only that $C$ restricted to the span of the $F_i$ is a compression of $M\wedge M$, by a real isometry, so its eigenvalues lie in $[0,4]$. For $\theta\in V$, $\Gamma_\theta\in V$ by Lemma~\ref{lem:np-structure}(ii), so $h=\sum_i\Tr(\rho F_i)^2=s(\theta)\ge b_\star r^2=:a_0$. Take $t=\lceil128m/a_0\rceil$ and reject when $T>a_0/2$. Under the null $\Var T\le16m^2/t^2\le16a_0^2/128^2$, so the error is at most $64/128^2$; under the alternative $4\Var T/s^2\le32/(ts)+64m^2/(t^2s^2)\le1/(4m)+64/128^2<\frac13$. The copy count is $2t\le256m/(b_\star r^2)+2<442\,m/r^2+2$. The observable $T$ commutes with the total number operator of the $2t$ copies. (Theorem~\ref{thm:coll-upper} itself, with all $p$ quadratics, also applies verbatim, with $625m/r^2+2$ copies.) \qed

\subsection{The missing range of Theorem~\ref{thm:np-single-lower}}

\begin{conjecture}\label{conj:np-local}
There are constants $c,c'>0$ such that, for $m\ge4$ and $\frac12m^{-3/4}<r\le c/\sqrt m$, every non-adaptive single-copy protocol that solves Problem~\ref{prob:np-test} uses $N>c'm^{3/2}/r^2$ copies.
\end{conjecture}

The proof of Theorem~\ref{thm:single-lower} needs $\E_\theta c_S(\theta)c_{S'}(\theta)=\kappa_{|S|}\delta_{SS'}$ for the coefficients $R_\theta=\sum_Sc_S(\theta)P_S$; under $\pi_V$ this fails. What remains true is that, for each degree $2\ell$, $\E_{\pi_V}\sum_xq(x)\Tr(\sigma_xR^{(\ell)}_\theta)^2=\sum_xq(x)v_x^TC_\ell v_x$ with $C_\ell=\E_{\pi_V}c_\ell c_\ell^T$ and $v_x$ the degree-$2\ell$ correlation vector of $\sigma_x$, and that for any splitting $C_\ell=C'+C''$ into positive semidefinite parts this is at most $\tr C'+\|C''\|_\op B_\ell(M)$ (Lemma~\ref{lem:averaging} for $C'$, the budget $B_\ell$ for $C''$). A Monte Carlo estimate for $\ell=2$ (at $r=0.3$) finds that $C_2$ has one large eigenvalue, about $0.42\,r^4/m^2$ ($7.8$, $12.6$, $18.6$ times the full-sphere value $\kappa_2$ at $m=4,5,6$), and all others at most about $2.7\,\kappa_2$. Taking $C'$ the top eigenspace, the large eigenvalue costs $0.42Nr^4/m^2=O(r^2/\sqrt m)$ at $N\asymp m^{3/2}/r^2$, and the rest is within a constant of the paper's $\ell=2$ term. Proving this spectral picture for every $\ell\ge1$ (including the two-eigenvalue structure of $C_1$ on $V\cong\mathfrak{su}(m)\oplus\mathfrak u(1)$, in place of Lemma~\ref{lem:sixth}), and then summing over $\ell$ as in the proof of Theorem~\ref{thm:single-lower}, would prove the conjecture; we have not done so.

\section*{Statement on the use of AI tools}\addcontentsline{toc}{section}{Statement on the use of AI tools}
While writing this paper, the author was developing albert.si, a web-based platform for working with collaborators, with more than forty generative AI models for scientific reasoning, images and audio, and with over twenty deterministic programs, among them computer algebra, numerical libraries, a formal proof checker and quantum-circuit simulators. It allowed the author to set the same calculation before several models, compare their independent derivations with his own, and share the work with collaborators, while he directed the work.

\section*{Competing interests}\addcontentsline{toc}{section}{Competing interests}
The author is affiliated with AlbertSI Technologies, Inc., which is developing albert.si, the software that aided the author's research in this paper. All results in this paper are the author's own, and he is responsible for every calculation, proof and error.

\phantomsection

\end{document}